\documentclass[11pt]{article}
\pdfoutput=1

\usepackage[margin=1in]{geometry}
\usepackage[T1]{fontenc}
\usepackage[utf8]{inputenc}
\usepackage{amsmath,amsthm,mathtools}
\usepackage{newtxtext}

\usepackage{newtxmath}
\usepackage{bm}
\usepackage{setspace}
\usepackage{graphicx}
\usepackage{array,multirow}
\usepackage[font=small,labelfont=bf,labelsep=period]{caption}
\usepackage{subcaption}
\usepackage{float}
\usepackage{xcolor}
\usepackage{pgfplots}
\usepackage{pgfplotstable}
\usetikzlibrary{arrows.meta,calc,positioning}
\usepackage{enumitem}
\usepackage{microtype}
\usepackage{authblk}
\usepackage[round,authoryear]{natbib}
\usepackage[hidelinks]{hyperref}

\theoremstyle{plain}
\newtheorem{theorem}{Theorem}
\newtheorem{proposition}{Proposition}
\newtheorem{lemma}{Lemma}
\newtheorem{corollary}{Corollary}
\newtheorem{assumption}{Assumption}
\theoremstyle{definition}
\newtheorem{definition}{Definition}
\newtheorem{example}{Example}
\newtheorem{remark}{Remark}

\newcommand{\up}{\rule{0pt}{13pt}}
\newcommand{\down}{\rule[-5pt]{0pt}{0pt}}
\newcommand{\floatnote}[1]{%
  \if\relax\detokenize{#1}\relax\else
    \par\smallskip{\footnotesize\setstretch{1}\noindent\emph{Note.} #1\par}%
  \fi}
\newcommand{\TABLE}[3]{\centering\caption{#1}#2\floatnote{#3}}
\newcommand{\FIGURE}[3]{\centering#1\par\caption{#2}\floatnote{#3}}

\makeatletter
\newcommand*\bigcdot{\mathpalette\bigcdot@{.8}}
\newcommand*\bigcdot@[2]{\mathbin{\vcenter{\hbox{\scalebox{#2}{$\m@th#1\bullet$}}}}}
\makeatother
\definecolor{abdimcolor}{HTML}{7F7F7F}
\definecolor{iesdcolor}{HTML}{0072B2}
\definecolor{iesdoracolor}{HTML}{D55E00}
\definecolor{iesdestcolor}{HTML}{000000}
\definecolor{ieucolor}{HTML}{0072B2}
\definecolor{ieuoracolor}{HTML}{D55E00}
\definecolor{ieuestcolor}{HTML}{000000}
\definecolor{diagtreat}{HTML}{C0392B}
\definecolor{diagtreatA}{HTML}{B83327}
\definecolor{diagtreatB}{HTML}{D65042}
\definecolor{diagshared}{HTML}{C79A3D}
\definecolor{diagsharedA}{HTML}{BA8B2A}
\definecolor{diagsharedB}{HTML}{D6A846}
\definecolor{diagctrl}{HTML}{1D4ED8}
\definecolor{diagctrlA}{HTML}{1944BE}
\definecolor{diagctrlB}{HTML}{3A6BE0}
\definecolor{diagink}{HTML}{5B554C}
\definecolor{diagborder}{HTML}{B8B0A0}
\definecolor{diagfill}{HTML}{F7F5F0}
\pgfplotsset{
  compat=1.18,
  error bars/error bar style={solid,line width=0.6pt},
  legend image code/.code={
    \draw[mark repeat=2,mark phase=2,#1]
      plot coordinates {
        (0cm,0cm)
        (0.21cm,0cm)
        (0.42cm,0cm)
      };
  },
  paper experiment axis/.style={
    /pgfplots/scale only axis,
    /pgfplots/width=0.74\linewidth,
    /pgfplots/height=0.53\linewidth,
    /pgfplots/xmin=2150,
    /pgfplots/xmax=46500,
    /pgfplots/xtick={2500,5000,10000,20000,40000},
    /pgfplots/xticklabels={{2,500},{5,000},{10,000},{20,000},{40,000}},
    /pgfplots/xticklabel style={rotate=25,anchor=east},
    /pgfplots/tick label style={font=\scriptsize},
    /pgfplots/label style={font=\footnotesize},
    /pgfplots/title style={font=\small},
    /pgfplots/grid=major,
    /pgfplots/major grid style={draw=black!12},
    /pgfplots/axis line style={draw=black!65},
    /pgfplots/tick align=outside,
    /pgfplots/xlabel={Sample size $N$},
  },
  paper null axis/.style={
    /pgfplots/ymin=0,
    /pgfplots/ymax=0.110,
    /pgfplots/ytick={0,0.025,0.05,0.075,0.10},
    /pgfplots/yticklabels={0,0.025,0.050,0.075,0.100},
    /pgfplots/scaled y ticks=false,
  },
  paper power axis/.style={
    /pgfplots/ymin=0,
    /pgfplots/ymax=1.1,
    /pgfplots/ytick={0,0.2,0.4,0.6,0.8,1.0},
  },
  paper top left legend/.style={
    /pgfplots/legend pos=north west,
    /pgfplots/legend columns=1,
    /pgfplots/legend cell align=left,
    /pgfplots/legend style={
      at={(0.02,0.98)},
      anchor=north west,
      draw=none,
      fill=white,
      fill opacity=0.85,
      text opacity=1,
      inner sep=1pt,
      row sep=-1.5pt,
      font=\fontsize{6}{7}\selectfont,
    },
  },
  ab dim ora plot/.style={abdimcolor,densely dotted,mark=*,mark size=1.6pt,mark options={solid},line width=1.0pt},
  ie sd plot/.style={iesdcolor,dashdotted,mark=square*,mark size=1.6pt,mark options={solid},line width=0.95pt},
  ie sd ora plot/.style={iesdoracolor,dashed,mark=triangle*,mark size=1.9pt,mark options={solid},line width=0.95pt},
  ie sd est plot/.style={iesdestcolor,solid,mark=diamond*,mark size=2.1pt,mark options={solid},line width=0.95pt},
  ie u plot/.style={ieucolor,dashdotted,mark=pentagon*,mark size=1.8pt,mark options={solid},line width=0.95pt},
  ie u ora plot/.style={ieuoracolor,dashed,mark=triangle*,mark size=1.9pt,mark options={solid},line width=0.95pt},
  ie u est plot/.style={ieuestcolor,solid,mark=diamond*,mark size=2.1pt,mark options={solid},line width=0.95pt},
  calibration plot/.style={black!75,mark=*,mark size=1.6pt,line width=0.8pt},
  diagnostic treatment plot/.style={black!80,mark=*,mark size=1.6pt,line width=0.8pt},
  diagnostic control plot/.style={black!50,dashed,mark=square*,mark size=1.6pt,mark options={solid},line width=0.8pt},
  diagnostic difference plot/.style={black!80,mark=triangle*,mark size=1.9pt,line width=0.8pt},
  diagnostic null plot/.style={black!50,dashed,mark=diamond*,mark size=1.8pt,mark options={solid},line width=0.8pt},
  nominal line/.style={black!55,densely dashed,line width=0.65pt,no marks,forget plot},
}

\newcommand{\E}{\mathbb E}
\newcommand{\Pp}{\mathbb P}
\newcommand{\Var}{\operatorname{Var}}
\newcommand{\Cov}{\operatorname{Cov}}
\newcommand{\ATED}{\mathrm{ATE}^{D}}
\newcommand{\ATER}{\mathrm{ATE}^{R}}
\newcommand{\ind}{\bm 1}

\title{Designing Interleaving Experiments for Online Platforms}
\author[1]{Weitao Cheng}
\author[2]{Ningyuan Chen}
\author[3]{Pin Gao}
\author[1]{Nian Si}
\affil[1]{The Hong Kong University of Science and Technology, Hong Kong, China\authorcr
  \href{mailto:wchengal@connect.ust.hk}{wchengal@connect.ust.hk}, \href{mailto:niansi@ust.hk}{niansi@ust.hk}}
\affil[2]{University of Toronto, Toronto, Canada\authorcr
  \href{mailto:ningyuan.chen@utoronto.ca}{ningyuan.chen@utoronto.ca}}
\affil[3]{The Chinese University of Hong Kong, Shenzhen, China\authorcr
  \href{mailto:gaopin@cuhk.edu.cn}{gaopin@cuhk.edu.cn}}
\date{}

\begin{document}

\maketitle

\begin{abstract}
\noindent We study interleaving designs as an alternative to standard user-side A/B testing for comparing assortment recommendation algorithms. By merging items from treatment and control assortments into a common display, interleaving leverages within-user comparisons to improve statistical power, but altered substitution behavior can bias the comparison or even reverse the sign of the A/B-test average treatment effect (ATE) on expected demand or reward. To analyze this trade-off under independent demand (IDM) and multinomial logit (MNL) choice models, we develop a unified framework that formulates an experiment as a design--estimation pair, enabling us to study sign-preserving validity and asymptotic power. In the homogeneous user setting, symmetric-difference interleaving paired with the simple-mean estimator is uniformly optimal for demand under IDM and MNL. For general rewards under MNL, we show that the union design is the unique valid deterministic interleaving design. Extending the framework to the heterogeneous user setting, we characterize optimal context weights and construct a feasible, asymptotically valid testing procedure.  Finally, Expedia semi-synthetic experiments confirm finite-sample Type~I error control and substantial power gains over optimally allocated covariate-adjusted user-side A/B tests.

\medskip
\noindent\textbf{Keywords:} interleaving experiments; assortment recommendation; experimental design; discrete choice models; online platforms
\end{abstract}

\section{Introduction}

Online platforms play a central role in modern commerce by connecting consumers with merchants, service providers, and content creators. To facilitate efficient matching and enhance user engagement, these platforms rely heavily on recommendation algorithms that tailor assortments to individual users.

To evaluate the effectiveness of these algorithms, platforms routinely conduct A/B tests in which users are randomly assigned to either a treatment or a control assortment, and average demand or reward per user is compared across the two groups. Such randomized experiments have become the gold standard for estimating the causal effects of changes to recommendation algorithms. However, users typically interact with only a small fraction of the items recommended to them. This sparsity in user feedback can substantially limit the statistical power of A/B tests, making it difficult to detect economically meaningful improvements in algorithm performance. 

Alternatively, interleaving designs \citep{joachims2003evaluating,radlinski2008clickthrough,hofmann2011probabilistic,chapelle2012large,radlinski2013optimized,oosterhuis2020counterfactual,bi2022debiased} are increasingly used in practice because they can improve statistical efficiency, enabling platforms to evaluate candidate algorithms faster and with less user traffic. In an interleaving design, treatment and control items are combined within the same assortment, allowing the platform to compare their performance directly based on users' interactions with both. Figure~\ref{fig:nc-design-comparison} illustrates the difference between standard user-side A/B testing designs and interleaving designs. Under a standard user-side A/B test (Figure~\ref{fig:nc-design-comparison-ab}), each user is randomly assigned to view either the full treatment assortment $S^T$ or the full control assortment $S^C$. Under an interleaving design (Figure~\ref{fig:nc-design-comparison-ie}), items from $S^T$ and $S^C$ are merged into a single assortment $S^I$ (such as their union or, as illustrated, a smaller combined subset) shown to every user, enabling within-user comparisons that mitigate between-user variation.

\begin{figure}[!htbp]
\tikzset{
  ncfig/.style={>={Stealth[length=4.5pt,width=3.8pt]}, font=\small},
  ncitem/.style={rectangle, rounded corners=1.5pt, minimum width=0.56cm, minimum height=0.56cm, inner sep=0pt, text=white, font=\footnotesize},
  nct/.style={ncitem, fill=diagtreat},
  ncs/.style={ncitem, fill=black!50},
  ncc/.style={ncitem, fill=diagctrl},
  ncusers/.style={rectangle, rounded corners=3pt, draw=diagink, fill=diagfill, line width=0.8pt, minimum width=1.3cm, minimum height=0.75cm},
  ncline/.style={draw=diagink, line width=0.8pt},
  ncflow/.style={->, draw=diagink, line width=0.8pt},
  nclab/.style={font=\footnotesize, text=black!75},
  nchead/.style={font=\footnotesize\sffamily\bfseries, text=black!60},
}
\FIGURE
{\begin{minipage}{\textwidth}
\centering
\begin{subfigure}[t]{\textwidth}
  \centering
  \begin{tikzpicture}[ncfig]
    \useasboundingbox (-0.05,-1.05) rectangle (14.4,1.50);
\node[nchead] at (1.70,1.30) {Who sees what};
    \node[nchead] at (5.60,1.30) {Displayed assortment};
    \node[nchead, anchor=west] at (9.40,1.30) {What is compared};
\node[ncusers] (u) at (0.75,0) {Users};
    \draw[ncline] (u.east) -- (1.85,0);
    \draw[ncflow] (1.85,0) |- (3.40,0.55) node[nclab, pos=0.75, above] {prob.\ $q$};
    \draw[ncflow] (1.85,0) |- (4.76,-0.55) node[nclab, pos=0.75, below] {prob.\ $1-q$};
\draw[rounded corners=3pt, draw=diagtreat, fill=diagtreat!4, line width=1pt] (3.48,0.15) rectangle (6.36,0.95);
    \node[nct] at (3.90,0.55) {$t_1$};
    \node[nct] at (4.58,0.55) {$t_2$};
    \node[ncs] at (5.26,0.55) {$s_1$};
    \node[ncs] at (5.94,0.55) {$s_2$};
    \node[anchor=west] (lt) at (6.42,0.55) {$S^T$};
\draw[rounded corners=3pt, draw=diagctrl, fill=diagctrl!4, line width=1pt] (4.84,-0.95) rectangle (7.72,-0.15);
    \node[ncs] at (5.26,-0.55) {$s_1$};
    \node[ncs] at (5.94,-0.55) {$s_2$};
    \node[ncc] at (6.62,-0.55) {$c_1$};
    \node[ncc] at (7.30,-0.55) {$c_2$};
    \node[anchor=west] (lc) at (7.78,-0.55) {$S^C$};
\draw[densely dotted, black!45, line width=0.7pt] (5.26,0.27) -- (5.26,-0.27);
    \draw[densely dotted, black!45, line width=0.7pt] (5.94,0.27) -- (5.94,-0.27);
\draw[ncline] ([xshift=2pt]lt.east) -- (8.75,0.55) -- (8.75,-0.55) -- ([xshift=2pt]lc.east);
    \draw[ncflow] (8.75,0) -- (9.30,0);
    \node[anchor=west, align=left] at (9.40,0)
      {\textbf{Between-user comparison:}\\[1pt]
       mean outcome of users shown $S^T$\\
       $-$ mean outcome of users shown $S^C$};
  \end{tikzpicture}
  \caption{Standard user-side A/B test: each user sees either $S^T$ or $S^C$.}
  \label{fig:nc-design-comparison-ab}
\end{subfigure}\\[8pt]
\begin{subfigure}[t]{\textwidth}
  \centering
  \begin{tikzpicture}[ncfig]
    \useasboundingbox (-0.05,-1.00) rectangle (14.4,0.55);
\node[ncusers] (u) at (0.75,0) {Users};
    \draw[ncflow] (u.east) -- (3.40,0) node[nclab, pos=0.55, above] {every user};
\draw[rounded corners=3pt, draw=diagink, fill=diagfill, line width=1pt] (3.48,-0.40) rectangle (7.04,0.40);
    \node[nct] at (3.90,0) {$t_1$};
    \node[nct] at (4.58,0) {$t_2$};
    \node[ncs] at (5.26,0) {$s_1$};
    \node[ncc] at (5.94,0) {$c_1$};
    \node[ncc] at (6.62,0) {$c_2$};
    \node[anchor=west] (li) at (7.10,0) {$S^I$};
\node[nclab, anchor=east] at (3.40,-0.70) {score if chosen:};
    \node[nclab, text=diagtreat] at (3.90,-0.70) {$+1$};
    \node[nclab, text=diagtreat] at (4.58,-0.70) {$+1$};
    \node[nclab, text=black!60] at (5.26,-0.70) {$0$};
    \node[nclab, text=diagctrl] at (5.94,-0.70) {$-1$};
    \node[nclab, text=diagctrl] at (6.62,-0.70) {$-1$};
\draw[ncflow] ([xshift=2pt]li.east) -- (9.30,0);
    \node[anchor=west, align=left] at (9.40,0)
      {\textbf{Within-user comparison:}\\[1pt]
       mean score over all users};
  \end{tikzpicture}
  \caption{Interleaving design: every user sees the same merged assortment $S^I\subseteq S^T\cup S^C$.}
  \label{fig:nc-design-comparison-ie}
\end{subfigure}\\[6pt]
{\footnotesize\color{black!80}\tikz[baseline=-0.6ex]\node[nct, minimum width=0.34cm, minimum height=0.34cm] {};\hspace{0.35em}Treatment-only items ($S^T\setminus S^C$)\hspace{1.5em}\tikz[baseline=-0.6ex]\node[ncs, minimum width=0.34cm, minimum height=0.34cm] {};\hspace{0.35em}Shared items ($S^T\cap S^C$)\hspace{1.5em}\tikz[baseline=-0.6ex]\node[ncc, minimum width=0.34cm, minimum height=0.34cm] {};\hspace{0.35em}Control-only items ($S^C\setminus S^T$)}
\end{minipage}}
{{A user-side A/B test compares users who see different assortments, whereas interleaving compares treatment and control items within each user.}\label{fig:nc-design-comparison}}
{{(a)~Each user sees $S^T$ with probability $q$ and $S^C$ otherwise, and the test compares the mean outcomes of the two groups. (b)~Every user sees one merged assortment $S^I\subseteq S^T\cup S^C$, which need not be the union; here $S^I$ omits the shared item $s_2$. For demand, each selected treatment-only item scores $+1$, each selected control-only item scores $-1$, and any selected shared item or no selection scores $0$, because it favors neither assortment. Summing over a user's selected items thus compares the two assortments directly. }}
\end{figure}

Intuitively, interleaving can achieve greater statistical sensitivity in two ways. First, rather than splitting users between treatment and control, it exposes every user to competing items from both assortments at once, so users choose directly between the items, revealing which ones they prefer. Second, comparing items within each user helps filter out variation from user heterogeneity and items shared by $S^T$ and $S^C$, focusing the comparison on the exclusive items where the two assortments differ. However, greater statistical sensitivity does not, by itself, guarantee valid inference on the causal effect of interest. Unlike user-side A/B tests, interleaving designs generally lack theoretical guarantees of correctly identifying the direction of the treatment effect or controlled Type~I error under the null. By combining items from the treatment and control assortments in a single display, interleaving can change users' substitution patterns and the probability that they choose an outside option. As a result, the interleaving outcome may be biased for the average treatment effect (ATE) and can even have the opposite sign.

In this paper, we systematically study interleaving designs for assortment recommendation. We model user choices and substitution behavior via two canonical choice models, the independent demand model (IDM) and the multinomial logit (MNL) model. For outcome metrics, we consider both expected demand, where every selected item contributes unit value (such as clicks, orders, or bookings), and general item-dependent rewards, where each item carries a known item-specific value (such as profit margin or ad revenue). 
In this setting, comparing interleaving designs with standard user-side A/B tests and finding optimal testing procedures is methodologically challenging. Standard A/B tests rely on user-level randomization between $S^T$ and $S^C$, whereas interleaving is qualitatively different and need not randomize across users at all. At the same time, the assortment space itself is very large, and each design must be paired with an appropriate estimator constructed from observed user outcomes. Incorporating both types of experiments and optimizing jointly over designs and estimators therefore involves a vast decision space, making a unified analytical framework both difficult to develop and a key contribution of our work.

To this end, we formulate an assortment experiment as a \emph{design--estimation pair} over a general design space that encompasses both user-side randomization and interleaving. Here, the \emph{design} specifies what assortment to show to each user, while the \emph{estimation} component determines how observed user outcomes are used to construct a test statistic. Within this framework, we analyze both statistical validity and asymptotic power: validity requires a procedure to preserve the sign of the true ATE and thereby control Type~I error under the null hypothesis, while asymptotic power captures statistical efficiency by measuring its ability to detect small departures from the null as the sample size grows. This framework enables us to optimize interleaving procedures subject to validity and compare their efficiency against standard user-side A/B tests.

We first consider the homogeneous user setting, where all users make decisions according to a common choice model. For platforms focusing on demand (e.g., clicks), \emph{symmetric-difference} interleaving (e.g., $S^I=\{t_1,t_2,c_1,c_2\}$ in Figure~\ref{fig:nc-design-comparison}) paired with the simple-mean estimator is uniformly optimal among all valid, regular procedures, guaranteeing an asymptotic relative efficiency of at least two relative to balanced user-side A/B tests.
For general rewards (e.g., profits) under the MNL choice model, the symmetric-difference design can be invalid. The \emph{union design} (e.g., $S^I=\{t_1,t_2,s_1,s_2,c_1,c_2\}$ in Figure~\ref{fig:nc-design-comparison}) is the only valid deterministic interleaving design. Under mild conditions, the union design outperforms user-side A/B testing.

When users are heterogeneous and belong to discrete contexts/types, validity becomes harder to obtain.
The heterogeneous preferences distort the interleaving outcome relative to the ATE in different ways.
As a result, a procedure that preserves the sign of the effect for every context of users can still reverse the sign of the ATE when the treatment helps some users and hurts others.
Even when the effect has the same sign for all user contexts, pooling all users under the designs from the homogeneous setting can be less powerful than a user-side A/B test (Example~\ref{example:heterogeneous-sd-vs-ab}), because contexts contribute very different amounts of signal and noise.
To recover the power, we use context-weighted procedures, which apply the design within each context and weight each context in the estimator by its signal relative to its noise.
With optimal weights, symmetric-difference interleaving remains uniformly optimal for demand, and context weighting also improves the power of the union design for general rewards.
Because the optimal weights depend on unknown context-specific quantities, we also develop a test with data-driven weights that controls the Type~I error asymptotically.

We then test the interleaving designs and validate our theoretical insights through a semi-synthetic benchmark based on Expedia hotel search data, covering both demand and price-reward outcomes. Across these experiments, our interleaving procedures control Type~I error near the nominal level, achieve substantially higher power than optimally allocated covariate-adjusted user-side A/B testing baselines, and gain further sensitivity from context weighting.

The remainder of the paper is organized as follows. Section~\ref{sec:literature} reviews the related literature, Section~\ref{sec:model-framework} presents the model and local asymptotic framework, Sections~\ref{sec:homogeneous} and~\ref{sec:heterogeneous} develop the homogeneous and contextual analyses, Section~\ref{sec:numerical} reports the numerical experiments, and Section~\ref{sec:conclusion} concludes. All proofs are provided in the Appendix.
For readers seeking a quick overview of the main theoretical takeaways, Table~\ref{tab:summary} at the end of Section~\ref{sec:heterogeneous} summarizes our recommended designs and estimators.

\section{Literature Review}
\label{sec:literature}

\subsection{Assortment Experiments}
The literature on assortment experiments broadly falls into two lines. One line targets assortment optimization: dynamic assortment and bandit studies minimize cumulative regret during learning \citep{caro2007dynamic,rusmevichientong2010dynamic,saure2013optimal,agrawal2019mnl,oh2019thompson,chen2020dynamic,dong2020low,chen2021optimal,oh2021multinomial}, while pure-exploration and best-assortment identification studies focus on identifying an optimal assortment after experimentation \citep{mcintyre1999selection,yang2021fully,araman2022diffusion,fang2022fixed,karpov2022instance,ahmadnejadsaein2026value,lee2026optimal}. 
The second line focuses on using experimental choice data to identify and estimate underlying choice models. In the marketing literature, studies on conjoint choice experiments construct homogeneous and heterogeneous designs to maximize parameter estimation efficiency under standard and mixed logit models \citep{huber1996importance,sandor2002profile,sandor2005heterogeneous}. More recently, studies on assortment experimentation examine which collections of offered assortments suffice to identify and efficiently estimate choice models across both parametric and nonparametric settings \citep{song2026fourier,susan2026active,yu2026experimental}.

Closest to our setting, \citet{zuo2026revenue} study the trade-off between in-experiment regret and estimation variance for prespecified revenue contrasts. In contrast, we take two competing assortments as given without regret constraints, avoid full choice-model estimation, and jointly design the displayed assortment and testing procedure to maximize asymptotic power among valid tests.

\subsection{Interleaving Experiments}

Interleaving was originally developed to compare ranking systems by merging treatment and control items into a single display, thereby reducing between-user variation \citep{joachims2003evaluating,radlinski2008clickthrough}. Later designs generalize this idea via probabilistic merging \citep{hofmann2011probabilistic} and optimization over distributions of interleaved lists subject to unbiasedness constraints \citep{radlinski2013optimized}; see \citet{hofmann2016online} for a survey. Large-scale deployments confirm that this within-user comparison detects ranking differences with substantially less traffic than standard A/B tests \citep{chapelle2012large,schuth2015predicting,bi2022debiased,zhang2025airbnb}. However, because interleaving evaluates a merged display rather than separate assortments, higher sensitivity does not guarantee that the interleaving score has the same sign as the standard A/B treatment effect.
Empirical studies of paired production experiments report imperfect directional agreement with A/B metrics \citep{schuth2015predicting,bi2022debiased,zhang2025airbnb} and difficulties evaluating continuous outcomes such as revenue \citep{zhang2025airbnb}. To address these issues, practitioners have proposed calibrated credit functions to predict A/B outcomes \citep{schuth2015predicting} and propensity weighting for credit attribution \citep{bi2022debiased}. \citet{bi2023large} further map interleaving scores to A/B effect sizes via weighted linear regression on historical experiments; however, such empirical calibrations do not provide theoretical guarantees of sign agreement.
Existing theoretical work has primarily studied stylized ranking and click models. \citet{hofmann2013fidelity} formalize fidelity, soundness, and efficiency criteria for interleaved comparisons, defining fidelity as preferring rankers that place relevant items higher rather than targeting a standard A/B treatment effect. \citet{oosterhuis2020counterfactual} show that under position and top-$k$ item-selection bias, standard interleaving can still converge to the wrong click-through-rate ordering, and instead optimize the display distribution for an unbiased inverse-propensity estimator under a position-based click model without cross-item substitution. \citet{iizuka2023theoretical} analyze a simplified interleaving rule for disjoint rankings and show that it achieves a lower error rate than A/B testing under specific click models where users stop browsing based on item relevance and click probabilities increase with relevance.

These gaps motivate our framework. Modeling an interleaving procedure as a design--estimation pair under explicit choice models, we characterize when it preserves the null and direction of the standard A/B effect across demand and reward outcomes. Separating validity from sensitivity, we jointly optimize the design and estimator strictly among valid procedures and benchmark their asymptotic power against optimally allocated user-side A/B tests.

\subsection{Experimental Design}

Our work also relates to the literature on experimental design \citep{imbens2015causal,kohavi2020trustworthy,larsen2024statistical}, which largely follows two strands. The first strand seeks higher statistical power through variance reduction, using covariate adjustment, outcome prediction via machine learning, or matched and balanced assignment \citep{deng2013improving,lin2013agnostic,bhat2020near,guo2021machine,bai2022optimality,zhao2025pigeonhole}. The second strand studies online platforms where interactions violate the stable unit treatment value assumption (SUTVA), causing standard A/B tests to suffer from bias and even sign reversal due to marketplace competition \citep{blake2014marketplace,wager2021experimenting,johari2022experimental,li2022interference,bajari2023experimental,goli2024bias,bright2025reducing,holtz2025reducing,zhang2025debiasing,johari2026price}, temporal or spatiotemporal spillovers \citep{glynn2020adaptive,farias2022markovian,bojinov2023design,ni2023design,xiong2024optimal,hu2026switchback,jia2026clustered,li2026experimenting}, network spillovers \citep{hudgens2008toward,ugander2013graph,li2022random,yu2022estimating,candogan2024correlated,shirani2024causal}, or matching mechanisms and direct user interactions \citep{weng2024experimental,wang2026experimental}. This literature focuses on choosing randomization units (such as cluster, switchback, or match randomization) and constructing debiased estimators to balance bias and variance.

Interleaving sits at a distinct intersection of these two strands. In our setting, we assume that users are independent, so standard A/B testing is unbiased. Interleaving instead introduces competition between treatment and control items in a single display to gain power, which can distort the A/B-test estimand. Efficiency comparisons are therefore meaningful only after establishing validity, motivating power optimization over valid testing procedures. 

\section{Model and Framework}
\label{sec:model-framework}

Suppose there are $N$ users and $M$ items, indexed by the sets $[N] = \{1,2,\ldots,N\}$ and $[M]=\{1,2,\ldots,M\}$, respectively. We use $0$ to denote the outside option.

We begin with a homogeneous setting in which the choice model and the
recommended assortments do not depend on user context. 
Let $\mathcal M$ denote a class of choice models indexed by
$\theta\in\Theta_{\mathcal{M}}$, where $\Theta_{\mathcal{M}}$ is the corresponding parameter space.
For any assortment \(S\subseteq[M]\) and item \(j\in S\), let
\(Y_{ij}(S)\) be the indicator that user \(i\) selects item \(j\)
when offered \(S\). We set \(Y_{ij}(S)=0\) for \(j\notin S\) and
define the indicator for the outside option by
$
Y_{i0}(S)
:=
\ind\{
\sum_{j\in S}Y_{ij}(S)=0
\}.
$
For \(j\in S\cup\{0\}\), write
\[
P_\theta(j\mid S)
:=
\Pp_\theta\{Y_{ij}(S)=1\}
\]
for the corresponding choice probability under parameter \(\theta\).
The real data-generating choice model corresponds to a fixed but unknown parameter
$\theta_0\in\Theta_{\mathcal{M}}$.

We aim to conduct experiments comparing treatment and control recommendation
algorithms, which recommend fixed assortments $S^T$ and $S^C$, respectively. Throughout the homogeneous setting, we assume that $|S^T|=|S^C|$ and $S^T\ne S^C$.
For any assortment $S$, define the expected reward of a user offered $S$ as
\[
R_{\theta}(S;\bm r)
:=
\E_{\theta}\!\left[\sum_{j\in S}r_jY_{ij}(S)\right]
=
\sum_{j\in S}r_jP_{\theta}(j\mid S),
\]
where $\bm r=(r_1,\ldots,r_M)\in\mathbb R^M$ is a fixed and known reward vector, and $r_j$ is the reward obtained when item $j$ is selected. In the special case of unit rewards ($\bm r = \bm 1$), $R_{\theta}(S;\bm 1)$ reduces to the user's expected demand. The average treatment effect on reward under parameter $\theta$ is defined as
\begin{equation*}
\ATER(\theta;\bm r)
:=
R_{\theta}(S^T;\bm r)-R_{\theta}(S^C;\bm r).
\end{equation*}
Setting $\bm r = \bm 1$ yields the average treatment effect on demand, $\ATED(\theta) := \ATER(\theta;\bm 1)$.

Let $\ATER:=\ATER(\theta_0;\bm r)$ and $\ATED:=\ATED(\theta_0)$ denote the true average treatment effects on reward and demand under $\theta_0$, respectively. We are interested in testing whether the treatment yields a positive effect. For a reward vector $\bm r$, we formulate the one-sided hypothesis test for $\ATER$ as
\begin{equation}
  H_0^R:\ATER \le 0
  \qquad\text{versus}\qquad
  H_1^R:\ATER>0.
  \label{eq:reward-hypotheses}
\end{equation}
Setting $\bm r=\bm 1$ yields the corresponding hypothesis test for the demand effect $\ATED$:
\begin{equation}
  H_0^D:\ATED \le 0 \qquad\text{versus}\qquad H_1^D:\ATED>0.
  \label{eq:demand-hypotheses}
\end{equation}

We impose the following assumption throughout the paper.
\begin{assumption}[Independent and identically distributed users] 
User behavior is independent and identically distributed across users.
\label{assumption:iid-user-choices}
\end{assumption}

The setup above leaves \(P_\theta(j\mid S)\) unrestricted. We next introduce the specific choice models used to describe how user responses depend on the offered assortment.

\subsection{Choice Models}

We consider the following choice models of user responses.

\begin{definition}[Independent demand model (IDM)]
\label{def:choice-idm}
For each $j\in[M]$, let $p_j\in[0,1]$. For any offered assortment
$S\subseteq[M]$, the indicators $\{Y_{ij}(S):j\in[M]\}$ are
independent, and 
\[
 P_{\theta}(j \mid S) = \Pp_{\theta}\{Y_{ij}(S) = 1\} = p_j\ind\{j\in S\}, \quad j\in[M].
\]
\end{definition}
A user may select multiple items under IDM.

\begin{definition}[Multinomial logit model (MNL)]
\label{def:choice-mnl}
Under the multinomial logit choice model \citep{mcfadden1974measurement}, for each \(j\in[M]\), let \(w_j > 0\) be the weight of item \(j\), and normalize the weight of the outside option to \(w_0=1\). 
For any offered assortment \(S\subseteq[M]\), the user selects at most one item from $S$ (with $0$ denoting no selection),
\[
P_\theta(j\mid S)
=
\begin{cases}
\displaystyle
\frac{w_j}{1+\sum_{k\in S}w_k},
& j\in S \cup \{0\},\\[6pt]
0,
& j\notin S\cup\{0\}.
\end{cases}
\]
\end{definition} 
Throughout the paper, we parameterize IDM by $\theta = (p_1,\ldots,p_M) \in \Theta_{\mathrm{IDM}} := [0,1]^M$ and MNL by $\theta = (w_1,\ldots,w_M) \in \Theta_{\mathrm{MNL}} := (0,\infty)^M$. When emphasizing the dependence on $\theta$, we write $p_j(\theta)$ for item $j$'s selection probability under IDM and $w_j(\theta)$ for its weight under MNL.

\subsection{Experimental Designs and Statistical Procedures}

In this section, we introduce the designs that determine the assortment offered to each user \(i\), together with the statistical procedures used to compare the treatment and control assortments. We state these procedures for general rewards $\bm r$, with $\bm r=\bm 1$ corresponding to the demand case. We begin with standard user-side A/B tests and deterministic interleaving designs along with their natural statistics for comparison. We then introduce a general design space that contains both as special cases. For a given design, we define an estimation target from the population distribution of the observed data and characterize when it is valid for the treatment effect of interest. Replacing the population distribution with its empirical counterpart yields a plug-in estimator and a general testing procedure that encompasses both natural statistics above as special cases.

We first introduce some notation. Let \(S_{i}\subseteq [M]\) denote the assortment offered to user \(i\). Suppressing the dependence on \(\bm r\) for brevity, define the observed reward outcome for user \(i\) as
\[
R_i
:=
\sum_{j \in S_{i}} r_{j} Y_{ij}(S_{i}),
\]
and, for \(a\in\{T,C\}\), define
\[
R_{i}^{a}:=\sum_{j\in S_{i}\cap S^a} r_jY_{ij}(S_{i}),
\]
as the observed reward obtained by user \(i\) from items in \(S^a\). 

\subsubsection{Standard User-Side A/B Tests and the Difference-in-Means Statistic} 

\label{subsubsec:user-side-ab-tests}

A standard user-side A/B test randomly assigns each user to the treatment or control assortment. Let \(Z_i\sim\operatorname{Bernoulli}(q)\) denote the assignment indicator for user \(i\), where \(q\in(0,1)\), \(Z_i=1\) corresponds to treatment, and \(Z_i=0\) corresponds to control. Accordingly, \(S_i=S^T\) when \(Z_i=1\) and
\(S_i=S^C\) when \(Z_i=0\). The assignment indicators are independent across users and independent of all potential outcomes. Under this design, a natural way to compare outcomes under the two assortments
is to use the difference-in-means statistic. 

By the independence between \(Z_{i}\) and the potential outcomes,
\[
\ATER = \E[R_i\mid Z_i=1]-\E[R_i\mid Z_i=0].
\]
Replacing the two conditional expectations with their sample counterparts yields the difference-in-means (DiM) statistic 
\begin{equation}
  \begin{aligned}
    \widehat{\mathrm{ATE}}_{\mathrm{DiM}}^R
    :=
    \frac{1}{N_T}\sum_{i=1}^N Z_iR_i
    -
    \frac{1}{N_C}\sum_{i=1}^N(1-Z_i)R_i,
  \end{aligned}
  \label{eq:dim-statistic}
\end{equation}
where \(N_T:=\sum_{i=1}^N Z_i\) and \(N_C:=N-N_T\) are the numbers of
users assigned to treatment and control, respectively.
The corresponding DiM statistic for $\ATED$ is obtained by setting
\(\bm r=\bm 1\). 

\subsubsection{Deterministic Interleaving Designs and the Simple Score}
\label{subsubsec:deter-interleaving-designs}

While a standard user-side A/B test shows each user either the treatment or the control assortment, a deterministic interleaving design chooses a single subset \(S^I\subseteq S^T\cup S^C\) and offers it to every user, so \(S_i=S^I\) for all \(i\). A natural way to compare the two assortments under this design is through the simple score, defined as the difference between the rewards obtained from items in \(S^T\) and \(S^C\):
\begin{equation}
    Q_i^R
    :=
    R_i^T-R_i^C.
    \label{eq:simple-score}
\end{equation}
Its sample mean is
\begin{equation}
  \overline Q^{R}_N
  :=
  \frac{1}{N}\sum_{i=1}^N Q_i^R.
\label{eq:simple-mean-statistic}
\end{equation}
Because rewards from shared items in \(S_i\cap (S^T\cap S^C)\) cancel out, \(Q_i^R\) adds the reward of any selected treatment-only item and subtracts that of any selected control-only item, and \(\overline Q_N^R\) aggregates this comparison across users. When \(\bm r=\bm 1\), the score reduces to the difference between the numbers of selected treatment-only and control-only items. We denote the resulting demand score by \(Q_i^D\) and its sample mean by \(\overline Q_N^D\).
For example, in Figure~\ref{fig:nc-design-comparison-ie}, a user who selects $t_1$ and $s_1$ under IDM has $R_i^T=2$, $R_i^C=1$, and $Q_i^D=1$, because the shared item $s_1$ counts toward both assortments and cancels out.

\subsubsection{General Designs and Estimation}
\label{subsubsec:general-designs-functionals}

We now introduce a general design space. Let \(2^{S^T\cup S^C}\) denote the collection of all subsets of \(S^T\cup S^C\).

\begin{definition}[General designs]
\label{def:general-design}
A general display design \(\xi\) is a probability distribution on \(2^{S^T\cup S^C}\).
\end{definition}

Practical constraints---such as requiring each displayed assortment to contain a fixed number of items---can be accommodated by restricting the support of \(\xi\) to the corresponding feasible subsets of \(S^T\cup S^C\).

Under a general design \(\xi\), the offered assortments satisfy \(S_i\overset{\mathrm{i.i.d.}}{\sim}\xi\) independently of users' potential responses. Both standard user-side A/B tests and deterministic interleaving designs belong to this space. For any \(S\subseteq S^T\cup S^C\), let \(\delta_S\) denote the distribution that assigns probability one to \(S\).
For \(q\in(0,1)\), the standard user-side A/B test is given by
\[
\xi_q^{\mathrm{AB}}
:=
q\delta_{S^T}
+
(1-q)\delta_{S^C},
\]
and a deterministic interleaving design displaying \(S^I\subseteq S^T\cup S^C\) corresponds to \(\xi = \delta_{S^I}\).
Two key deterministic interleaving designs are the \emph{symmetric-difference (SD)} design $\xi_{\mathrm{SD}} := \delta_{S^T\triangle S^C}$, where $S^T\triangle S^C := (S^T\setminus S^C)\cup(S^C\setminus S^T)$, and the \emph{union} design $\xi_{\mathrm{U}} := \delta_{S^T\cup S^C}$; Definition~\ref{def:general-design} also allows probabilistic interleaving over merged assortments. Table~\ref{tab:display-designs} summarizes these designs.

\begin{table}[htbp]
\TABLE
{{ Key display designs in Definition~\ref{def:general-design}, illustrated with $S^T=\{t_1,t_2,s_1,s_2\}$ and $S^C=\{s_1,s_2,c_1,c_2\}$ as in Figure~\ref{fig:nc-design-comparison}.}\label{tab:display-designs}}
{\begin{minipage}{\textwidth}
\centering
\footnotesize
\setlength{\tabcolsep}{4pt}
\begin{tabular}{@{}>{\raggedright\arraybackslash}p{3.0cm}>{\raggedright\arraybackslash}p{3.6cm}>{\raggedright\arraybackslash}p{4.4cm}>{\raggedright\arraybackslash}p{4.3cm}@{}}
\hline
\up\down Design & Notation & Each user sees & Example \\
\hline
\up User-side A/B test & $\xi_q^{\mathrm{AB}}=q\delta_{S^T}+(1-q)\delta_{S^C}$ & $S^T$ with probability $q$, else $S^C$ & $\{t_1,t_2,s_1,s_2\}$ or $\{s_1,s_2,c_1,c_2\}$ \\[3pt]
Deterministic interleaving & $\delta_{S^I}$ with $S^I\subseteq S^T\cup S^C$ & the same merged assortment $S^I$ & fixed subset, e.g., $\{t_1,t_2,s_1,c_1,c_2\}$ as in Figure~\ref{fig:nc-design-comparison-ie} or the two below \\[3pt]
$\bigcdot$~Symmetric difference & $\xi_{\mathrm{SD}}=\delta_{S^T\triangle S^C}$ & treatment-only and control-only items & $\{t_1,t_2,c_1,c_2\}$ \\[3pt]
$\bigcdot$~Union & $\xi_{\mathrm{U}}=\delta_{S^T\cup S^C}$ & all items in $S^T$ or $S^C$ & $\{t_1,t_2,s_1,s_2,c_1,c_2\}$ \\[3pt]
\down Probabilistic interleaving & e.g., $\tfrac12\xi_{\mathrm{SD}}+\tfrac12\xi_{\mathrm{U}}$ & a merged assortment drawn at random & $\{t_1,t_2,c_1,c_2\}$ or all six items, each with probability $\tfrac12$ \\
\hline
\end{tabular}
\end{minipage}}
{}
\end{table}

Next, we formalize the estimation side. For each user \(i\), let
\[
O_i
:=
\left(S_i,
\bigl(Y_{ij}(S_i)\bigr)_{j\in[M]}\right)
\] 
denote the user-level observation. For any choice model parameter \(\theta\in\Theta_{\mathcal{M}}\) and design \(\xi\), let \(P_{\theta,\xi}\) denote the induced distribution of \(O_i\). By Assumption~\ref{assumption:iid-user-choices} and the assignment mechanism above, \(O_i\overset{\mathrm{i.i.d.}}{\sim}P_{\theta_{0},\xi}\).
Given a display design \(\xi\), testing whether \(\ATER(\theta_{0};\bm r)>0\) does not require estimating \(\ATER(\theta_{0};\bm r)\) directly. Instead, on the estimation side we specify a real-valued functional \(\Psi(\cdot;\bm r)\) on distributions of \(O_i\), which defines the \emph{estimation target} \(\Psi(P_{\theta_{0},\xi};\bm r)\) under the population distribution \(P_{\theta_{0},\xi}\). Together, \(\bigl(\xi,\Psi(\cdot;\bm r)\bigr)\) forms a \emph{design--estimation pair}.  Because $\theta_{0}$ is unknown and the sign of the estimation target \(\Psi(P_{\theta_{0},\xi};\bm r)\) need not agree with the sign of \(\ATER(\theta_{0};\bm r)\), we introduce the following notion of validity, which requires sign agreement across all possible parameters \(\theta\in\Theta_{\mathcal{M}}\).

\begin{definition}[Validity of design--estimation pairs]
\label{def:reward-functional-validity}
A design--estimation pair
\(\bigl(\xi,\Psi(\cdot;\bm r)\bigr)\) is valid over
\(\mathcal M\) if
\begin{equation}
\operatorname{sgn}\!\left\{
\Psi(P_{\theta,\xi};\bm r)
\right\}
=
\operatorname{sgn}\!\left\{
\ATER(\theta;\bm r)
\right\}
\qquad
\forall \theta\in\Theta_{\mathcal{M}},
\label{eq:reward-functional-validity}
\end{equation}
where \(\operatorname{sgn}(x)\in\{-1,0,1\}\) denotes the sign function with \(\operatorname{sgn}(0)=0\). We call \(\Psi(\cdot;\bm r)\) a \emph{valid functional} for \(\xi\) over \(\mathcal M\) if \(\bigl(\xi,\Psi(\cdot;\bm r)\bigr)\) satisfies~\eqref{eq:reward-functional-validity}. We call \(\xi\) a \emph{valid design} for \(\bm r\) over \(\mathcal M\) if it admits a valid functional \(\Psi(\cdot;\bm r)\) over \(\mathcal M\).
\end{definition}
For any distribution \(P\) of \(O_i\) assigning positive probability to both \(S^T\) and \(S^C\), define the difference-in-means estimator as
\begin{equation}
\Psi^{\mathrm{DiM}}(P;\bm r)
:=
\E_{P}\left[R_i\mid S_i=S^T\right]
-
\E_{P}\left[R_i\mid S_i=S^C\right].
\label{eq:dim-functional}
\end{equation}
The following example shows that this functional is valid for the standard user-side A/B test over any class of choice models.

\begin{example}[Validity of user-side A/B tests with DiM]
\label{example:user-side-dim-validity}
Under the standard user-side A/B test \(\xi_q^{\mathrm{AB}}\), the independence of \(S_i\) from potential outcomes gives
\[
\begin{aligned}
\Psi^{\mathrm{DiM}}
\bigl(P_{\theta,\xi_q^{\mathrm{AB}}};\bm r\bigr)
= 
R_\theta(S^T;\bm r)-R_\theta(S^C;\bm r) 
 =
\ATER(\theta;\bm r),
\end{aligned}
\]
for every \(\theta\in\Theta_{\mathcal M}\). Because this identity relies only on random assignment to the treatment or control assortment, \(\bigl(\xi_q^{\mathrm{AB}}, \Psi^{\mathrm{DiM}}(\cdot;\bm r)\bigr)\) is valid over any class of choice models \(\mathcal M\).
\end{example}

In contrast to the standard user-side A/B test, the validity of other design--estimation pairs generally depends on the choice model class. To illustrate this, consider the simple-mean (SM) functional
\begin{equation}
\Psi^{\mathrm{SM}}(P;\bm r)
:=
\E_{P}\left[Q_i^R\right],
\label{eq:reward-simple-mean-functional}
\end{equation}
where \(Q_i^R\) is the simple score given in~\eqref{eq:simple-score}. 
For the symmetric-difference design $\xi_{\mathrm{SD}} = \delta_{S^T\triangle S^C}$, the following example shows that \(\bigl(\xi_{\mathrm{SD}}, \Psi^{\mathrm{SM}}(\cdot;\bm 1)\bigr)\) is valid over the MNL class. 

\begin{example}[Validity of SD with simple mean under MNL]
\label{example:mnl-sd-validity}
Under MNL, for any $\theta\in\Theta_{\mathrm{MNL}}$, write
\[
 w_T:=\sum_{j\in S^T\setminus S^C}w_j,
 \qquad w_C:=\sum_{j\in S^C\setminus S^T}w_j,
 \qquad w_S:=\sum_{j\in S^T\cap S^C}w_j.
\]
The simple-mean estimation target under the symmetric-difference
design and the average treatment effect on demand are given by
\[
 \Psi^{\mathrm{SM}}
 \bigl(P_{\theta,\xi_{\mathrm{SD}}};\bm 1\bigr)
 =\frac{w_T-w_C}{1+w_T+w_C},
 \qquad
 \ATED(\theta)
 =\frac{w_T-w_C}
 {(1+w_S+w_T)(1+w_S+w_C)}.
\]
Since both denominators are positive, the two quantities share the same sign. Hence \(\bigl(\xi_{\mathrm{SD}}, \Psi^{\mathrm{SM}}(\cdot;\bm 1)\bigr)\) is valid over the MNL class.
\end{example}

However, the same design--estimation pair is not valid over the broader random utility models (where each user selects the highest-utility alternative in $S\cup\{0\}$). For instance, under a deterministic preference ordering \(t\succ c\succ 0\succ\text{all other items}\) with \(t\in S^T\setminus S^C\) and \(c\in S^C\setminus S^T\), we have \(\ATED(\theta)=0\) whereas \(\Psi^{\mathrm{SM}}(P_{\theta,\xi_{\mathrm{SD}}};\bm 1)=1\). 

We now turn to constructing a test from observed data.
Given observations $O_1,\ldots,O_N$ under true parameter $\theta_{0}$ and design $\xi$, let
\(\widehat P_{N,\xi}\) denote their empirical distribution.
Replacing $P_{\theta_0,\xi}$ with $\widehat P_{N,\xi}$ yields the plug-in estimator $\Psi(\widehat P_{N,\xi};\bm r)$ of the estimation target $\Psi(P_{\theta_0,\xi};\bm r)$.
For the standard user-side A/B test, the plug-in estimator of the difference-in-means target is exactly the difference-in-means estimator given in~\eqref{eq:dim-statistic}. For any deterministic interleaving design, the plug-in estimator of the simple-mean target is exactly the sample mean of the simple scores given in~\eqref{eq:simple-mean-statistic}. 

In practical platform settings, treatment effects are typically small and statistical power is limited even at large sample sizes. To capture this regime and meaningfully compare valid procedures, we therefore introduce a local asymptotic framework under which asymptotic power remains nondegenerate.

\subsection{Local Asymptotic Framework}
\label{subsec:local-analysis}

In this section and Section~\ref{sec:homogeneous}, we test $H_0^R$ with a one-sided $z$-test: the test rejects when $\sqrt N\,\Psi(\widehat P_{N,\xi};\bm r)/\widehat\sigma_{\xi,\Psi}$ exceeds $z_{1-\alpha}:=\Phi^{-1}(1-\alpha)$, where $\Phi$ is the standard normal distribution function and $\widehat\sigma^2_{\xi,\Psi}/N$ estimates the variance of the estimator. To compare the power of such tests, we follow the standard local asymptotic approach \citep{vandervaart1998asymptotic} and consider small treatment effects---local alternatives $\{\theta_N\}$ satisfying
\begin{equation}
\theta_N\to\theta_\star,
\qquad
\sqrt N\,\ATER(\theta_N;\bm r)\to h>0,
\label{eq:positive-local-alternative}
\end{equation}
for some parameter $\theta_\star$ with zero ATE, i.e., $\theta_\star\in\Theta_0^R(\bm r):=\{\theta\in\Theta_{\mathcal M}:\ATER(\theta;\bm r)=0\}$.
This is the regime of platform experiments, in which effects are small and power stays strictly between $\alpha$ and one. Because the estimation target of an interleaving design need not equal the ATE, the power of its test also depends on how much of a small ATE the target captures, which we measure by the \emph{local sensitivity}
\begin{equation}
\lambda_{\xi,\Psi}(\{\theta_{N}\};\bm r):=\lim_{N\to\infty}\frac{\Psi(P_{\theta_N,\xi};\bm r)}{\ATER(\theta_N;\bm r)},
\label{eq:local-sensitivity}
\end{equation}
abbreviated $\lambda_{\xi,\Psi}$.
That is, the target is approximately $\lambda_{\xi,\Psi}$ times the ATE, and $\lambda_{\xi,\Psi}=1$ for the A/B test with the difference-in-means estimator.

Moreover, we call a design--estimation pair $\bigl(\xi,\Psi(\cdot;\bm r)\bigr)$ \emph{regular} at $\theta_\star$ if the observation distribution $P_{\theta,\xi}$ varies continuously with $\theta$ at $\theta_\star$ and the functional $\Psi(\cdot;\bm r)$ is continuously differentiable near $P_{\theta_\star,\xi}$ with non-degenerate variance (formally defined in Definition~\ref{def:regularity} in Appendix~\ref{app:local-asymptotic-framework}). Under regularity at $\theta_\star$, the plug-in estimator satisfies a central limit theorem under $\{\theta_N\}$
\begin{equation}
\sqrt{N}\bigl\{\Psi(\widehat P_{N,\xi};\bm r)-\Psi(P_{\theta_N,\xi};\bm r)\bigr\}
\xrightarrow{d}
\mathcal N\!\left(0,\sigma_{\xi,\Psi}^2(\theta_\star;\bm r)\right),
\label{eq:clt}
\end{equation}
with asymptotic variance $\sigma_{\xi,\Psi}^2(\theta_\star;\bm r)\in(0,\infty)$ (abbreviated $\sigma_{\xi,\Psi}^2$), and admits a consistent plug-in variance estimator $\widehat\sigma_{\xi,\Psi}^2\xrightarrow{p}\sigma_{\xi,\Psi}^2$ under $P_{\theta_N,\xi}$ (formally stated in Proposition~\ref{prop:asymptotic-normality} in Appendix~\ref{app:local-asymptotic-framework}). For a valid, regular procedure with a consistent variance estimator $\widehat\sigma_{\xi,\Psi}^2\xrightarrow{p}\sigma_{\xi,\Psi}^2$, the one-sided $z$-test asymptotically controls Type~I error at level $\alpha$ under $H_0^R$, and its power along $\{\theta_N\}$ converges to
\begin{equation}
1-\Phi\bigl(z_{1-\alpha}-h\,\kappa_{\xi,\Psi}\bigr),
\qquad
\kappa_{\xi,\Psi}:=\frac{\lambda_{\xi,\Psi}}{\sigma_{\xi,\Psi}},
\label{eq:local-efficacy}
\end{equation}
as formally established in Proposition~\ref{prop:local-level-power} in Appendix~\ref{app:local-asymptotic-framework}. Thus, asymptotic power depends on the procedure only through its \emph{efficacy} $\kappa_{\xi,\Psi}$, the signal per unit of ATE divided by the noise per user. Equivalently, the number of users needed to reach a given power is proportional to $1/\kappa_{\xi,\Psi}^2$, so a procedure with twice the squared efficacy needs half as many users. Validity and efficacy are the two criteria we use to compare procedures in the rest of the paper.

The following two examples compute the efficacy under IDM and MNL for user-side A/B tests with difference-in-means and general designs with the simple-mean estimator (see Appendix~\ref{app:local-asymptotic-framework} for the derivations). Throughout the paper, we abbreviate the subscript $(\xi_q^{\mathrm{AB}},\Psi^{\mathrm{DiM}})$ to $(q,\mathrm{DiM})$ and the subscript $(\xi,\Psi^{\mathrm{SM}})$ to $(\xi,\mathrm{SM})$. For $a\in\{T,C\}$, let $v_a(\theta;\bm r) := \Var_\theta\!\bigl(\sum_{j\in S^a} r_j Y_{ij}(S^a)\bigr)$ denote the potential reward variance under assortment $S^a$. 

\begin{example}[User-side A/B test with difference-in-means]
\label{example:local-user-side}
Let $\mathcal M \in \{\mathrm{IDM}, \mathrm{MNL}\}$, $q\in(0,1)$, and $\theta_\star\in\Theta_0^R(\bm r)$ satisfy $v_T(\theta_\star;\bm r) + v_C(\theta_\star;\bm r) > 0$.  For the balanced user-side A/B test ($q=1/2$), the efficacy is
\[
  \kappa_{1/2,\mathrm{DiM}}
  =
  \frac{1}{\sqrt{2\bigl\{v_T(\theta_\star;\bm r)+v_C(\theta_\star;\bm r)\bigr\}}}.
\]
If in addition $v_T(\theta_\star;\bm r) > 0$ and $v_C(\theta_\star;\bm r) > 0$, maximizing $\kappa_{q,\mathrm{DiM}}$ over $q\in(0,1)$ yields the optimal treatment probability $q_{\mathrm{DiM}}^{\mathrm{opt}}$ and maximum efficacy $\kappa_{\mathrm{opt},\mathrm{DiM}}$:
\[
  q_{\mathrm{DiM}}^{\mathrm{opt}}
  :=
  \frac{\sqrt{v_T(\theta_\star;\bm r)}}{\sqrt{v_T(\theta_\star;\bm r)}+\sqrt{v_C(\theta_\star;\bm r)}},
  \qquad
  \kappa_{\mathrm{opt},\mathrm{DiM}}
  =
  \frac{1}{\sqrt{v_T(\theta_\star;\bm r)}+\sqrt{v_C(\theta_\star;\bm r)}}.
\]
\end{example}

\begin{example}[General design with the simple-mean estimator]
\label{example:local-interleaving}
For $\mathcal M \in \{\mathrm{IDM}, \mathrm{MNL}\}$, a general design $\xi$, and $\theta_\star\in\Theta_0^R(\bm r)$ satisfying $\Var_{\theta_\star,\xi}(Q_i^R) > 0$, the local sensitivity and efficacy of the design $\xi$ paired with the simple-mean estimator are given by
\[
  \lambda_{\xi,\mathrm{SM}}
  =
  \lim_{N\to\infty}\frac{\E_{\theta_N,\xi}[Q_i^R]}{\ATER(\theta_N;\bm r)},
  \qquad
  \kappa_{\xi,\mathrm{SM}}
  =
  \frac{\lambda_{\xi,\mathrm{SM}}}{\sqrt{\Var_{\theta_\star,\xi}(Q_i^R)}}.
\]

\end{example}

\section{Optimal Designs in the Homogeneous Setting}
\label{sec:homogeneous}

We now apply the framework of Section~\ref{sec:model-framework} to evaluate and optimize the efficacy of valid design--estimation pairs when users are homogeneous and the treatment and control assortments $S^T$ and $S^C$ are fixed. 
We evaluate each procedure $(\xi,\Psi)$ via its \emph{asymptotic relative efficiency} \citep{vandervaart1998asymptotic} with respect to the balanced user-side A/B test $(\xi_{1/2}^{\mathrm{AB}},\Psi^{\mathrm{DiM}})$, given by the squared efficacy ratio $\kappa_{\xi,\Psi}^2/\kappa_{1/2,\mathrm{DiM}}^2$. This quantity equals the asymptotic ratio of the sample size required by the balanced user-side A/B test to that required by $(\xi,\Psi)$ to achieve the same asymptotic power. Because an experimenter must commit to a design before knowing the choice model parameter $\theta$, and for reward outcomes may need it to perform well across a class of reward vectors $\mathcal R\subseteq\mathbb R^M$, we adopt a maximin criterion that maximizes the worst-case relative efficiency.

To formalize this maximin criterion over a choice model class $\mathcal M$ and reward class $\mathcal R$, define for each $\bm r\in\mathcal R$ the set of regular interior null parameters
\begin{equation}
  \mathcal Z_{\mathcal M}(\bm r)
  := \Bigl\{\theta_\star\in\operatorname{int}(\Theta_{\mathcal M})\cap\Theta_0^R(\bm r)
  : \nabla_\theta\ATER(\theta_\star;\bm r)\ne\bm 0,\;
    v_T(\theta_\star;\bm r)>0,\;
    v_C(\theta_\star;\bm r)>0\Bigr\}.
  \label{eq:maximin-domain}
\end{equation}
The regularity conditions in the definition of $\mathcal Z_{\mathcal M}(\bm r)$ are mild, excluding only boundary and degenerate null points. See Lemma~\ref{lem:regular-null-domain} in Appendix~\ref{app:homogeneous-proofs} for exact characterizations under IDM and MNL across demand and reward outcomes.

\begin{definition}[Admissible design--estimation pairs]
\label{def:maximin-admissible-pairs}
Fix a choice model class $\mathcal M$ and a reward class $\mathcal R\subseteq\mathbb R^M$. A pair $(\xi,\Psi)$ consisting of a fixed design $\xi$ on $2^{S^T\cup S^C}$ and a functional $\Psi(\cdot;\bm r)$ defined for all $\bm r\in\mathcal R$ belongs to the admissible class $\mathcal A_{\mathcal M}(\mathcal R)$ if, for every $\bm r\in\mathcal R$:
\begin{enumerate}[label=(\roman*)]
  \item $\bigl(\xi,\Psi(\cdot;\bm r)\bigr)$ is valid over $\mathcal M$;
  \item $\bigl(\xi,\Psi(\cdot;\bm r)\bigr)$ is regular at every $\theta_\star\in\mathcal Z_{\mathcal M}(\bm r)$.
\end{enumerate}
\end{definition}

Although Definition~\ref{def:maximin-admissible-pairs} imposes only validity and regularity, the next lemma shows that under IDM and MNL these two properties automatically imply a well-defined local sensitivity at every regular interior null parameter, with both the local sensitivity and efficacy depending only on $\theta_\star$.

\begin{lemma}[Sequence-independent local sensitivity]
\label{lem:homogeneous-local-sensitivity}
Under $\mathcal M\in\{\mathrm{IDM},\mathrm{MNL}\}$, let $\theta_\star\in\mathcal Z_{\mathcal M}(\bm r)$, and suppose $\bigl(\xi,\Psi(\cdot;\bm r)\bigr)$ is valid over $\mathcal M$ and regular at $\theta_\star$. Then there exists a unique constant $\lambda_{\xi,\Psi}(\theta_\star;\bm r)\in[0,\infty)$ such that, for every local alternative sequence $\{\theta_N\}$ satisfying~\eqref{eq:positive-local-alternative} with limit $\theta_\star$,
\[
  \frac{\Psi(P_{\theta_N,\xi};\bm r)}{\ATER(\theta_N;\bm r)}
  \longrightarrow \lambda_{\xi,\Psi}(\theta_\star;\bm r).
\]

\end{lemma}

By Lemma~\ref{lem:homogeneous-local-sensitivity}, for any local alternative sequence $\{\theta_N\}$ converging to $\theta_\star$, the efficacy defined in~\eqref{eq:local-efficacy} depends only on the limit $\theta_\star$. We therefore suppress the sequence $\{\theta_N\}$ hereafter and write $\kappa_{\xi,\Psi}(\theta_\star;\bm r) := \lambda_{\xi,\Psi}(\theta_\star;\bm r)/\sigma_{\xi,\Psi}(\theta_\star;\bm r)$.

We next characterize optimal design--estimation pairs for two reward classes: demand effects with $\mathcal R=\{\bm 1\}$ in Section~\ref{subsec:homogeneous-demand}, and general reward effects with $\mathcal R=\mathbb R^M$ in Section~\ref{subsec:homogeneous-reward}.

\subsection{Demand Effects}
\label{subsec:homogeneous-demand}

We first consider demand outcomes. Our first main result characterizes the maximin asymptotic relative efficiency achievable over all admissible design--estimation pairs.

\begin{theorem}[Maximin asymptotic relative efficiency for demand effects]
\label{thm:maximin-demand}
Let $\mathcal M\in\{\mathrm{IDM},\mathrm{MNL}\}$ and $\mathcal R=\{\bm 1\}$. Then
\[
    \sup_{(\xi,\Psi)\in\mathcal A_{\mathcal M}(\{\bm 1\})}
    \inf_{\theta_\star\in\mathcal Z_{\mathcal M}(\bm 1)}
    \frac{\kappa_{\xi,\Psi}^2(\theta_\star;\bm 1)}{\kappa_{1/2,\mathrm{DiM}}^2(\theta_\star;\bm 1)}
    = 2.
\]
Moreover, a design $\xi$ attains this maximin value for some functional $\Psi$ with $(\xi,\Psi)\in\mathcal A_{\mathcal M}(\{\bm 1\})$ if and only if $\Pp_\xi\{S^T\triangle S^C \subseteq S_i\} = 1$, and every such design attains it with the simple-mean estimator $\Psi^{\mathrm{SM}}$.
\end{theorem}

Theorem~\ref{thm:maximin-demand} guarantees that any design that always displays $S^T\triangle S^C$ and uses the simple-mean estimator achieves at least twice the efficiency of balanced user-side A/B tests. Thus, both symmetric-difference and union designs, among many others, are maximin optimal. The next proposition strengthens this worst-case guarantee by identifying designs that are uniformly optimal across all $\theta_\star\in\mathcal Z_{\mathcal M}(\bm 1)$.

\begin{proposition}[Uniform optimality in efficacy]
\label{prop:demand-uniform-optimality}
Let $\mathcal M\in\{\mathrm{IDM},\mathrm{MNL}\}$. For every $\theta_\star\in\mathcal Z_{\mathcal M}(\bm 1)$ and every pair $\bigl(\xi,\Psi(\cdot;\bm 1)\bigr)$ valid over $\mathcal M$ and regular at $\theta_\star$,
\[
  \kappa_{\xi,\Psi}^2(\theta_\star;\bm 1)
  \le \kappa_{\xi_{\mathrm{SD}},\mathrm{SM}}^2(\theta_\star;\bm 1).
\]
Under IDM, a design $\xi$ can attain this upper bound if and only if $\Pp_\xi\{S^T\triangle S^C \subseteq S_i\} = 1$, and every such design attains it with $\Psi^{\mathrm{SM}}$. Under MNL, $\xi_{\mathrm{SD}}$ is the unique design that can attain it.
\end{proposition}

Proposition~\ref{prop:demand-uniform-optimality} shows that the symmetric-difference design is the unique uniformly optimal design under MNL. Shared items compete with the exclusive items and dilute the demand contrast, although this effect vanishes in the worst-case limit of Theorem~\ref{thm:maximin-demand}. We therefore recommend the symmetric-difference interleaving design for estimating the demand effect.

\subsection{Reward Effects}
\label{subsec:homogeneous-reward}

We next extend the analysis from demand to general reward outcomes.
Under IDM, because selections remain independent across items, shared items continue to cancel in $Q_i^R$ for any $\bm r \in \mathbb{R}^M$, so all results of Section~\ref{subsec:homogeneous-demand} carry over directly (see Appendix~\ref{app:idm-rewards}). 
However, under MNL, the optimal design--estimation pair $(\xi_{\mathrm{SD}},\Psi^{\mathrm{SM}})$ for demand effects is no longer even valid for general reward effects. The following proposition characterizes the exact condition under which a design admits a valid functional across general rewards.

\begin{proposition}[Characterization of valid designs for rewards under MNL]
\label{prop:mnl-reward-identification}
Under MNL, a design $\xi$ admits a valid functional $\Psi(\cdot;\bm r)$ for every $\bm r\in\mathbb R^M$ if and only if
\[
  \Pp_\xi\{j\in S_i\} > 0 \qquad \forall j\in S^T\cup S^C.
\]
\end{proposition}

Proposition~\ref{prop:mnl-reward-identification} implies that every item in $S^T\cup S^C$ must be displayed with positive probability to preserve validity across general reward outcomes. In particular, within the class of deterministic interleaving designs, the union design is the unique valid design. To build intuition, the following example illustrates why omitting shared items breaks validity under the symmetric-difference design.

\begin{example}[Invalidity of SD for rewards under MNL]
\label{example:mnl-reward-nonidentification}
Let $S^T=\{t,s\}$ and $S^C=\{c,s\}$ with rewards $r_t=5$, $r_c=3$, and $r_s=0$, and consider two MNL parameters $\theta_1,\theta_2$ sharing $w_t=1$ and $w_c=2$ but differing in $w_s(\theta_1)=1$ versus $w_s(\theta_2)=5$. Because $\xi_{\mathrm{SD}}$ displays only $\{t,c\}$, it yields $P_{\theta_1,\xi_{\mathrm{SD}}} = P_{\theta_2,\xi_{\mathrm{SD}}}$. Yet
\[
  \ATER(\theta;\bm r)
  = \frac{5}{2+w_s(\theta)} - \frac{6}{3+w_s(\theta)}
  = \frac{3-w_s(\theta)}{\{2+w_s(\theta)\}\{3+w_s(\theta)\}},
\]
so $\ATER(\theta_1;\bm r) = 1/6 > 0$ whereas $\ATER(\theta_2;\bm r) = -1/28 < 0$. Hence no functional is valid for $\xi_{\mathrm{SD}}$ under MNL for this reward vector.
\end{example}

By Proposition~\ref{prop:mnl-reward-identification}, the unique valid deterministic interleaving design across $\mathbb R^M$ is the union design $\xi_{\mathrm{U}} = \delta_{S^T\cup S^C}$.  We then consider the functionals associated with the design.
Define the filtering indicators $F_i^T := \ind\{\sum_{j\in S^C\setminus S^T}Y_{ij}(S_i)=0\}$ and $F_i^C := \ind\{\sum_{j\in S^T\setminus S^C}Y_{ij}(S_i)=0\}$, where $F_i^T$ indicates that user $i$ does not select any control-only item, and $F_i^C$ is defined symmetrically. By the independence of irrelevant alternatives (IIA) property of MNL \citep{mcfadden1974measurement}, conditioning on $F_i^a=1$ recovers the choice distribution under $S^a$ ($a\in\{T,C\}$), motivating the \emph{filtered difference-in-means (FDiM) functional}
\begin{equation}
  \Psi^{\mathrm{FDiM}}(P;\bm r)
  := \frac{\E_P[F_i^T R_i^T]}{\E_P[F_i^T]}
   - \frac{\E_P[F_i^C R_i^C]}{\E_P[F_i^C]}.
  \label{eq:fdim-functional}
\end{equation}

Abbreviate the subscript $(\xi_{\mathrm{U}},\Psi^{\mathrm{FDiM}})$ to $(\xi_{\mathrm{U}},\mathrm{FDiM})$. The next proposition shows that $(\xi_{\mathrm{U}},\Psi^{\mathrm{FDiM}})$ is valid and regular across $\mathbb R^M$ and that every valid, regular functional under $\xi_{\mathrm{U}}$ achieves the same efficacy as $\Psi^{\mathrm{FDiM}}$.

\begin{proposition}[Equivalence of valid functionals under $\xi_{\mathrm{U}}$]
\label{prop:fdim-functional-optimality}
If the functional $\Psi(\cdot;\bm r)$ is valid over the $\mathrm{MNL}$ space and regular at $\theta_\star$, for every $\bm r\in\mathbb R^M$ and every $\theta_\star\in\mathcal Z_{\mathrm{MNL}}(\bm r)$, we have
\[
  \kappa_{\xi_{\mathrm{U}},\Psi}(\theta_\star;\bm r)
  = \kappa_{\xi_{\mathrm{U}},\mathrm{FDiM}}(\theta_\star;\bm r).
\]
\end{proposition}

In particular, any valid, regular functional under $\xi_{\mathrm{U}}$ is a strictly positive multiplicative transformation of $\Psi^{\mathrm{FDiM}}$ on $\{P_{\theta,\xi_{\mathrm{U}}}:\theta\in\Theta_{\mathrm{MNL}}\}$, i.e., $\Psi(P;\bm r) = c(P)\,\Psi^{\mathrm{FDiM}}(P;\bm r)$ with $c(P) > 0$.

In fact, neither the union design paired with the filtered difference-in-means estimator nor standard user-side A/B testing uniformly dominates the other across all MNL parameters and reward vectors. Nevertheless, we show that the union design strictly outperforms a user-side A/B test whenever its effective sample fractions for treatment and control exceed the corresponding user-side allocation probabilities. 
Intuitively, the union design gains efficiency by reusing users who select a shared item or the outside option; see the details in Proposition~\ref{prop:u-dominance} (Appendix~\ref{app:homogeneous-proofs}).

\section{Extension to the Heterogeneous User Setting}
\label{sec:heterogeneous}

We now extend our framework to a heterogeneous setting in which both user preferences and recommended assortments vary across users, whose contexts are observed. We first present the contextual setup, designs, estimators, and covariate-adjusted user-side A/B tests. We then develop a general context-weighting framework, characterizing the optimal weights that maximize asymptotic power and constructing a feasible, asymptotically valid test with data-driven weights when local sensitivities are unknown. Finally, we specialize these results to demand and reward effects under contextual IDM and MNL.

\subsection{Setup}
\label{subsec:context-designs-functionals}

Suppose each user $i$ has an observed context $X_i \in \mathcal X$, where $\mathcal X$ is a finite discrete context space with cardinality $|\mathcal X| < \infty$ and $P_X(x) := \Pp\{X_i = x\} > 0$ for every $x \in \mathcal X$. User contexts and potential outcomes remain independent and identically distributed across users. At each context $x \in \mathcal X$, the treatment and control algorithms recommend fixed assortments $S^T(x)$ and $S^C(x)$ satisfying $|S^T(x)| = |S^C(x)|$ and $S^T(x) \neq S^C(x)$. For any assortment $S \subseteq [M]$ and $j \in S \cup \{0\}$, write
\[
  P_\theta(j \mid S, x) := \Pp_\theta\{Y_{ij}(S)=1 \mid X_i=x\}
\]
for the conditional choice probability under parameter $\theta \in \Theta_{\mathcal M}$. Conditional on $X_i = x$, the contextual IDM class assumes independent item selections with probabilities $p_j(\theta|x) \in [0,1]$, whereas the contextual MNL class assigns positive item weights $w_j(\theta|x) > 0$ with outside-option weight $w_0(\theta|x) \equiv w_0 = 1$, with $\theta$ collecting these context-specific parameters in $\Theta_{\mathrm{IDM}} := [0,1]^{M\cdot|\mathcal X|}$ and $\Theta_{\mathrm{MNL}} := (0,\infty)^{M\cdot|\mathcal X|}$, respectively. We remark that the contextual MNL model is quite flexible, as it can approximate the aggregate choice probabilities of any random utility model arbitrarily closely  \citep{mcfadden2000mixed,chang2026approximating}.

Fix a reward vector $\bm r \in \mathbb R^M$. For any assortment $S \subseteq [M]$ and context $x \in \mathcal X$, define the conditional expected reward as
\[
  R_\theta(S;\bm r, x)
  := \E_\theta\!\left[\sum_{j\in S} r_j Y_{ij}(S) \,\middle|\, X_i=x\right]
  = \sum_{j\in S} r_j P_\theta(j\mid S, x),
\]
which reduces to the conditional expected demand when $\bm r = \bm 1$.
The conditional average treatment effect on reward at context $x$ and its population average are defined as
\begin{align*}
  \tau_\theta^R(x;\bm r)
  &:= R_\theta\bigl(S^T(x);\bm r, x\bigr) - R_\theta\bigl(S^C(x);\bm r, x\bigr),\\
  \ATER(\theta;\bm r)
  &:= \E_X\!\bigl[\tau_\theta^R(X;\bm r)\bigr]
   = \sum_{x\in\mathcal X} P_X(x)\,\tau_\theta^R(x;\bm r).
\end{align*}
Setting $\bm r = \bm 1$ yields the population demand effect $\ATED(\theta) := \ATER(\theta;\bm 1)$. Given the offered assortment $S_i \subseteq S^T(X_i)\cup S^C(X_i)$, the observed user-level outcomes extend Section~\ref{sec:model-framework} directly as
\[
  R_i := \sum_{j\in S_i} r_j Y_{ij}(S_i)
  \qquad\text{and}\qquad
  R_i^a := \sum_{j\in S_i\cap S^a(X_i)} r_j Y_{ij}(S_i),
  \qquad a \in \{T,C\}.
\]

In the heterogeneous setting, an experimental design $\xi$ maps each pair of assortments $\bigl(S^T(x), S^C(x)\bigr)$ to a display distribution $\xi_x := \xi\bigl(S^T(x), S^C(x)\bigr)$ on $2^{S^T(x)\cup S^C(x)}$, so that $S_i \mid X_i=x \sim \xi_x$, independent of potential outcomes. Standard user-side A/B tests and deterministic interleaving designs extend correspondingly. 

The user-level observation is $(O_i, X_i)$, where $O_i := \bigl(S_i, (Y_{ij}(S_i))_{j\in[M]}\bigr)$. Let $P_{\theta,\xi_x}$ denote the conditional distribution of $O_i$ given $X_i=x$ under parameter $\theta$ and induced design $\xi_x$, and let $P^{X}_{\theta,\xi}$ denote the resulting joint distribution of $(O_i, X_i)$:
\[
  P^{X}_{\theta,\xi}(o, x) := \Pp_{\theta,\xi}\{O_i=o, X_i=x\} = P_X(x)\,P_{\theta,\xi_x}(o).
\]
A contextual functional $\widetilde\Psi(\cdot;\bm r)$ maps the joint distribution of $(O_i,X_i)$ to $\mathbb R$. Throughout this section, we use a tilde to denote quantities that account for user context.

In this heterogeneous setting, analysis becomes substantially more delicate when conditional treatment effects have opposite signs and cancel across contexts. Following standard practice in the experimental design literature \citep{weng2024experimental,johari2024does}, we therefore focus on a contextwise sharp null and local alternatives with a common positive sign across contexts, as formalized below.

\begin{assumption}[Contextwise sharp null and positive local alternatives]
\label{assumption:context-local-direction}
The limiting parameter $\theta_\star \in \Theta_{\mathcal M}$ satisfies the contextwise sharp null
\[
  \tau_{\theta_\star}^R(x;\bm r) = 0 \qquad \forall x \in \mathcal X,
\]
and the local alternative sequence $\{\theta_N\} \subseteq \Theta_{\mathcal M}$ satisfies
\[
  \theta_N \to \theta_\star,
  \qquad
  \sqrt{N}\,\ATER(\theta_N;\bm r) \to h > 0,
  \qquad
  \tau_{\theta_N}^R(x;\bm r) > 0 \quad \forall x \in \mathcal X \text{ and all sufficiently large } N.
\]
\end{assumption}

Intuitively, Assumption~\ref{assumption:context-local-direction} allows the magnitude of the treatment effect to vary across user contexts, while requiring its direction to be homogeneous---that is, the treatment uniformly improves (or worsens) outcomes across all contexts, rather than helping some user groups while hurting others.

The interleaving designs and their associated estimators discussed in the homogeneous setting (Section~\ref{sec:homogeneous}) can be directly applied to the heterogeneous setting without accounting for user context. However, these designs are not power-optimal and can even perform worse than standard user-side A/B tests. The following example illustrates such a case for testing demand effects.
\begin{example}[Unweighted SD vs.\ A/B tests under heterogeneity]
\label{example:heterogeneous-sd-vs-ab}
Consider a contextual MNL demand setting with two user contexts, $\mathcal X = \{x_1, x_2\}$, accounting for $10\%$ and $90\%$ of traffic, and singleton assortments $S^T(x)=\{t\}$ and $S^C(x)=\{c\}$. At the sharp null, items have moderate baseline weights in $x_1$ ($w_t=w_c=1$) and high baseline weights in $x_2$ ($w_t=w_c=50$). Under a positive local alternative that increases $w_t$ by $N^{-1/2}$ in $x_1$ and by $0.1 N^{-1/2}$ in $x_2$, Figure~\ref{fig:heterogeneous-sd-vs-ab} compares unweighted symmetric-difference interleaving with the standard balanced user-side A/B test. Unweighted interleaving achieves efficacy $\kappa_{\xi_{\mathrm{SD}},\mathrm{SM}} \approx 1.40$, strictly below $\kappa_{1/2,\mathrm{DiM}} \approx 1.99$ for the standard user-side A/B test. 
\end{example}

\begin{figure}[!htbp]
\tikzset{
  wthcard/.style={rectangle, rounded corners=4pt, draw=diagborder, fill=diagfill, line width=0.8pt},
  wthhead/.style={font=\fontsize{9}{10.5}\selectfont\sffamily\bfseries, text=black!80},
  wthsub/.style={font=\scriptsize, text=black!75},
  wthrow/.style={font=\fontsize{9}{10.5}\selectfont\sffamily\bfseries, text=black!80, anchor=west, align=left},
  wthrowsub/.style={font=\scriptsize, text=black!75, anchor=west, align=left},
  wthtxt/.style={font=\scriptsize, text=black!80},
  wthpct/.style={font=\scriptsize, text=white},
  wthtile/.style={rectangle, rounded corners=1pt, minimum width=0.30cm, minimum height=0.30cm, inner sep=0pt, text=white, font=\scriptsize},
  wtht/.style={wthtile, fill=diagtreat},
  wthc/.style={wthtile, fill=diagctrl},
}
\newcommand{\wthbar}[9]{\pgfmathsetmacro{\wthA}{#1+#5*#4}\pgfmathsetmacro{\wthB}{#1+(#5+#6)*#4}\pgfmathsetmacro{\wthE}{#1+#4}\fill[black!13] (#1,{#2-#3/2}) rectangle (\wthE,{#2+#3/2});
  \fill[diagtreat] (#1,{#2-#3/2}) rectangle (\wthA,{#2+#3/2});
  \fill[diagctrl] (\wthA,{#2-#3/2}) rectangle (\wthB,{#2+#3/2});
  \pgfmathparse{#5>0 && #6>0 ? 1 : 0}\ifnum\pgfmathresult=1
    \draw[white, line width=0.4pt] (\wthA,{#2-#3/2}) -- (\wthA,{#2+#3/2});
  \fi
  \draw[white, line width=0.4pt] (\wthB,{#2-#3/2}) -- (\wthB,{#2+#3/2});
  \node[wthpct] at ({(#1+\wthA)/2},#2) {#7};
  \node[wthpct] at ({(\wthA+\wthB)/2},#2) {#8};
  \node[wthpct, text=black!70] at ({(\wthB+\wthE)/2},#2) {#9};
}
\FIGURE
{\begin{tikzpicture}[font=\scriptsize]
\draw[wthcard] (2.55,1.12) rectangle (6.95,4.40);
  \draw[wthcard] (7.15,1.12) rectangle (11.55,4.40);
  \node[wthhead] at (4.75,4.11) {Context $x_1$};
  \node[wthsub]  at (4.75,3.77) {10\% of users, 99.9\% of the ATE};
  \node[wthhead] at (9.35,4.11) {Context $x_2$};
  \node[wthsub]  at (9.35,3.77) {90\% of users, 0.1\% of the ATE};
  \draw[black!25, line width=0.5pt] (2.70,3.54) -- (6.80,3.54) (7.30,3.54) -- (11.40,3.54);
  \draw[black!25, densely dashed, line width=0.5pt] (2.70,2.46) -- (6.80,2.46) (7.30,2.46) -- (11.40,2.46);
\node[wthrow] at (-0.70,3.17) {User-side A/B test};
  \node[wthrowsub] at (-0.70,2.82) {half are offered $t$, half $c$};
  \node[wthrow] at (-0.70,2.18) {SD interleaving};
  \node[wthrowsub, anchor=north west] at (-0.70,2.00) {every user is offered both;\\[1pt]score $+1$ for $t$, $-1$ for $c$};
\node[wtht] at (3.01,3.18) {$t$};
  \wthbar{3.40}{3.18}{0.30}{3.35}{0.5238}{0}{52\%}{}{}
  \node[wthc] at (3.01,2.80) {$c$};
  \wthbar{3.40}{2.80}{0.30}{3.35}{0}{0.5}{}{50\%}{}
  \node[wtht] at (7.61,3.18) {$t$};
  \wthbar{8.00}{3.18}{0.30}{3.35}{0.980396}{0}{98.040\%}{}{}
  \node[wthc] at (7.61,2.80) {$c$};
  \wthbar{8.00}{2.80}{0.30}{3.35}{0}{0.980392}{}{98.039\%}{}
\node[wtht] at (2.85,2.02) {$t$};
  \node[wthc] at (3.17,2.02) {$c$};
  \wthbar{3.40}{2.02}{0.40}{3.35}{0.3548}{0.3226}{35\%}{32\%}{32\%}
  \node[wthtxt] at (4.75,1.50) {7\% of the noise};
  \node[wtht] at (7.45,2.02) {$t$};
  \node[wthc] at (7.77,2.02) {$c$};
  \wthbar{8.00}{2.02}{0.40}{3.35}{0.495099}{0.495000}{49.510\%}{49.500\%}{}
  \node[wthtxt] at (9.35,1.50) {93\% of the noise};
\node[wthhead, anchor=west] at (11.85,4.11) {All users weighted equally};
  \node[wthsub, anchor=west]  at (11.85,3.77) {efficacy ($\kappa$)};
  \fill[abdimcolor!90, rounded corners=1.5pt] (11.85,2.82) rectangle ({11.85+1.99*1.5},3.16);
  \node[font=\scriptsize\bfseries, text=white, anchor=east] at ({11.85+1.99*1.5-0.08},2.99) {1.99};
  \fill[iesdcolor!85, rounded corners=1.5pt] (11.85,1.85) rectangle ({11.85+1.40*1.5},2.19);
  \node[font=\scriptsize\bfseries, text=white, anchor=east] at ({11.85+1.40*1.5-0.08},2.02) {1.40};
\begin{scope}[shift={(2.95,0.78)}]
    \fill[diagtreat] (0,-0.09) rectangle (0.30,0.09); \node[wthtxt, anchor=west] at (0.34,0) {selects $t$};
    \fill[diagctrl] (1.86,-0.09) rectangle (2.16,0.09); \node[wthtxt, anchor=west] at (2.20,0) {selects $c$};
    \fill[black!13] (3.72,-0.09) rectangle (4.02,0.09); \node[wthtxt, anchor=west] at (4.06,0) {outside option};
    \node[wtht, minimum width=0.24cm, minimum height=0.24cm, font=\tiny] at (6.30,0) {$t$};
    \node[wthc, minimum width=0.24cm, minimum height=0.24cm, font=\tiny] at (6.58,0) {$c$};
    \node[wthtxt, anchor=west] at (6.75,0) {items offered};
  \end{scope}
\end{tikzpicture}}
{Unweighted symmetric-difference interleaving can lose to standard user-side A/B tests under user heterogeneity.\label{fig:heterogeneous-sd-vs-ab}}
{An illustration of Example~\ref{example:heterogeneous-sd-vs-ab}. The bars show the probabilities of selecting $t$, $c$, or the outside option under the local alternative evaluated at $N=100$, where $w_t=1.1$ and $w_c=1$ in $x_1$, $w_t=50.01$ and $w_c=50$ in $x_2$, and $w_0=1$. In $x_2$, the treatment effect is very small. In unweighted SD interleaving, the variance of the estimator is aggregated across the two contexts: users in $x_2$ split nearly evenly between $t$ and $c$, so almost all of them score $+1$ or $-1$, and this context contributes 93\% of the noise but only 0.1\% of the ATE. In the A/B test, users in $x_2$ select the offered item almost deterministically and add relatively little noise. The reported efficacies $\kappa_{1/2,\mathrm{DiM}} \approx 1.99$ and $\kappa_{\xi_{\mathrm{SD}},\mathrm{SM}} \approx 1.40$ are the asymptotic values as $N \to \infty$.}
\end{figure}

Intuitively, the high-traffic context $x_2$ is already near-saturated, so it generates almost no demand lift yet contributes large interleaving noise as users split nearly evenly between $t$ and $c$; by contrast, under user-side A/B testing, users in $x_2$ purchase almost deterministically in either arm, keeping variance low and preserving the signal from the rarer, decisive context $x_1$.

The phenomenon illustrated in Example~\ref{example:heterogeneous-sd-vs-ab} motivates us to leverage user contextual information and propose a new weighted estimator. Specifically, given any within-context functional $\Psi(\cdot;\bm r)$ from Section~\ref{sec:model-framework} and a fixed nonnegative context weight function $\gamma : \mathcal X \to [0,\infty)$, we define the context-weighted functional
\begin{equation}
  \widetilde\Psi^\gamma(P^{X}_{\theta,\xi};\bm r)
  := \E_X\!\bigl[\gamma(X)\,\Psi(P_{\theta,\xi_X};\bm r)\bigr]
  = \sum_{x\in\mathcal X} P_X(x)\,\gamma(x)\,\Psi(P_{\theta,\xi_x};\bm r).
  \label{eq:context-weighted-functional}
\end{equation}
Setting $\gamma \equiv 1$ yields the unweighted contextual functional $\widetilde\Psi^{1}(P^{X}_{\theta,\xi};\bm r) := \E_X[\Psi(P_{\theta,\xi_X};\bm r)]$.

Similar to the definition of validity in the homogeneous setting (Definition~\ref{def:reward-functional-validity}), we define validity in the heterogeneous setting as follows.
\begin{definition}[Validity in the heterogeneous setting]
\label{def:context-design-functional-validity}
A design--estimation pair $\bigl(\xi,\widetilde\Psi(\cdot;\bm r)\bigr)$ is \emph{valid} over $\mathcal M$ if, for every full-support distribution $P_X$ on $\mathcal X$ (i.e., $P_X(x)>0$ for all $x\in\mathcal X$),
\[
  \operatorname{sgn}\!\left\{\widetilde\Psi(P^{X}_{\theta,\xi};\bm r)\right\}
  = \operatorname{sgn}\!\left\{\ATER(\theta;\bm r)\right\}
  \qquad \forall \theta \in \Theta_{\mathcal M}.
\]
\end{definition}

To define the finite-sample estimators, we introduce the following notations.
Let $\widehat P_{N,\xi}^{X} := N^{-1}\sum_{i=1}^N \delta_{(O_{i}, X_i)}$ denote the joint empirical distribution. For each $x \in \mathcal X$ with $n_x := \sum_{i=1}^N \ind\{X_i=x\} > 0$, let $\widehat p_x := n_x/N$ and $\widehat P_{N,\xi_x} := n_x^{-1}\sum_{i:X_i=x} \delta_{O_{i}}$, so that the plug-in estimator associated with~\eqref{eq:context-weighted-functional} is
\[
  \widetilde\Psi^\gamma(\widehat P_{N,\xi}^{X};\bm r) = \sum_{x\in\mathcal X} \widehat p_x\,\gamma(x)\,\Psi(\widehat P_{N,\xi_x};\bm r).
\]

As a baseline in the heterogeneous setting, consider the standard user-side A/B test $\xi_q^{\mathrm{AB}}$. Under this design, the plug-in estimator associated with $\widetilde\Psi^{\mathrm{DiM}}(\cdot;\bm r)$, the unweighted ($\gamma \equiv 1$) contextual functional induced by $\Psi^{\mathrm{DiM}}$ in~\eqref{eq:dim-functional}, is the covariate-adjusted difference-in-means estimator
\begin{equation}
  \widehat{\mathrm{ATE}}_{\mathrm{DiM},X}^R
  := \sum_{x\in\mathcal X} \widehat p_x \bigl\{\overline R_T(x) - \overline R_C(x)\bigr\},
  \label{eq:adjusted-ab-estimator}
\end{equation}
where 
\begin{align*}
\overline R_T(x) &:= \sum_{i=1}^N \ind\{X_i=x\} Z_i R_i \big/ \sum_{i=1}^N \ind\{X_i=x\} Z_i\text{ and } \\
\overline R_C(x) &:= \sum_{i=1}^N \ind\{X_i=x\}(1-Z_i) R_i \big/ \sum_{i=1}^N \ind\{X_i=x\}(1-Z_i).
\end{align*}
This is the stratified estimator, which is well-studied in the causal inference literature \citep{miratrix2013adjusting, imbens2015causal}.
For $a \in \{T,C\}$, let $v_a(\theta;\bm r, x) := \Var_\theta\bigl(\sum_{j\in S^a(x)} r_j Y_{ij}(S^a(x)) \mid X_i=x\bigr)$ denote the conditional potential reward variance at context $x$. For covariate-adjusted user-side A/B tests with the optimal treatment assignment probability
\begin{equation}
    \widetilde q_{\mathrm{DiM}}^{\mathrm{opt}}
    := \frac{\sqrt{\E_X[v_T(\theta_\star;\bm r,X)]}}
             {\sqrt{\E_X[v_T(\theta_\star;\bm r,X)]} + \sqrt{\E_X[v_C(\theta_\star;\bm r,X)]}},
    \label{eq:adjusted-ab-oracle}
\end{equation} we have the optimal efficacy $\widetilde\kappa_{\mathrm{opt},\mathrm{DiM}} := \widetilde\sigma_{\mathrm{opt},\mathrm{DiM}}^{-1}(\theta_\star;\bm r)$, where 
\begin{equation*}
    \widetilde{\sigma}_{\mathrm{opt},\mathrm{DiM}}^2(\theta_\star;\bm r)
    := \Var_X\!\bigl(\tau_{\theta_\star}^R(X;\bm r)\bigr)
      + \left(\sqrt{\E_X[v_T(\theta_\star;\bm r,X)]} + \sqrt{\E_X[v_C(\theta_\star;\bm r,X)]}\right)^2.
\end{equation*}
The derivation follows from the standard theory of stratified estimators. See \ref{proof:adjusted-ab} for details.

\subsection{Optimal Context Weighting}
\label{subsec:optimal-context-weighting}

In this subsection, we develop a general context-weighting theory for arbitrary within-context pairs $\bigl(\xi_x, \Psi(\cdot;\bm r)\bigr)$. We first characterize the optimal context weights that maximize asymptotic power, and we then construct a feasible, asymptotically valid test with data-driven weights that requires neither prior knowledge of context-specific local sensitivities nor conditional variances.

Analogously to Definition~\ref{def:regularity} (in Appendix~\ref{app:local-asymptotic-framework}) and the local sensitivity in~\eqref{eq:local-sensitivity}, we impose the following within-context regularity and local sensitivity condition.

\begin{assumption}[Contextwise regularity and local sensitivity]
\label{assumption:context-score-local}
Along the local alternative sequence $\{\theta_N\}$ in Assumption~\ref{assumption:context-local-direction}, for every $x \in \mathcal X$:
\begin{enumerate}[label=(\roman*)]
  \item the within-context pair $\bigl(\xi_x,\Psi(\cdot;\bm r)\bigr)$ is regular at $\theta_\star$ with influence function $\phi_{\xi_x,\Psi}(\cdot;\theta_\star,\bm r)$ and asymptotic variance
  \[
    v_{\xi,\Psi}(x) := \sigma_{\xi_x,\Psi}^2(\theta_\star;\bm r) \in (0,\infty);
  \]
  \item $\Psi(P_{\theta_\star,\xi_x};\bm r) = 0$, and there exists a strictly positive local sensitivity $\lambda_{\xi,\Psi}(x) \in (0,\infty)$ along $\{\theta_N\}$ such that
  \begin{equation}
    \frac{\Psi(P_{\theta_N,\xi_x};\bm r)}{\ATER(\theta_N;\bm r)}
    \longrightarrow \lambda_{\xi,\Psi}(x).
    \label{eq:conditional-score-local}
  \end{equation}
\end{enumerate}
\end{assumption}

The next theorem establishes the asymptotic distribution of the plug-in context-weighted estimator for any fixed weight function $\gamma$ and characterizes the optimal context weights maximizing efficacy.

\begin{theorem}[Asymptotic distribution and optimal context weighting]
\label{thm:context-weight}
Under Assumptions~\ref{assumption:context-local-direction} and~\ref{assumption:context-score-local}, the following hold.
\begin{enumerate}[label=(\roman*)]
  \item \textbf{Asymptotic distribution and efficacy.} For every fixed nonnegative, nonzero weight function $\gamma:\mathcal X\to[0,\infty)$, the pair $\bigl(\xi,\widetilde\Psi^\gamma(\cdot;\bm r)\bigr)$ is regular at $\theta_\star$ on $\mathcal O\times\mathcal X$ with asymptotic variance $\bigl(\widetilde\sigma_{\xi,\Psi}^{\gamma}(\theta_\star;\bm r)\bigr)^2 := \E_X[\gamma(X)^2 v_{\xi,\Psi}(X)] > 0$. For any consistent variance estimator $\bigl(\widehat{\widetilde\sigma}_{\xi,\Psi}^{\gamma}\bigr)^2 \xrightarrow{p} \bigl(\widetilde\sigma_{\xi,\Psi}^{\gamma}(\theta_\star;\bm r)\bigr)^2$ under $P_{\theta_N,\xi}^X$,
  \begin{equation}
    \frac{\sqrt{N}\,\widetilde\Psi^\gamma(\widehat P_{N,\xi}^X;\bm r)}{\widehat{\widetilde\sigma}_{\xi,\Psi}^{\gamma}}
    \xrightarrow{d} \mathcal N\bigl(h\,\widetilde\kappa_{\xi,\Psi}^{\gamma}, 1\bigr),
    \qquad
    \widetilde\kappa_{\xi,\Psi}^{\gamma} := \frac{\E_X[\gamma(X)\lambda_{\xi,\Psi}(X)]}{\sqrt{\E_X[\gamma(X)^2 v_{\xi,\Psi}(X)]}}.
    \label{eq:context-weight-limit}
  \end{equation}

  \item \textbf{Optimal context weighting.} Among all fixed nonnegative, nonzero weight functions, $\widetilde\kappa_{\xi,\Psi}^{\gamma}$ is maximized by
  \begin{equation}
    \gamma^*(x) \propto \frac{\lambda_{\xi,\Psi}(x)}{v_{\xi,\Psi}(x)},
\label{eq:optimal-context-weight}
  \end{equation}
  with strict improvement over unweighted aggregation ($\gamma\equiv 1$) unless $\lambda_{\xi,\Psi}(x)/v_{\xi,\Psi}(x)$ is constant across $x\in\mathcal X$.
\end{enumerate}
\end{theorem}

Theorem~\ref{thm:context-weight} shows that the optimal context weight $\gamma^*(x)$ is proportional to the ratio of the context-specific local sensitivity $\lambda_{\xi,\Psi}(x)$ to the conditional variance $v_{\xi,\Psi}(x)$. In practice, both $v_{\xi,\Psi}(x)$ and $\lambda_{\xi,\Psi}(x)$ are unknown. Let $\widehat v_{\xi,\Psi}(x)$ be a variance estimator computed from the context-$x$ observations. Replacing $\lambda_{\xi,\Psi}(x)$ in~\eqref{eq:optimal-context-weight} with the empirical magnitude $|\Psi(\widehat P_{N,\xi_x};\bm r)|$ and $v_{\xi,\Psi}(x)$ with $\widehat v_{\xi,\Psi}(x)$ yields the nonnegative data-driven weights and signed-quadratic test statistic
\begin{equation}
  \widehat\gamma(x)
  := \frac{|\Psi(\widehat P_{N,\xi_x};\bm r)|}{\widehat v_{\xi,\Psi}(x)},
  \qquad
  T_N
  := N\,\widetilde\Psi^{\widehat\gamma}(\widehat P_{N,\xi}^X;\bm r)
  = \sum_{x\in\mathcal X} n_x
    \frac{|\Psi(\widehat P_{N,\xi_x};\bm r)|\,\Psi(\widehat P_{N,\xi_x};\bm r)}{\widehat v_{\xi,\Psi}(x)},
  \label{eq:feasible-context-statistic}
\end{equation}
where we set $T_N = 0$ if $n_x = 0$ or $\widehat v_{\xi,\Psi}(x) = 0$ for any $x \in \mathcal X$. 
Let $c_{|\mathcal X|,1-\alpha}$ denote the $(1-\alpha)$-quantile of
\[
  W_{|\mathcal X|}
  := \sum_{g=1}^{|\mathcal X|} \operatorname{sgn}(Z_g)\,Z_g^2,
  \qquad Z_1,\ldots,Z_{|\mathcal X|} \overset{\mathrm{i.i.d.}}{\sim} \mathcal N(0,1),
\]
where $\operatorname{sgn}(0)=0$, and consider the one-sided test rejecting when $T_N > c_{|\mathcal X|,1-\alpha}$. The next theorem establishes its asymptotic level at the contextwise sharp null without prior knowledge of $\lambda_{\xi,\Psi}$ or sample splitting.

\begin{theorem}[Asymptotic level of the feasible context-weighted test]
\label{thm:feasible-context-test}
Under Assumptions~\ref{assumption:context-local-direction} and~\ref{assumption:context-score-local}, if $\widehat v_{\xi,\Psi}(x)\xrightarrow{p} v_{\xi,\Psi}(x)$ under $P_{\theta_\star,\xi}^X$ for every $x\in\mathcal X$, then at the contextwise sharp null $\theta_\star$,
\[
  T_N \xrightarrow{d} W_{|\mathcal X|},
\]
and hence $\Pp_{\theta_\star,\xi}\{T_N > c_{|\mathcal X|,1-\alpha}\} \to \alpha$.
\end{theorem}

The critical value $c_{|\mathcal X|,1-\alpha}$ depends only on $|\mathcal X|$ and can be precomputed by simulating independent standard normal variables. 

\subsection{Context-Weighted Tests for Demand and Reward Effects}
\label{subsec:heterogeneous-applications}

We now specialize Theorems~\ref{thm:context-weight} and~\ref{thm:feasible-context-test} to demand effects under the symmetric-difference design and reward effects under the union design. In each setting, we examine the efficiency of optimal context weighting and construct the corresponding feasible, asymptotically valid test.

\subsubsection{Demand Effects}

For demand outcomes, we consider the contextual symmetric-difference design $\xi_{\mathrm{SD}}$, which displays $S_i = S^T(X_i)\triangle S^C(X_i)$, together with the simple-mean estimator $\Psi^{\mathrm{SM}}(\cdot;\bm 1)$. 

Extending Proposition~\ref{prop:demand-uniform-optimality} to heterogeneous users, the next corollary shows that optimal SD context weighting in Theorem~\ref{thm:context-weight} is uniformly optimal over all within-context valid, regular pairs and fixed context weights.

\begin{corollary}[Uniform optimality of optimal SD context weighting]
\label{cor:context-sd-efficiency}
Let $\mathcal M \in \{\mathrm{IDM}, \mathrm{MNL}\}$. Suppose Assumption~\ref{assumption:context-local-direction} holds with $\bm r = \bm 1$ and $\theta_\star \in \operatorname{int}(\Theta_{\mathcal M})$, and suppose Assumption~\ref{assumption:context-score-local} holds for $\bigl(\xi_{\mathrm{SD}}, \Psi^{\mathrm{SM}}(\cdot;\bm 1)\bigr)$, with optimal weight function $\gamma^*$ in~\eqref{eq:optimal-context-weight}. Then for every design $\xi$, every within-context functional $\Psi(\cdot;\bm 1)$  such that $\bigl(\xi_{x},\Psi(\cdot;\bm 1)\bigr)$ is valid over $\mathcal M$ and regular at $\theta_\star$ for every $x \in \mathcal X$, and every fixed nonnegative, nonzero weight function $\gamma : \mathcal X \to [0,\infty)$,
\[
  \widetilde\kappa_{\xi,\Psi}^{\gamma} \le \widetilde\kappa_{\xi_{\mathrm{SD}},\mathrm{SM}}^{\gamma^*}.
\]
\end{corollary}
In particular, Corollary~\ref{cor:context-sd-efficiency} also implies that the optimally weighted symmetric-difference design dominates the stratified user-side A/B test with the optimal treatment assignment probability, i.e., $\widetilde\kappa_{\mathrm{opt},\mathrm{DiM}} \le \widetilde\kappa_{\xi_{\mathrm{SD}},\mathrm{SM}}^{\gamma^*}$.
When context-specific sensitivities and variances are unknown, Theorem~\ref{thm:feasible-context-test} yields the following feasible test with data-driven weights. 
Specifically, the corresponding user-level demand score is
\[
  Q_i^D := \sum_{j\in S^T(X_i)\setminus S^C(X_i)} Y_{ij}(S_i) - \sum_{j\in S^C(X_i)\setminus S^T(X_i)} Y_{ij}(S_i).
\]
For each context $x \in \mathcal X$, compute the within-context sample mean, sample variance, and data-driven weight
\[
  \overline Q_N^D(x) := \frac{1}{n_x}\sum_{i:X_i=x} Q_i^D,
  \qquad
  \widehat v_Q^D(x) := \frac{1}{n_x}\sum_{i:X_i=x}\bigl\{Q_i^D - \overline Q_N^D(x)\bigr\}^2,
  \qquad
  \widehat\gamma_{\mathrm{SD}}(x) := \frac{|\overline Q_N^D(x)|}{\widehat v_Q^D(x)},
\]
and form the signed-quadratic test statistic
\begin{equation}
  T_{N,\mathrm{SD}}
  := \sum_{x\in\mathcal X} n_x\,\frac{|\overline Q_N^D(x)|\,\overline Q_N^D(x)}{\widehat v_Q^D(x)}=\sum_{i=1}^N \,\frac{|\overline Q_N^D(X_i)|\,Q_i^D}{\widehat v_Q^D(X_i)}.
  \label{eq:context-sd-feasible-statistic}
\end{equation}
Theorem~\ref{thm:feasible-context-test} guarantees that rejecting when $T_{N,\mathrm{SD}} > c_{|\mathcal X|,1-\alpha}$ achieves asymptotic level $\alpha$.

\subsubsection{Reward Effects}

For general rewards $\bm r \in \mathbb R^M$, we propose the contextual union design $\xi_{\mathrm{U}}$ displaying $S_i = S^T(X_i)\cup S^C(X_i)$ with the within-context filtered difference-in-means estimator $\Psi^{\mathrm{FDiM}}(\cdot;\bm r)$ in~\eqref{eq:fdim-functional}.

{\sloppy Define the filtering indicators $F_i^T := \ind\{\sum_{j\in S^C(X_i)\setminus S^T(X_i)} Y_{ij}(S_i)=0\}$ and $F_i^C := \ind\{\sum_{j\in S^T(X_i)\setminus S^C(X_i)} Y_{ij}(S_i)=0\}$. Because pooling filtered outcomes across contexts reweights contexts by their effective sample fractions, we calibrate within each context $x \in \mathcal X$ by computing\par}
\[
  \widehat f_a(x) := \frac{1}{n_x}\sum_{i:X_i=x} F_i^a,
  \qquad
  \widehat R_{a,\mathrm{U}}(x) := \frac{\sum_{i:X_i=x} F_i^a R_i^a}{\sum_{i:X_i=x} F_i^a},
  \qquad
  \widehat\tau_{\mathrm{U}}^R(x) := \widehat R_{T,\mathrm{U}}(x) - \widehat R_{C,\mathrm{U}}(x),
\]
for $a \in \{T,C\}$, setting any ratio with a zero denominator to zero. 
At $\theta_\star$, the within-context influence function of $\bigl(\xi_{\mathrm{U},x}, \Psi^{\mathrm{FDiM}}(\cdot;\bm r)\bigr)$ is $\psi_i^T - \psi_i^C$, where
\begin{equation}
  \psi_i^a := \frac{F_i^a}{\E_{\theta_\star,\xi_{\mathrm{U}}}[F_i^a \mid X_i]}\bigl\{R_i^a - R_{\theta_\star}\bigl(S^a(X_i);\bm r, X_i\bigr)\bigr\},
  \qquad a \in \{T,C\},
  \label{eq:context-fdim-if}
\end{equation}
with conditional asymptotic variance $v_{\mathrm{U}}(\theta_\star;\bm r, x) := \Var_{\theta_\star,\xi_{\mathrm{U}}}(\psi_i^T - \psi_i^C \mid X_i = x)$. 

To estimate these quantities, we define the empirical influence values
\[
  \widehat\psi_i^a := \frac{F_i^a}{\widehat f_a(X_i)}\bigl\{R_i^a - \widehat R_{a,\mathrm{U}}(X_i)\bigr\},
  \qquad a \in \{T,C\},
\]
and compute the empirical influence variance, data-driven weights, and test statistic as
\begin{equation}
  \widehat v_{\mathrm{U}}(x)
  := \frac{1}{n_x}\sum_{i:X_i=x} (\widehat\psi_i^T - \widehat\psi_i^C)^2,
  \qquad
  \widehat\gamma_{\mathrm{U}}(x)
  := \frac{|\widehat\tau_{\mathrm{U}}^R(x)|}{\widehat v_{\mathrm{U}}(x)},
  \label{eq:context-u-feasible-weight}
\end{equation}
and
\begin{equation}
  T_{N,\mathrm{U}}
  := \sum_{x\in\mathcal X} n_x\,\frac{|\widehat\tau_{\mathrm{U}}^R(x)|\,\widehat\tau_{\mathrm{U}}^R(x)}{\widehat v_{\mathrm{U}}(x)}.
  \label{eq:context-u-feasible-statistic}
\end{equation}
Theorem~\ref{thm:feasible-context-test} guarantees that rejecting when $T_{N,\mathrm{U}} > c_{|\mathcal X|,1-\alpha}$ achieves asymptotic level $\alpha$.

To conclude our theoretical analysis, Table~\ref{tab:summary} summarizes the recommended designs and estimators across Sections~\ref{sec:homogeneous} and~\ref{sec:heterogeneous}.

\begin{table}[htbp]
\TABLE
{Summary of Sections~\ref{sec:homogeneous} and~\ref{sec:heterogeneous}.\label{tab:summary}}
{\begin{minipage}{\textwidth}
\centering
\footnotesize
\setlength{\tabcolsep}{4pt}
\begin{tabular}{@{}>{\raggedright\arraybackslash}p{3.3cm}>{\raggedright\arraybackslash}p{10.2cm}>{\raggedright\arraybackslash}p{2.3cm}@{}}
\hline
\up\down Setting & Recommended design and estimator & Results \\
\hline
\multicolumn{3}{@{}l}{\up\textit{Homogeneous users}}\\
Demand  & SD with the simple mean; best possible & Thm.~\ref{thm:maximin-demand}; Prop.~\ref{prop:demand-uniform-optimality} \\[2pt]
Reward under MNL & Union with FDiM; the only deterministic design valid for all rewards & Props.~\ref{prop:mnl-reward-identification}, \ref{prop:fdim-functional-optimality} \\[2pt]
\multicolumn{3}{@{}l}{\textit{Heterogeneous users}}\\
Demand  & Same design with the simple mean weighted across contexts as in~\eqref{eq:optimal-context-weight}; best possible & Thm.~\ref{thm:context-weight}; Cor.~\ref{cor:context-sd-efficiency} \\[2pt]
\down Reward under MNL & Same design with FDiM weighted across contexts as in~\eqref{eq:optimal-context-weight} & Thm.~\ref{thm:context-weight} \\
\hline
\end{tabular}
\end{minipage}}
{The results are based on IDM or MNL as the choice model, and SD and union as the interleaving designs defined in Table~\ref{tab:display-designs}.
The simple mean estimator averages the score~\eqref{eq:simple-score} over users, and the FDiM estimator~\eqref{eq:fdim-functional} compares the mean reward from items of $S^T$ among users who choose no control-only item with the analogous quantity for $S^C$.
Best possible: no valid, regular procedure has higher asymptotic power, whatever the parameters (with heterogeneous users, among procedures with fixed context weights). For reward setting under MNL, union with FDiM outperforms A/B tests under mild conditions (Proposition~\ref{prop:u-dominance} and Corollary~\ref{cor:context-u-efficiency})
With heterogeneous users, interleaving with equal context weights can be worse than an A/B test (Example~\ref{example:heterogeneous-sd-vs-ab}), and the test~\eqref{eq:feasible-context-statistic} with weights estimated from the data controls the Type~I error asymptotically at the contextwise sharp null (Theorem~\ref{thm:feasible-context-test}).
}
\end{table}

\section{Numerical Experiments}
\label{sec:numerical}

In this section, we evaluate the finite-sample performance of the proposed interleaving procedures through semi-synthetic experiments constructed from the Expedia Personalized Sort dataset~\citep{expedia2013personalized}. All tests are one-sided at significance level $\alpha=0.05$ and are evaluated over $500$ Monte Carlo replications at sample sizes $N \in \{2{,}500, 5{,}000, 10{,}000, 20{,}000, 40{,}000\}$. For each method, we report the empirical rejection probability, which measures the empirical Type~I error rate under the null and empirical power under the alternative.

\subsection{Testing Procedures}

Throughout the numerical experiments, we compare interleaving procedures against optimally allocated covariate-adjusted user-side A/B tests, evaluating symmetric-difference designs for demand effects and union designs for reward effects. 
Specifically, we consider the following procedures:
\begin{itemize}[leftmargin=*,itemsep=4pt,topsep=4pt]
  \item \textbf{Standard user-side A/B test.}
   Applying the difference-in-means estimator $\Psi^{\mathrm{DiM}}(\cdot;\bm r)$ in~\eqref{eq:dim-functional} yields the estimator $\widehat{\mathrm{ATE}}_{\mathrm{DiM},X}^R$ in~\eqref{eq:adjusted-ab-estimator} (with $\bm r=\bm 1$ for demand), denoted \textbf{AB-DiM-Ora} under the oracle treatment probability $\widetilde q_{\mathrm{DiM}}^{\mathrm{opt}}$ in~\eqref{eq:adjusted-ab-oracle}.

  \item \textbf{Symmetric-difference design.}
  We pair the symmetric-difference design with the simple-mean estimator $\Psi^{\mathrm{SM}}(\cdot;\bm 1)$, which yields the within-context sample mean $\overline Q_N^D(x)$ of $Q_i^D$, and aggregate across contexts via $\sum_{x\in\mathcal X}\widehat p_x\,\gamma(x)\,\overline Q_N^D(x)$ following~\eqref{eq:context-weighted-functional}. The following three testing procedures differ only in the choice of context weights $\gamma(x)$:
  \begin{itemize}[label=$\circ$,leftmargin=*,itemsep=2pt,topsep=2pt]
    \item \textbf{IE-SD}: constant weights $\gamma(x)\equiv 1$, reducing to the unweighted sample mean $\overline Q_N^D$.
    \item \textbf{IE-SD-Ora}: oracle weights $\gamma_{\mathrm{SD}}^*(x)=|\E[Q_i^D\mid X_i=x]|/\Var(Q_i^D\mid X_i=x)$ computed from the data-generating process.
    \item \textbf{IE-SD-Est}: feasible weights $\widehat\gamma_{\mathrm{SD}}(x)=|\overline Q_N^D(x)|/\widehat v_Q^D(x)$, where $\widehat v_Q^D(x)$ is the within-context sample variance of $Q_i^D$. Plugging $\widehat\gamma_{\mathrm{SD}}$ into the context aggregation yields the signed-quadratic statistic $T_{N,\mathrm{SD}}$ in~\eqref{eq:context-sd-feasible-statistic}.
  \end{itemize}

  \item \textbf{Union design.}
  We pair the union design with the filtered difference-in-means estimator $\Psi^{\mathrm{FDiM}}(\cdot;\bm r)$ in~\eqref{eq:fdim-functional}, which yields the within-context contrast $\widehat\tau_{\mathrm{U}}^R(x)$ from Section~\ref{subsec:heterogeneous-applications}, and aggregate across contexts via $\sum_{x\in\mathcal X}\widehat p_x\,\gamma(x)\,\widehat\tau_{\mathrm{U}}^R(x)$. The following three procedures differ only in the choice of context weights $\gamma(x)$:
  \begin{itemize}[label=$\circ$,leftmargin=*,itemsep=2pt,topsep=2pt]
    \item \textbf{IE-U}: constant weights $\gamma(x)\equiv 1$.
    \item \textbf{IE-U-Ora}: oracle weights $\gamma_{\mathrm{U}}^*(x)=|\Psi^{\mathrm{FDiM}}(P_{\theta,\xi_{\mathrm{U},x}};\bm r)|/v_{\mathrm{U}}(\theta;\bm r, x)$ from Theorem~\ref{thm:context-weight}, computed from the data-generating process.
    \item \textbf{IE-U-Est}: feasible weights $\widehat\gamma_{\mathrm{U}}(x)=|\widehat\tau_{\mathrm{U}}^R(x)|/\widehat v_{\mathrm{U}}(x)$ in~\eqref{eq:context-u-feasible-weight}, which yield the signed-quadratic statistic $T_{N,\mathrm{U}}$ in~\eqref{eq:context-u-feasible-statistic}.
  \end{itemize}
\end{itemize}

The discrete context $X_{i} \in \mathcal X$ is specified in the experimental setup below.
For AB-DiM-Ora, IE-SD, IE-SD-Ora, IE-U, and IE-U-Ora, we form the studentized one-sided normal test statistics and reject when they exceed $z_{1-\alpha}$. For IE-SD-Est and IE-U-Est, we reject when $T_{N,\mathrm{SD}}$ in~\eqref{eq:context-sd-feasible-statistic} or $T_{N,\mathrm{U}}$ in~\eqref{eq:context-u-feasible-statistic}, respectively, exceeds $c_{|\mathcal X|,1-\alpha}$, the $(1-\alpha)$-quantile of $W_{|\mathcal X|}$, computed via Monte Carlo simulation. 

\subsection{Semi-Synthetic Study}

The Expedia Personalized Sort dataset logs hotel search impressions together with candidate hotel attributes, search characteristics, and binary booking outcomes. For searches with booking history, the dataset also records the user's historical average star rating and average daily rate paid. We focus on the subset of searches served under a randomized hotel ranking, which decouples display position from hotel attributes and avoids ranking confounding. Each complete randomized search displays an average of $24.2$ candidate hotels. Additional details can be found in Appendix~\ref{app:expedia-design-details}.

\subsubsection{Choice-Model Fitting and Validation}

The Expedia dataset consists of a training set and a test set. We retain all complete randomized searches from both sets, partition the training set into $70\%$ training and $30\%$ held-out validation splits, and use the test set to evaluate our semi-synthetic experiments. We retain only searches with all hotel prices in $(0, \$2{,}239.00]$, where the cap is the $99$th percentile of the maximum hotel price per search on the training split, yielding $83{,}978$ training, $36{,}374$ validation, and $79{,}959$ test search impressions. 

On the training split, we fit two $L_2$-regularized MNL models: a baseline model containing only the main effects of search characteristics and hotel attributes, and a personalized model that augments the baseline with search--hotel interaction terms (see Appendix~\ref{app:expedia-design-details}). On the held-out validation split, both models closely match the observed search-level booking rate, whereas the personalized model achieves a slightly lower mean negative log-likelihood per search. At the hotel level, the personalized model's predicted booking probabilities also align closely with observed booking proportions across predicted-probability deciles (see Figure~\ref{fig:expedia-calibration} in Appendix~\ref{app:expedia-design-details}). We therefore adopt the fitted personalized model as the true choice model on the test set.

\subsubsection{Experimental Setup}

For a search with $J$ candidate hotels in the data, every assortment recommendation policy selects an assortment of size $m = \min\{10,\max\{5,\lfloor J/3\rfloor\}\}$ from its corresponding fitted MNL choice weights. For booking demand ($r_j=1$), expected MNL demand is strictly increasing in total assortment weight, so the optimal policy simply picks the top-$m$ hotels ranked by their MNL weights. For price reward (where $r_j$ is hotel $j$'s nightly price), each policy solves exact cardinality-constrained MNL expected revenue maximization of size $m$ via Dinkelbach's algorithm~\citep{dinkelbach1967nonlinear}. We apply this rule to the fitted baseline and personalized models to construct the control assortment $S^C$ and treatment assortment $S^T$, respectively, and retain search impressions with $S^T \neq S^C$. Because we assume user choices follow the personalized model, $S^T$ is optimal for every search impression and therefore achieves at least as high expected demand (or expected reward) as $S^C$ on every search. At the same time, the two models achieve similar offline performance, so the resulting gaps are modest. This guarantees $\ATED > 0$ and $\ATER > 0$ while yielding a natural alternative setting with nontrivial empirical power.

To evaluate finite-sample Type~I error without distorting the empirical choice structure, we construct a symmetric null under the same ground-truth personalized choice model (with choice weights $w_{ij}$). In each replication and for each sampled search, we draw $\varepsilon_{ij}^{(C_1)}, \varepsilon_{ij}^{(C_2)} \overset{\mathrm{i.i.d.}}{\sim} \mathcal N(0,\sigma^2)$, form perturbed weights via $\log w_{ij}^{(a)} = \log w_{ij} + \varepsilon_{ij}^{(a)}$ for $a\in\{C_1,C_2\}$, apply the same assortment rule to obtain $(S^{C_1}, S^{C_2})$, and retain searches with $S^{C_1}\neq S^{C_2}$. The noise scale $\sigma$ is calibrated on the training split so that $\E[|S^{C_1}\setminus S^{C_2}|]$ matches the mean number of changed slots between the personalized and baseline policies. Because the two perturbations are independent and identically distributed, the resulting policies are symmetric conditional on $X_i$. Consequently, the true conditional effect is zero in every context, satisfying our contextwise sharp null assumption. 
This also implies that the oracle context weights vanish under the null; we therefore omit the oracle-weighted methods from the Type~I error plots.

Because the personalized model incorporates interactions between user booking history and hotel attributes that apply only to searches with booking history, its gain over the baseline model is naturally larger for this group. Motivated by this difference, we define the context as the binary indicator $X_i \in \{0,1\}$ of whether a search has observed booking history ($X_i=1$, approximately $4\%$) or not ($X_i=0$, approximately $96\%$).

\subsubsection{Demand Experiment}

Figure~\ref{fig:expedia-demand} compares AB-DiM-Ora and the three procedures based on the symmetric-difference design. In panel~(a), all three plotted procedures control Type~I error near the nominal $0.05$ level across all sample sizes. In panel~(b), under the alternative, interleaving delivers large power gains over user-side A/B testing: even at $N=40{,}000$, AB-DiM-Ora reaches a power of only about $0.20$, whereas unweighted IE-SD exceeds $0.90$. Incorporating context weighting over $X_i$ yields substantial further power gains across all sample sizes, with the feasible IE-SD-Est closely tracking the oracle IE-SD-Ora. 
Intuitively, although searches with booking history ($X_i=1$) make up only a small fraction of the data, they exhibit a much higher signal-to-variance ratio, which unweighted IE-SD dilutes by weighting all searches equally. Context weighting overcomes this dilution by concentrating weight on the more informative stratum: IE-SD-Ora assigns normalized weights of $4.36$ to $X_i=1$ and $0.86$ to $X_i=0$ (Table~\ref{tab:expedia-policy-contexts} in Appendix~\ref{app:expedia-design-details}), and IE-SD-Est recovers very similar weights from the data, with median normalized weights of $4.59$ and $0.85$ at $N=40{,}000$.

\begin{figure}[htbp]
\FIGURE
{\begin{minipage}{\textwidth}
\centering
\begin{subfigure}[t]{0.485\textwidth}
  \centering
  \begin{tikzpicture}
  \begin{axis}[
    xmode=log,
    log basis x=10,
    paper experiment axis,
    paper null axis,
    paper top left legend,
    ylabel={Empirical Type~I error},
  ]
  \addplot[nominal line] coordinates {(2500,0.05) (40000,0.05)};
  \addplot[ab dim ora plot] table[col sep=comma,x=N,y=ue_null]
    {results/expedia_demand_plot.csv};
  \addlegendentry{AB-DiM-Ora}
  \addplot[ie sd plot] table[col sep=comma,x=N,y=sd_null]
    {results/expedia_demand_plot.csv};
  \addlegendentry{IE-SD}
  \addplot[ie sd est plot] table[col sep=comma,x=N,y=sd_est_null]
    {results/expedia_demand_plot.csv};
  \addlegendentry{IE-SD-Est}
  \end{axis}
  \end{tikzpicture}
  \caption{Type~I error.}
  \label{fig:expedia-demand-null}
\end{subfigure}
\hfill
\begin{subfigure}[t]{0.485\textwidth}
  \centering
  \begin{tikzpicture}
  \begin{axis}[
    xmode=log,
    log basis x=10,
    paper experiment axis,
    paper power axis,
    paper top left legend,
    ylabel={Empirical power},
  ]
  \addplot[ab dim ora plot] table[col sep=comma,x=N,y=ue_power]
    {results/expedia_demand_plot.csv};
  \addlegendentry{AB-DiM-Ora}
  \addplot[ie sd plot] table[col sep=comma,x=N,y=sd_power]
    {results/expedia_demand_plot.csv};
  \addlegendentry{IE-SD}
  \addplot[ie sd ora plot] table[col sep=comma,x=N,y=sd_ora_power]
    {results/expedia_demand_plot.csv};
  \addlegendentry{IE-SD-Ora}
  \addplot[ie sd est plot] table[col sep=comma,x=N,y=sd_est_power]
    {results/expedia_demand_plot.csv};
  \addlegendentry{IE-SD-Est}
  \end{axis}
  \end{tikzpicture}
  \caption{Power.}
  \label{fig:expedia-demand-power}
\end{subfigure}
\end{minipage}}
{Empirical Type~I error and power in the Expedia demand experiment.\label{fig:expedia-demand}}
{}
\vskip -0.3in 
\end{figure}
 
\subsubsection{Reward Experiment}

\begin{figure}[!htbp]
\FIGURE
{\begin{minipage}{\textwidth}
\centering
\begin{subfigure}[t]{0.485\textwidth}
  \centering
  \begin{tikzpicture}
  \begin{axis}[
    xmode=log,
    log basis x=10,
    paper experiment axis,
    paper null axis,
    paper top left legend,
    ylabel={Empirical Type~I error},
  ]
  \addplot[nominal line] coordinates {(2500,0.05) (40000,0.05)};
  \addplot[ab dim ora plot] table[col sep=comma,x=N,y=ue_null]
    {results/expedia_reward_plot.csv};
  \addlegendentry{AB-DiM-Ora}
  \addplot[ie u plot] table[col sep=comma,x=N,y=fu_null]
    {results/expedia_reward_plot.csv};
  \addlegendentry{IE-U}
  \addplot[ie u est plot] table[col sep=comma,x=N,y=fu_est_null]
    {results/expedia_reward_plot.csv};
  \addlegendentry{IE-U-Est}
  \end{axis}
  \end{tikzpicture}
  \caption{Type~I error.}
  \label{fig:expedia-reward-null}
\end{subfigure}
\hfill
\begin{subfigure}[t]{0.485\textwidth}
  \centering
  \begin{tikzpicture}
  \begin{axis}[
    xmode=log,
    log basis x=10,
    paper experiment axis,
    paper power axis,
    paper top left legend,
    ylabel={Empirical power},
  ]
  \addplot[ab dim ora plot] table[col sep=comma,x=N,y=ue_power]
    {results/expedia_reward_plot.csv};
  \addlegendentry{AB-DiM-Ora}
  \addplot[ie u plot] table[col sep=comma,x=N,y=fu_power]
    {results/expedia_reward_plot.csv};
  \addlegendentry{IE-U}
  \addplot[ie u ora plot] table[col sep=comma,x=N,y=fu_ora_power]
    {results/expedia_reward_plot.csv};
  \addlegendentry{IE-U-Ora}
  \addplot[ie u est plot] table[col sep=comma,x=N,y=fu_est_power]
    {results/expedia_reward_plot.csv};
  \addlegendentry{IE-U-Est}
  \end{axis}
  \end{tikzpicture}
  \caption{Power.}
  \label{fig:expedia-reward-power}
\end{subfigure}
\end{minipage}}
{Empirical Type~I error and power in the Expedia reward experiment.\label{fig:expedia-reward}}
{}
\vskip -0.2in
\end{figure}

Figure~\ref{fig:expedia-reward} compares AB-DiM-Ora and the three IE-U procedures. In panel~(a), all three plotted procedures control Type~I error near the nominal $0.05$ level across all sample sizes. In panel~(b), union interleaving again markedly outperforms user-side A/B testing under the alternative. At $N=40{,}000$, the power of AB-DiM-Ora remains around $0.12$, while unweighted IE-U surpasses $0.70$. Incorporating context weighting over $X_i$ yields sizable further power gains across all sample sizes, with the feasible IE-U-Est closely tracking the oracle IE-U-Ora. As in the demand experiment, context weighting gains power by upweighting the small but much more informative booking-history stratum ($X_i=1$) rather than diluting its signal across all searches. Specifically, IE-U-Ora assigns normalized weights of $3.32$ to $X_i=1$ and $0.90$ to $X_i=0$ (Table~\ref{tab:expedia-policy-contexts} in Appendix~\ref{app:expedia-design-details}), and IE-U-Est recovers very similar weights from the data, with median normalized weights of $3.39$ and $0.90$ at $N=40{,}000$.

\section{Conclusion}
\label{sec:conclusion}

We study interleaving designs as an alternative to standard user-side A/B testing for comparing assortment recommendation algorithms, offering clear practical guidance for online platforms. For demand outcomes, we recommend the symmetric-difference design paired with the simple-mean estimator. For general reward outcomes under choice substitution, we recommend the union design paired with the filtered difference-in-means estimator. When users exhibit substantial heterogeneity across observed contexts, we further recommend incorporating context-calibrated, optimally weighted estimation with our derived feasible data-driven testing procedure to improve statistical efficiency while maintaining valid inference.

\bibliographystyle{plainnat}
\bibliography{references}

\clearpage
\appendix
\numberwithin{equation}{section}
\numberwithin{figure}{section}
\numberwithin{table}{section}
\numberwithin{theorem}{section}
\numberwithin{proposition}{section}
\numberwithin{lemma}{section}
\numberwithin{corollary}{section}
\numberwithin{definition}{section}
\numberwithin{assumption}{section}
\numberwithin{remark}{section}
\numberwithin{example}{section}

\section{Proofs and Additional Theoretical Results}

All limits are taken as $N$ tends to infinity. In the homogeneous setting, we use the shorthand $A^T := S^T\setminus S^C$, $A^C := S^C\setminus S^T$, and $A^S := S^T\cap S^C$ for the treatment-only, control-only, and shared item sets. Analogously, in the heterogeneous setting, we define $A^T(x) := S^T(x)\setminus S^C(x)$, $A^C(x) := S^C(x)\setminus S^T(x)$, and $A^S(x) := S^T(x)\cap S^C(x)$ for each $x\in\mathcal X$. Throughout the proofs, we also write $\xi(S) := \Pp_\xi\{S_i = S\}$ for the display probability of an assortment $S$ under a design $\xi$, and $\mathcal P(\mathcal A)$ for the set of probability distributions on a finite set $\mathcal A$.

\subsection{Local Asymptotic Framework}
\label{app:local-asymptotic-framework}

This subsection formalizes the local asymptotic framework introduced in Section~\ref{subsec:local-analysis} (see \citealp[Chapter~14]{vandervaart1998asymptotic}; \citealp[Chapter~13]{lehmannromano2005}) and provides the proofs of the corresponding results.

Fix a choice model class $\mathcal M$, a reward vector $\bm r$, and a design $\xi$. Consider a parameter sequence $\{\theta_N\}_{N\ge1}\subseteq\Theta_{\mathcal M}$. At each sample size $N$, suppose the observations $\{O_{Ni}\}_{i=1}^{N}$ are i.i.d.\ from $P_{\theta_N,\xi}$, and denote their empirical distribution by $\widehat P_{N,\xi} := N^{-1}\sum_{i=1}^N \delta_{O_{Ni}}$. For a sequence of tests $\bm\varphi=\{\varphi_N\}_{N\ge1}$ with $\varphi_N\in\{0,1\}$ measurable with respect to $\{O_{Ni}\}_{i=1}^{N}$, we say that $\bm\varphi$ has \emph{asymptotic level} $\alpha\in(0,1)$ if, for every $\theta\in\Theta_{\mathcal M}$ with $\ATER(\theta;\bm r)\le 0$,
\begin{equation}
  \limsup_{N\to\infty}
  \Pp_{\theta,\xi}\left\{\varphi_N=1\right\}
  \le \alpha.
  \label{eq:asymptotic-level}
\end{equation}
Along a local alternative sequence $\{\theta_N\}\subseteq\Theta_{\mathcal M}$ satisfying~\eqref{eq:positive-local-alternative} with limit $\theta_\star\in\Theta_0^R(\bm r)$ and local effect size $h>0$, the \emph{asymptotic power} of $\bm\varphi$ is defined as
\[
  \pi_{\bm\varphi}\bigl(\{\theta_N\};\xi\bigr)
  := \lim_{N\to\infty}\Pp_{\theta_N,\xi}\left\{\varphi_N=1\right\},
\]
whenever the limit exists.

Let $\mathcal O$ denote the finite set of all possible user-level observations $o = \bigl(S,(y_j)_{j\in[M]}\bigr)$. We identify each distribution $P$ on $\mathcal O$ with its probability mass vector $(P(o))_{o\in\mathcal O} \in \mathbb R^{|\mathcal O|}$, where $P(o) := P\{O = o\}$. Accordingly, we view $\mathcal P(\mathcal O)$ as a subset of $\mathbb R^{|\mathcal O|}$ and use $P$ interchangeably to denote a distribution on $\mathcal O$ and its probability mass vector. In particular, we write $P_{\theta,\xi}(o) := \Pp_{\theta,\xi}\{O=o\}$ and $\widehat P_{N,\xi}(o) := N^{-1}\sum_{i=1}^N \ind\{O_{Ni}=o\}$.

\begin{definition}[Regularity of design--estimation pairs]
\label{def:regularity}
Fix a parameter $\theta_\star \in \Theta_{\mathcal M}$. A design--estimation pair $\bigl(\xi,\Psi(\cdot;\bm r)\bigr)$ is \emph{regular} at $\theta_\star$ with respect to the model class $\mathcal M$ if the following conditions hold.
\begin{enumerate}[label=(\roman*)]
  \item \textbf{Distribution continuity.} For every $o \in \mathcal O$, the observation probability $P_{\theta,\xi}(o)$ is continuous in $\theta$ at $\theta_\star$, i.e., $P_{\theta,\xi}(o) \to P_{\theta_\star,\xi}(o)$ as $\theta \to \theta_\star$.
  \item \textbf{Smoothness and non-degeneracy.}
  The map $\Psi(\cdot;\bm r)$ admits a continuously differentiable extension to an open neighborhood $U\subseteq\mathbb R^{|\mathcal O|}$ of $P_{\theta_\star,\xi}$. Moreover, its partial derivatives $g_{\xi,\Psi}(o;P,\bm r) := \partial \Psi(P;\bm r)/\partial P(o)$ ($o\in\mathcal O$), evaluated at $P = P_{\theta_\star,\xi}$, are not constant on $\{o\in\mathcal O : P_{\theta_\star,\xi}(o)>0\}$, which is equivalent to $\Var_{\theta_\star,\xi}\!\bigl(g_{\xi,\Psi}(O;P_{\theta_\star,\xi},\bm r)\bigr) > 0$.
\end{enumerate}
\end{definition}

Under both IDM and MNL, for any fixed design $\xi$ and $o=\bigl(S,(y_j)_{j\in[M]}\bigr)\in\mathcal O$, independence of assignment from potential outcomes gives $P_{\theta,\xi}(o)=\xi(S)\,\Pp_\theta\bigl\{(Y_{ij}(S))_{j\in[M]}=(y_j)_{j\in[M]}\bigr\}$, which is a polynomial in $\theta\in[0,1]^M$ under IDM and either $0$ or a rational function with strictly positive denominator $1+\sum_{k\in S}w_k$ on $(0,\infty)^M$ under MNL. Hence Condition~(i) of Definition~\ref{def:regularity} holds automatically at every $\theta_\star \in \Theta_{\mathcal M}$ for every fixed design $\xi$ (and likewise for $P_{\theta,\xi}^X(o,x)=P_X(x)P_{\theta,\xi_x}(o)$ on $\mathcal O\times\mathcal X$ in the heterogeneous setting).

The next proposition establishes the central limit theorem~\eqref{eq:clt} for any regular design--estimation pair, together with a consistent plug-in variance estimator under $P_{\theta_N,\xi}$ and the resulting studentized asymptotic normality.

\begin{proposition}[Asymptotic normality and consistent variance estimation]
\label{prop:asymptotic-normality}
Suppose $\bigl(\xi,\Psi(\cdot;\bm r)\bigr)$ is regular at $\theta_\star\in\Theta_{\mathcal M}$. Define the influence function
\begin{equation}
  \phi_{\xi,\Psi}(o;\theta_\star,\bm r)
  := g_{\xi,\Psi}(o;P_{\theta_\star,\xi},\bm r)
     - \E_{\theta_\star,\xi}\!\bigl[g_{\xi,\Psi}(O;P_{\theta_\star,\xi},\bm r)\bigr],
  \qquad o\in\mathcal O,
  \label{eq:influence-function}
\end{equation}
and let $\sigma_{\xi,\Psi}^2(\theta_\star;\bm r) := \Var_{\theta_\star,\xi}\!\bigl(\phi_{\xi,\Psi}(O;\theta_\star,\bm r)\bigr) \in (0,\infty)$. Then, for every sequence $\{\theta_N\}\subseteq\Theta_{\mathcal M}$ satisfying $\theta_N\to\theta_\star$, we have
\begin{enumerate}[label=(\roman*)]
  \item \textbf{Central limit theorem.} As $N\rightarrow \infty$,
  \[
    \sqrt N\left\{
      \Psi(\widehat{P}_{N,\xi};\bm r)
      -
      \Psi(P_{\theta_N,\xi};\bm r)
    \right\}
    \xrightarrow{d}
    \mathcal N\!\left(0,\sigma_{\xi,\Psi}^2(\theta_\star;\bm r)\right).
  \]
  \item \textbf{Consistent variance estimation and asymptotic normality.} Defining the empirical influence values $\widehat\phi_i := g_{\xi,\Psi}(O_{Ni};\widehat P_{N,\xi},\bm r) - N^{-1}\sum_{k=1}^N g_{\xi,\Psi}(O_{Nk};\widehat P_{N,\xi},\bm r)$, the plug-in variance estimator
  \begin{equation}
    \widehat\sigma_{\xi,\Psi}^2 := \frac{1}{N}\sum_{i=1}^N \widehat\phi_i^2
    \label{eq:plugin-variance-estimator}
  \end{equation}
  is consistent along $\{\theta_N\}$, i.e., $\widehat\sigma_{\xi,\Psi}^2 \xrightarrow{p} \sigma_{\xi,\Psi}^2(\theta_\star;\bm r)$ under $P_{\theta_N,\xi}$. Consequently,
  \[
    \frac{
      \sqrt N\left\{
        \Psi(\widehat{P}_{N,\xi};\bm r)
        -
        \Psi(P_{\theta_N,\xi};\bm r)
      \right\}
    }{
      \widehat\sigma_{\xi,\Psi}
    }
    \xrightarrow{d}
    \mathcal N(0,1).
  \]
\end{enumerate}
\end{proposition}

\phantomsection
\label{proof:asymptotic-normality}
\begin{proof}[Proof of Proposition~\ref{prop:asymptotic-normality}]
By Condition~(ii) of Definition~\ref{def:regularity}, there exists $\delta > 0$ such that $\Psi(\cdot;\bm r)$ admits a continuously differentiable extension to the open Euclidean ball $B_\delta(P_{\theta_\star,\xi}) := \{P\in\mathbb R^{|\mathcal O|} : \|P - P_{\theta_\star,\xi}\|_2 < \delta\}$. For $P\in B_\delta(P_{\theta_\star,\xi})$, let $\bm g_{\xi,\Psi}(P,\bm r) := \bigl(g_{\xi,\Psi}(o;P,\bm r)\bigr)_{o\in\mathcal O}\in\mathbb R^{|\mathcal O|}$ denote its gradient vector. By~\eqref{eq:influence-function} and finiteness of $\mathcal O$, we have $\E_{\theta_\star,\xi}\bigl[\phi_{\xi,\Psi}(O;\theta_\star,\bm r)\bigr] = 0$ and $B := \max_{o\in\mathcal O}|\phi_{\xi,\Psi}(o;\theta_\star,\bm r)| < \infty$. Moreover, Condition~(ii) of Definition~\ref{def:regularity} ensures that $\sigma_{\xi,\Psi}^2(\theta_\star;\bm r) = \Var_{\theta_\star,\xi}\!\bigl(\phi_{\xi,\Psi}(O;\theta_\star,\bm r)\bigr) = \E_{\theta_\star,\xi}\bigl[\phi_{\xi,\Psi}(O;\theta_\star,\bm r)^2\bigr] \in (0,\infty)$.

Fix any sequence $\{\theta_N\}\subseteq\Theta_{\mathcal M}$ satisfying $\theta_N\to\theta_\star$. By Condition~(i) of Definition~\ref{def:regularity} and finiteness of $\mathcal O$, $\|P_{\theta_N,\xi} - P_{\theta_\star,\xi}\|_2 \to 0$. Under $P_{\theta_N,\xi}$, each empirical frequency $\widehat P_{N,\xi}(o)$ ($o\in\mathcal O$) has mean $P_{\theta_N,\xi}(o)$ and variance $P_{\theta_N,\xi}(o)\{1 - P_{\theta_N,\xi}(o)\}/N \le 1/(4N)$, so
\[
  \E_{\theta_N,\xi}\bigl[\|\widehat P_{N,\xi} - P_{\theta_N,\xi}\|_2^2\bigr]
  \le \frac{|\mathcal O|}{4N}.
\]
By Markov's inequality, $\|\widehat P_{N,\xi} - P_{\theta_N,\xi}\|_2 = O_p(N^{-1/2})$, and the triangle inequality gives $\|\widehat P_{N,\xi} - P_{\theta_\star,\xi}\|_2 \xrightarrow{p} 0$.

\emph{Asymptotic linear expansion.}
Let $E_N := \{P_{\theta_N,\xi}\in B_\delta(P_{\theta_\star,\xi}),\; \widehat P_{N,\xi}\in B_\delta(P_{\theta_\star,\xi})\}$, so that $\Pp_{\theta_N,\xi}(E_N)\to 1$. On $E_N$, by convexity of $B_\delta(P_{\theta_\star,\xi})$ and the mean value theorem applied to the continuously differentiable extension of $\Psi(\cdot;\bm r)$ on $B_\delta(P_{\theta_\star,\xi})$, there exists a point $\bar P_N$ on the line segment connecting $P_{\theta_N,\xi}$ and $\widehat P_{N,\xi}$ such that
\[
  \Psi(\widehat P_{N,\xi};\bm r) - \Psi(P_{\theta_N,\xi};\bm r)
  = \sum_{o\in\mathcal O} g_{\xi,\Psi}(o;\bar P_N,\bm r)\bigl\{\widehat P_{N,\xi}(o) - P_{\theta_N,\xi}(o)\bigr\}.
\]
Setting $\bar P_N := P_{\theta_\star,\xi}$ outside $E_N$, we have $\|\bar P_N - P_{\theta_\star,\xi}\|_2 \le \max\{\|\widehat P_{N,\xi} - P_{\theta_\star,\xi}\|_2,\; \|P_{\theta_N,\xi} - P_{\theta_\star,\xi}\|_2\} \xrightarrow{p} 0$. Continuity of $\bm g_{\xi,\Psi}(\cdot,\bm r)$ at $P_{\theta_\star,\xi}$ therefore implies $\|\bm g_{\xi,\Psi}(\bar P_N,\bm r) - \bm g_{\xi,\Psi}(P_{\theta_\star,\xi},\bm r)\|_2 \xrightarrow{p} 0$. Meanwhile, because $\sum_{o\in\mathcal O}\{\widehat P_{N,\xi}(o) - P_{\theta_N,\xi}(o)\} = 1 - 1 = 0$, subtracting the constant $\E_{\theta_\star,\xi}\bigl[g_{\xi,\Psi}(O;P_{\theta_\star,\xi},\bm r)\bigr]$ leaves the inner product unchanged and gives
\begin{align*}
  &\sum_{o\in\mathcal O} g_{\xi,\Psi}(o;P_{\theta_\star,\xi},\bm r)\bigl\{\widehat P_{N,\xi}(o) - P_{\theta_N,\xi}(o)\bigr\} \\
  &\qquad = \sum_{o\in\mathcal O} \phi_{\xi,\Psi}(o;\theta_\star,\bm r)\bigl\{\widehat P_{N,\xi}(o) - P_{\theta_N,\xi}(o)\bigr\} \\
  &\qquad = \frac{1}{N}\sum_{i=1}^N \Bigl\{\phi_{\xi,\Psi}(O_{Ni};\theta_\star,\bm r) - \E_{\theta_N,\xi}\bigl[\phi_{\xi,\Psi}(O_{Ni};\theta_\star,\bm r)\bigr]\Bigr\}.
\end{align*}
Applying Cauchy--Schwarz on $E_N$ yields
\begin{align*}
  &\left|
    \Psi(\widehat P_{N,\xi};\bm r) - \Psi(P_{\theta_N,\xi};\bm r)
    - \frac{1}{N}\sum_{i=1}^N \Bigl\{\phi_{\xi,\Psi}(O_{Ni};\theta_\star,\bm r) - \E_{\theta_N,\xi}\bigl[\phi_{\xi,\Psi}(O_{Ni};\theta_\star,\bm r)\bigr]\Bigr\}
  \right| \\
  &\qquad \le \bigl\|\bm g_{\xi,\Psi}(\bar P_N,\bm r) - \bm g_{\xi,\Psi}(P_{\theta_\star,\xi},\bm r)\bigr\|_2\,\|\widehat P_{N,\xi} - P_{\theta_N,\xi}\|_2
  = o_p(N^{-1/2}).
\end{align*}
Since $\Pp_{\theta_N,\xi}(E_N)\to 1$, we obtain the asymptotic linear expansion
\begin{equation}
  \Psi(\widehat P_{N,\xi};\bm r) - \Psi(P_{\theta_N,\xi};\bm r)
  = \frac{1}{N}\sum_{i=1}^N
    \Bigl\{
      \phi_{\xi,\Psi}(O_{Ni};\theta_\star,\bm r)
      - \E_{\theta_N,\xi}\bigl[\phi_{\xi,\Psi}(O_{Ni};\theta_\star,\bm r)\bigr]
    \Bigr\}
    + o_p(N^{-1/2}).
  \label{eq:asymptotic-linearity}
\end{equation}

\emph{Proof of (i).}
For each $N\ge 1$ and $i\in[N]$, define the centered summand $W_{Ni} := \phi_{\xi,\Psi}(O_{Ni};\theta_\star,\bm r) - \E_{\theta_N,\xi}\bigl[\phi_{\xi,\Psi}(O_{Ni};\theta_\star,\bm r)\bigr]$. Under $P_{\theta_N,\xi}$, the variables $\{W_{Ni}\}_{i=1}^N$ are i.i.d.\ with $\E_{\theta_N,\xi}[W_{Ni}]=0$ and $|W_{Ni}|\le 2B$ almost surely. By Condition~(i) of Definition~\ref{def:regularity} and the finiteness of $\mathcal O$,
\begin{align*}
  \E_{\theta_N,\xi}\bigl[\phi_{\xi,\Psi}(O;\theta_\star,\bm r)\bigr]
  &= \sum_{o\in\mathcal O} \phi_{\xi,\Psi}(o;\theta_\star,\bm r)\,P_{\theta_N,\xi}(o)
  \longrightarrow \E_{\theta_\star,\xi}\bigl[\phi_{\xi,\Psi}(O;\theta_\star,\bm r)\bigr] = 0, \\
  \E_{\theta_N,\xi}\bigl[\phi_{\xi,\Psi}(O;\theta_\star,\bm r)^2\bigr]
  &= \sum_{o\in\mathcal O} \phi_{\xi,\Psi}(o;\theta_\star,\bm r)^2\,P_{\theta_N,\xi}(o)
  \longrightarrow \sigma_{\xi,\Psi}^2(\theta_\star;\bm r).
\end{align*}
Hence
\[
  s_N^2 := \Var_{\theta_N,\xi}(W_{Ni})
  = \E_{\theta_N,\xi}\bigl[\phi_{\xi,\Psi}(O;\theta_\star,\bm r)^2\bigr]
    - \Bigl\{\E_{\theta_N,\xi}\bigl[\phi_{\xi,\Psi}(O;\theta_\star,\bm r)\bigr]\Bigr\}^2
  \longrightarrow \sigma_{\xi,\Psi}^2(\theta_\star;\bm r) \in (0,\infty).
\]
For any $\varepsilon>0$, since $|W_{Ni}|\le 2B$ and $s_N\to\sigma_{\xi,\Psi}(\theta_\star;\bm r)>0$, we have $2B < \varepsilon\sqrt{N}\,s_N$ for all sufficiently large $N$, so $\ind\{|W_{Ni}| > \varepsilon\sqrt{N}\,s_N\} = 0$. The Lindeberg condition therefore holds trivially, and the Lindeberg--Feller central limit theorem gives $(\sqrt{N}\,s_N)^{-1}\sum_{i=1}^N W_{Ni} \xrightarrow{d} \mathcal N(0,1)$. Since $s_N\to\sigma_{\xi,\Psi}(\theta_\star;\bm r)$, applying Slutsky's theorem together with~\eqref{eq:asymptotic-linearity} yields
\[
  \sqrt{N}\bigl\{\Psi(\widehat P_{N,\xi};\bm r) - \Psi(P_{\theta_N,\xi};\bm r)\bigr\}
  = \frac{1}{\sqrt{N}}\sum_{i=1}^N W_{Ni} + o_p(1)
  \xrightarrow{d} \mathcal N\!\left(0,\sigma_{\xi,\Psi}^2(\theta_\star;\bm r)\right).
\]

\emph{Proof of (ii).}
For each $P\in B_\delta(P_{\theta_\star,\xi})\cap\mathcal P(\mathcal O)$, define
\[
  V(P) := \sum_{o\in\mathcal O} P(o)
  \left\{
    g_{\xi,\Psi}(o;P,\bm r)
    - \sum_{o'\in\mathcal O} g_{\xi,\Psi}(o';P,\bm r)\,P(o')
  \right\}^2.
\]
By continuity of $\bm g_{\xi,\Psi}(\cdot,\bm r)$ on $B_\delta(P_{\theta_\star,\xi})$ and finiteness of $\mathcal O$, the map $V$ is continuous on $B_\delta(P_{\theta_\star,\xi})\cap\mathcal P(\mathcal O)$ with $V(P_{\theta_\star,\xi}) = \E_{\theta_\star,\xi}\bigl[\phi_{\xi,\Psi}(O;\theta_\star,\bm r)^2\bigr] = \sigma_{\xi,\Psi}^2(\theta_\star;\bm r)$. Whenever $\widehat P_{N,\xi}\in B_\delta(P_{\theta_\star,\xi})$, we have $\sum_{o'\in\mathcal O} g_{\xi,\Psi}(o';\widehat P_{N,\xi},\bm r)\,\widehat P_{N,\xi}(o') = N^{-1}\sum_{k=1}^N g_{\xi,\Psi}(O_{Nk};\widehat P_{N,\xi},\bm r)$, and hence
\begin{align*}
  \widehat\sigma_{\xi,\Psi}^2
  &= \frac{1}{N}\sum_{i=1}^N \widehat\phi_i^2 \\
  &= \sum_{o\in\mathcal O} \widehat P_{N,\xi}(o)
    \left\{
      g_{\xi,\Psi}(o;\widehat P_{N,\xi},\bm r)
      - \sum_{o'\in\mathcal O} g_{\xi,\Psi}(o';\widehat P_{N,\xi},\bm r)\,\widehat P_{N,\xi}(o')
    \right\}^2
  = V(\widehat P_{N,\xi}).
\end{align*}
For any $\varepsilon > 0$, choose $\eta\in(0,\delta)$ such that $|V(P) - V(P_{\theta_\star,\xi})| \le \varepsilon$ whenever $P\in\mathcal P(\mathcal O)$ and $\|P - P_{\theta_\star,\xi}\|_2 < \eta$. Then
\[
  \Pp_{\theta_N,\xi}\!\left\{\left|\widehat\sigma_{\xi,\Psi}^2 - \sigma_{\xi,\Psi}^2(\theta_\star;\bm r)\right| > \varepsilon\right\}
  \le \Pp_{\theta_N,\xi}\bigl\{\|\widehat P_{N,\xi} - P_{\theta_\star,\xi}\|_2 \ge \eta\bigr\}
  \longrightarrow 0,
\]
proving consistency of $\widehat\sigma_{\xi,\Psi}^2$ under $P_{\theta_N,\xi}$. Combining $\widehat\sigma_{\xi,\Psi} \xrightarrow{p} \sigma_{\xi,\Psi}(\theta_\star;\bm r) > 0$ with part~(i) via Slutsky's theorem yields the studentized $\mathcal N(0,1)$ limit.
\end{proof}

Denote the test statistic and one-sided $z$-test from Section~\ref{subsec:local-analysis} by
\begin{equation}
  Z_{\xi,\Psi}^{(N)}
  := \frac{\sqrt N\,\Psi(\widehat{P}_{N,\xi};\bm r)}{\widehat\sigma_{\xi,\Psi}}
  \qquad\text{and}\qquad
  \varphi_N
  := \ind\!\left\{Z_{\xi,\Psi}^{(N)}>z_{1-\alpha}\right\},
  \label{eq:studentized-local-test}
\end{equation}
respectively, where $z_{1-\alpha} = \Phi^{-1}(1-\alpha)$. The next proposition formalizes the asymptotic level and asymptotic power formula~\eqref{eq:local-efficacy} of the sequence of tests $\bm\varphi = \{\varphi_N\}$ in~\eqref{eq:studentized-local-test}.

\begin{proposition}[Asymptotic level and asymptotic power]
\label{prop:local-level-power}
Let $\bigl(\xi,\Psi(\cdot;\bm r)\bigr)$ be a valid pair, and consider the sequence of tests $\bm\varphi=\{\varphi_N\}$ in~\eqref{eq:studentized-local-test} for $\alpha\in(0,1)$.
\begin{enumerate}[label=(\roman*)]
\item \textbf{Asymptotic level.}
For every fixed $\theta_\star\in\Theta_{\mathcal M}$ with $\ATER(\theta_\star;\bm r)\le 0$ at which $\bigl(\xi,\Psi(\cdot;\bm r)\bigr)$ is regular and $\widehat\sigma_{\xi,\Psi}^{\,2}\xrightarrow{p}\sigma_{\xi,\Psi}^2(\theta_\star;\bm r)$ under $P_{\theta_\star,\xi}$,
\[
  \Pp_{\theta_\star,\xi}\{\varphi_N=1\}
  \longrightarrow
  \begin{cases}
    \alpha, & \ATER(\theta_\star;\bm r) = 0,\\
    0, & \ATER(\theta_\star;\bm r) < 0.
  \end{cases}
\]
In particular, if regularity and variance consistency under $P_{\theta_\star,\xi}$ hold at every $\theta_\star\in\Theta_{\mathcal M}$ with $\ATER(\theta_\star;\bm r)\le 0$, then $\bm\varphi$ has asymptotic level $\alpha$.

\item \textbf{Asymptotic power.}
Let $\{\theta_N\}\subseteq\Theta_{\mathcal M}$ be a local alternative sequence satisfying~\eqref{eq:positive-local-alternative} with limit $\theta_\star\in\Theta_{0}^R(\bm r)$. Suppose $\bigl(\xi,\Psi(\cdot;\bm r)\bigr)$ is regular at $\theta_\star$, the local sensitivity $\lambda_{\xi,\Psi}(\{\theta_N\};\bm r)\in[0,\infty)$ in~\eqref{eq:local-sensitivity} exists and is finite, and $\widehat\sigma_{\xi,\Psi}^{\,2}\xrightarrow{p}\sigma_{\xi,\Psi}^2(\theta_\star;\bm r)$ under $P_{\theta_N,\xi}$. Then, under $P_{\theta_N,\xi}$,
\begin{equation}
  Z_{\xi,\Psi}^{(N)}
  \xrightarrow{d}
  \mathcal N\!\left(h\,\frac{\lambda_{\xi,\Psi}(\{\theta_N\};\bm r)}{\sigma_{\xi,\Psi}(\theta_\star;\bm r)},\, 1\right),
  \label{eq:local-noncentral-limit}
\end{equation}
and consequently,
\begin{equation}
  \pi_{\bm\varphi}\bigl(\{\theta_N\};\xi\bigr)
  =
  1-\Phi\!\left(z_{1-\alpha}-h\,\frac{\lambda_{\xi,\Psi}(\{\theta_N\};\bm r)}{\sigma_{\xi,\Psi}(\theta_\star;\bm r)}\right).
  \label{eq:local-power-formula}
\end{equation}
\end{enumerate}
\end{proposition}

\phantomsection
\label{proof:local-level-power}
\begin{proof}[Proof of Proposition~\ref{prop:local-level-power}]
For any sequence $\{\theta_N\}\subseteq\Theta_{\mathcal M}$ with $\theta_N\to\theta_\star$ (taking $\theta_N\equiv\theta_\star$ in part~(i)), variance consistency and $\sigma_{\xi,\Psi}^2(\theta_\star;\bm r)>0$ imply $\widehat\sigma_{\xi,\Psi}\xrightarrow{p}\sigma_{\xi,\Psi}(\theta_\star;\bm r)>0$. With probability tending to $1$, $\widehat\sigma_{\xi,\Psi}>0$ and
\[
  Z_{\xi,\Psi}^{(N)} = T_N + D_N,
  \quad
  T_N := \frac{\sqrt{N}\bigl\{\Psi(\widehat P_{N,\xi};\bm r)-\Psi(P_{\theta_N,\xi};\bm r)\bigr\}}{\widehat\sigma_{\xi,\Psi}},
  \quad
  D_N := \frac{\sqrt{N}\,\Psi(P_{\theta_N,\xi};\bm r)}{\widehat\sigma_{\xi,\Psi}}.
\]
By Proposition~\ref{prop:asymptotic-normality}(i) and Slutsky's theorem, $T_N\xrightarrow{d}\mathcal N(0,1)$ under $P_{\theta_N,\xi}$.

For part~(i), set $\theta_N\equiv\theta_\star$ with $\ATER(\theta_\star;\bm r)\le 0$. If $\ATER(\theta_\star;\bm r)=0$, validity gives $\Psi(P_{\theta_\star,\xi};\bm r)=0$ and hence $D_N=0$, so $Z_{\xi,\Psi}^{(N)}=T_N\xrightarrow{d}\mathcal N(0,1)$ and $\Pp_{\theta_\star,\xi}\{\varphi_N=1\}\to 1-\Phi(z_{1-\alpha})=\alpha$. If $\ATER(\theta_\star;\bm r)<0$, validity gives $\Psi(P_{\theta_\star,\xi};\bm r)<0$, so $D_N\xrightarrow{p}-\infty$; combined with $T_N=O_p(1)$, this implies $Z_{\xi,\Psi}^{(N)}\xrightarrow{p}-\infty$ and $\Pp_{\theta_\star,\xi}\{\varphi_N=1\}\to 0$. The asymptotic level claim~\eqref{eq:asymptotic-level} follows immediately when these conditions hold for every $\theta_\star\in\Theta_{\mathcal M}$ with $\ATER(\theta_\star;\bm r)\le 0$.

For part~(ii),~\eqref{eq:positive-local-alternative} ensures $\ATER(\theta_N;\bm r)>0$ for all large $N$, so the local sensitivity limit yields
\[
  \sqrt{N}\,\Psi(P_{\theta_N,\xi};\bm r)
  = \bigl\{\sqrt{N}\,\ATER(\theta_N;\bm r)\bigr\}
    \frac{\Psi(P_{\theta_N,\xi};\bm r)}{\ATER(\theta_N;\bm r)}
  \longrightarrow h\,\lambda_{\xi,\Psi}(\{\theta_N\};\bm r),
\]
and hence $D_N\xrightarrow{p} h\,\lambda_{\xi,\Psi}(\{\theta_N\};\bm r)/\sigma_{\xi,\Psi}(\theta_\star;\bm r)$. Applying Slutsky's theorem to $Z_{\xi,\Psi}^{(N)}=T_N+D_N$ gives~\eqref{eq:local-noncentral-limit}, and evaluating $\Pp_{\theta_N,\xi}\{Z_{\xi,\Psi}^{(N)}>z_{1-\alpha}\}$ yields~\eqref{eq:local-power-formula}.
\end{proof}

\phantomsection
\label{proof:local-user-side}
\begin{proof}[Proof of Example~\ref{example:local-user-side}]
Condition~(i) of Definition~\ref{def:regularity} holds automatically under IDM and MNL. For Condition~(ii), write $R(o) := \sum_{j\in S} r_j y_j$ for each $o=\bigl(S,(y_j)_{j\in[M]}\bigr)\in\mathcal O$ (so $R(O_i)=R_i$). On the open neighborhood $U := \bigl\{P\in\mathbb R^{|\mathcal O|} : \sum_{o\in\mathcal O} \ind\{S=S^a\}P(o) > 0 \text{ for } a\in\{T,C\}\bigr\}$ of $P_{\theta_\star,\xi_q^{\mathrm{AB}}}$, the map
\[
  \Psi^{\mathrm{DiM}}(P;\bm r)
  = \frac{\sum_{o\in\mathcal O} \ind\{S=S^T\} R(o) P(o)}{\sum_{o\in\mathcal O} \ind\{S=S^T\} P(o)}
    - \frac{\sum_{o\in\mathcal O} \ind\{S=S^C\} R(o) P(o)}{\sum_{o\in\mathcal O} \ind\{S=S^C\} P(o)}
\]
extends~\eqref{eq:dim-functional} smoothly to $U$ as a difference of ratios of linear functions with strictly positive denominators. Differentiating with respect to $P(o)$ by the quotient rule and evaluating at $P = P_{\theta_\star,\xi_q^{\mathrm{AB}}}$---where the two denominators equal $q$ and $1-q$ and the two ratios equal $R_{\theta_\star}(S^T;\bm r)$ and $R_{\theta_\star}(S^C;\bm r)$---gives
\[
  g_{q,\mathrm{DiM}}(o;P_{\theta_\star,\xi_q^{\mathrm{AB}}},\bm r)
  = \frac{\ind\{S=S^T\}}{q}\bigl\{R(o) - R_{\theta_\star}(S^T;\bm r)\bigr\}
    - \frac{\ind\{S=S^C\}}{1-q}\bigl\{R(o) - R_{\theta_\star}(S^C;\bm r)\bigr\}.
\]
By independence of assignment from potential outcomes and $\ind\{S_i=S^T\}\ind\{S_i=S^C\}=0$ (as $S^T\ne S^C$), $g_{q,\mathrm{DiM}}(O_i;P_{\theta_\star,\xi_q^{\mathrm{AB}}},\bm r)$ has mean $0$ and variance
\[
  \sigma_{q,\mathrm{DiM}}^2(\theta_\star;\bm r)
  = \Var_{\theta_\star,\xi_q^{\mathrm{AB}}}\!\bigl(g_{q,\mathrm{DiM}}(O_i;P_{\theta_\star,\xi_q^{\mathrm{AB}}},\bm r)\bigr)
  = \frac{v_T(\theta_\star;\bm r)}{q} + \frac{v_C(\theta_\star;\bm r)}{1-q}
  \in (0,\infty),
\]
since $q\in(0,1)$, $v_T(\theta_\star;\bm r)+v_C(\theta_\star;\bm r)>0$, and $\mathcal O$ is finite. Thus $\bigl(\xi_q^{\mathrm{AB}},\Psi^{\mathrm{DiM}}(\cdot;\bm r)\bigr)$ is regular at $\theta_\star$, and Proposition~\ref{prop:asymptotic-normality} yields asymptotic variance $\sigma_{q,\mathrm{DiM}}^2(\theta_\star;\bm r)$ together with a consistent plug-in variance estimator.

By Example~\ref{example:user-side-dim-validity}, $\Psi^{\mathrm{DiM}}(P_{\theta,\xi_q^{\mathrm{AB}}};\bm r)=\ATER(\theta;\bm r)$ for all $\theta\in\Theta_{\mathcal M}$, so~\eqref{eq:local-sensitivity} and~\eqref{eq:local-efficacy} give $\lambda_{q,\mathrm{DiM}}=1$ and
\[
  \kappa_{q,\mathrm{DiM}}
  = \sigma_{q,\mathrm{DiM}}^{-1}(\theta_\star;\bm r)
  = \left(\frac{v_T(\theta_\star;\bm r)}{q} + \frac{v_C(\theta_\star;\bm r)}{1-q}\right)^{-1/2}.
\]
Setting $q=1/2$ yields $\kappa_{1/2,\mathrm{DiM}} = \bigl[2\{v_T(\theta_\star;\bm r)+v_C(\theta_\star;\bm r)\}\bigr]^{-1/2}$. When $v_T(\theta_\star;\bm r)>0$ and $v_C(\theta_\star;\bm r)>0$, Cauchy--Schwarz gives
\begin{align*}
  \frac{v_T(\theta_\star;\bm r)}{q} + \frac{v_C(\theta_\star;\bm r)}{1-q}
  &\ge \Bigl(\sqrt{v_T(\theta_\star;\bm r)} + \sqrt{v_C(\theta_\star;\bm r)}\Bigr)^2,
\end{align*}
with equality if and only if
\[
  q
  = q_{\mathrm{DiM}}^{\mathrm{opt}} = \frac{\sqrt{v_T(\theta_\star;\bm r)}}{\sqrt{v_T(\theta_\star;\bm r)}+\sqrt{v_C(\theta_\star;\bm r)}},
\]
yielding $\kappa_{\mathrm{opt},\mathrm{DiM}} = \bigl(\sqrt{v_T(\theta_\star;\bm r)} + \sqrt{v_C(\theta_\star;\bm r)}\bigr)^{-1}$.
\end{proof}

\phantomsection
\label{proof:local-interleaving}
\begin{proof}[Proof of Example~\ref{example:local-interleaving}]
Condition~(i) of Definition~\ref{def:regularity} holds automatically. Writing $Q^R(o) := \sum_{j\in S\cap A^T} r_j y_j - \sum_{j\in S\cap A^C} r_j y_j$ for $o=\bigl(S,(y_j)_{j\in[M]}\bigr)\in\mathcal O$ (so $Q^R(O_i)=Q_i^R$), the linear functional $\Psi^{\mathrm{SM}}(P;\bm r) = \sum_{o\in\mathcal O} Q^R(o)P(o)$ in~\eqref{eq:reward-simple-mean-functional} is smooth on $\mathbb R^{|\mathcal O|}$ with constant partial derivatives $g_{\xi,\mathrm{SM}}(o;P,\bm r) = Q^R(o)$. Because $\mathcal O$ is finite and $\Var_{\theta_\star,\xi}(Q_i^R) > 0$, Condition~(ii) holds with $\sigma_{\xi,\mathrm{SM}}^2(\theta_\star;\bm r) = \Var_{\theta_\star,\xi}(Q_i^R) \in (0,\infty)$. Applying Proposition~\ref{prop:asymptotic-normality} together with~\eqref{eq:local-sensitivity} and~\eqref{eq:local-efficacy} yields the stated formulas for $\lambda_{\xi,\mathrm{SM}}$ and $\kappa_{\xi,\mathrm{SM}}$. Moreover, since $g_{\xi,\mathrm{SM}}(O_i;\widehat P_{N,\xi},\bm r) = Q_i^R$, the consistent plug-in variance estimator~\eqref{eq:plugin-variance-estimator} simplifies to the sample variance $N^{-1}\sum_{i=1}^N (Q_i^R - \overline Q_N^R)^2$.
\end{proof}

\subsection{Optimal Designs in the Homogeneous Setting}
\label{app:homogeneous-proofs}

This subsection provides the proofs for Section~\ref{sec:homogeneous} together with several supplementary results deferred from the main text: an exact characterization of the regular interior null set $\mathcal Z_{\mathcal M}(\bm r)$ (Lemma~\ref{lem:regular-null-domain}), an information bound on efficacy (Lemma~\ref{lem:homogeneous-information-bound}), optimal efficiency for general reward effects under IDM (Proposition~\ref{prop:idm-rewards}), the continuous positive multiplicative representation $\Psi(P;\bm r)=c(P)\Psi^{\mathrm{FDiM}}(P;\bm r)$ underlying Proposition~\ref{prop:fdim-functional-optimality}, and strict efficacy dominance of the union design over user-side A/B tests under MNL (Proposition~\ref{prop:u-dominance}). Under MNL, we write $w_a(\theta) := \sum_{j\in A^a} w_j(\theta)$ for $a\in\{T,C,S\}$.

\begin{lemma}[Characterization of regular interior null parameters]
\label{lem:regular-null-domain}
For the regular interior null set $\mathcal Z_{\mathcal M}(\bm r)$ in~\eqref{eq:maximin-domain}:
\begin{enumerate}[label=(\roman*)]
  \item \textbf{IDM.} For demand ($\bm r=\bm 1$), $\mathcal Z_{\mathrm{IDM}}(\bm 1)=(0,1)^M\cap\Theta_0^R(\bm 1)$. For general rewards $\bm r\in\mathbb R^M$, $\mathcal Z_{\mathrm{IDM}}(\bm r)=(0,1)^M\cap\Theta_0^R(\bm r)$ if $\bm r$ has a nonzero entry in each of $S^T$, $S^C$, and $A^T\cup A^C$, and $\mathcal Z_{\mathrm{IDM}}(\bm r)=\varnothing$ otherwise.
  \item \textbf{MNL.} For demand ($\bm r=\bm 1$), $\mathcal Z_{\mathrm{MNL}}(\bm 1)=\Theta_0^R(\bm 1)$. For general rewards $\bm r\in\mathbb R^M$:
  \begin{itemize}
    \item if $\bm r$ vanishes identically on $S^T$ or $S^C$, then $\mathcal Z_{\mathrm{MNL}}(\bm r)=\varnothing$;
    \item if $\bm r$ has a nonzero entry in each of $S^T$ and $S^C$, then $\mathcal Z_{\mathrm{MNL}}(\bm r)=\Theta_0^R(\bm r)$, except when all exclusive items in $A^T\cup A^C$ share a common reward $c\in\mathbb R$ differing from some shared item $s\in A^S$, in which case
    \[
      \mathcal Z_{\mathrm{MNL}}(\bm r)
      = \Theta_0^R(\bm r)\setminus\Bigl\{\theta_\star\in(0,\infty)^M : \sum_{j\in A^S}(r_j-c)w_j(\theta_\star)=c,\; w_T(\theta_\star)=w_C(\theta_\star)\Bigr\},
    \]
    where the excluded set has measure zero in $\Theta_0^R(\bm r)$.
  \end{itemize}
\end{enumerate}
\end{lemma}

\begin{proof}
\emph{Part~(i) (IDM).} Here $\operatorname{int}(\Theta_{\mathrm{IDM}})=(0,1)^M$. At any $\theta_\star\in(0,1)^M$, $\ATER(\theta;\bm r)=\sum_{j\in A^T} r_j p_j(\theta)-\sum_{j\in A^C} r_j p_j(\theta)$ and $v_a(\theta_\star;\bm r)=\sum_{j\in S^a} r_j^2 p_j(\theta_\star)\{1-p_j(\theta_\star)\}$ for $a\in\{T,C\}$. Since $p_j(\theta_\star)\{1-p_j(\theta_\star)\}>0$ for all $j\in[M]$, $v_a(\theta_\star;\bm r)>0$ holds if and only if $r_j\ne 0$ for some $j\in S^a$, and $\nabla_\theta\ATER(\theta_\star;\bm r)\ne\bm 0$ holds if and only if $r_j\ne 0$ for some $j\in A^T\cup A^C$ (otherwise $\ATER(\theta;\bm r)\equiv 0$). Because these three conditions depend only on $\bm r$ and not on $\theta_\star\in(0,1)^M$, $\mathcal Z_{\mathrm{IDM}}(\bm r)=(0,1)^M\cap\Theta_0^R(\bm r)$ when all three hold and $\mathcal Z_{\mathrm{IDM}}(\bm r)=\varnothing$ otherwise. For $\bm r=\bm 1$, all three hold automatically since $A^T,A^C\ne\varnothing$.

\emph{Part~(ii) (MNL).} Here $\operatorname{int}(\Theta_{\mathrm{MNL}})=(0,\infty)^M=\Theta_{\mathrm{MNL}}$. At any $\theta_\star\in\Theta_0^R(\bm r)$, let $R_\star:=R_{\theta_\star}(S^T;\bm r)=R_{\theta_\star}(S^C;\bm r)$. Because the outside option (reward $0$) and every $j\in S^a$ have strictly positive choice probabilities under $S^a$, $v_a(\theta_\star;\bm r)>0$ holds if and only if $r_j\ne 0$ for some $j\in S^a$ ($a\in\{T,C\}$). Direct differentiation yields
\[
  \frac{\partial\ATER}{\partial w_j}(\theta_\star;\bm r)
  = \begin{cases}
    \dfrac{r_j-R_\star}{1+w_T(\theta_\star)+w_S(\theta_\star)}, & j\in A^T,\\[8pt]
    -\dfrac{r_j-R_\star}{1+w_C(\theta_\star)+w_S(\theta_\star)}, & j\in A^C,\\[8pt]
    (r_j-R_\star)\!\left(\dfrac{1}{1+w_T(\theta_\star)+w_S(\theta_\star)}-\dfrac{1}{1+w_C(\theta_\star)+w_S(\theta_\star)}\right), & j\in A^S.
  \end{cases}
\]
For demand ($\bm r=\bm 1$), $v_T(\theta_\star;\bm 1),v_C(\theta_\star;\bm 1)>0$ hold automatically and $R_\star < 1$, so $\partial\ATED(\theta_\star)/\partial w_j > 0$ for every $j\in A^T\ne\varnothing$; hence $\mathcal Z_{\mathrm{MNL}}(\bm 1)=\Theta_0^R(\bm 1)$. For general rewards $\bm r\in\mathbb R^M$, if $\bm r$ vanishes identically on $S^T$ or $S^C$, then $v_T(\theta_\star;\bm r)=0$ or $v_C(\theta_\star;\bm r)=0$ for every $\theta_\star\in\Theta_0^R(\bm r)$, so $\mathcal Z_{\mathrm{MNL}}(\bm r)=\varnothing$. Suppose instead that $\bm r$ has a nonzero entry in each of $S^T$ and $S^C$, so $v_T(\theta_\star;\bm r),v_C(\theta_\star;\bm r)>0$ for every $\theta_\star\in\Theta_0^R(\bm r)$. By the gradient formula above, $\nabla_\theta\ATER(\theta_\star;\bm r)=\bm 0$ holds if and only if three conditions are met simultaneously:
\begin{enumerate}[label=(\alph*)]
  \item $r_j=R_\star$ for every exclusive item $j\in A^T\cup A^C$ (so all exclusive items share a common reward $c=R_\star$);
  \item $\sum_{j\in A^S}(r_j-c)w_j(\theta_\star)=c$, obtained by rewriting $R_{\theta_\star}(S^T;\bm r)=c$ as $\sum_{j\in S^T}(r_j-c)w_j(\theta_\star)=c$ and dropping the $A^T$ terms where $r_j=c$; since $\bm r$ is nonzero on $S^T$, this forces $A^S\ne\varnothing$ and $r_s\ne c$ for some $s\in A^S$ (otherwise the left-hand side vanishes, giving $c=0$ and hence $r_j=0$ on all of $S^T$);
  \item $w_T(\theta_\star)=w_C(\theta_\star)$, ensuring $\partial\ATER/\partial w_s=0$ despite $r_s\ne c$.
\end{enumerate}
Thus $\mathcal Z_{\mathrm{MNL}}(\bm r)=\Theta_0^R(\bm r)$ unless all exclusive items share a common reward $c$ differing from some shared item, in which case the excluded stationary points are precisely those satisfying~(b) and~(c) (any such $\theta_\star\in(0,\infty)^M$ automatically satisfies $R_{\theta_\star}(S^T;\bm r)=R_{\theta_\star}(S^C;\bm r)=c$ and hence lies in $\Theta_0^R(\bm r)$). Because~(b) and~(c) impose two orthogonal linear constraints in $(0,\infty)^M$ (supported on the disjoint sets $A^S$ and $A^T\cup A^C$), while $\{\theta\in(0,\infty)^M : w_T(\theta)=w_C(\theta)\}\subseteq\Theta_0^R(\bm r)$ is $(M-1)$-dimensional, the excluded set has dimension at most $M-2$ and hence measure zero in $\Theta_0^R(\bm r)$.
\end{proof}

\phantomsection
\label{proof:homogeneous-local-sensitivity}
\begin{proof}[Proof of Lemma~\ref{lem:homogeneous-local-sensitivity}]
\emph{Step 1: Smoothness and gradient collinearity.}
View $f(\theta) := \Psi(P_{\theta,\xi};\bm r)$ and $\ATER(\theta;\bm r)$ as functions of $\theta\in\Theta_{\mathcal M}$. Since $\theta_\star\in\operatorname{int}(\Theta_{\mathcal M})$ (namely $(0,1)^M$ under IDM and $(0,\infty)^M$ under MNL), both the observation probability map $\theta\mapsto P_{\theta,\xi}\in\mathbb R^{|\mathcal O|}$ and $\ATER(\theta;\bm r)$ are continuously differentiable on an open ball $B_\delta(\theta_\star)\subseteq\operatorname{int}(\Theta_{\mathcal M})$. By regularity (Definition~\ref{def:regularity}(ii)), $\Psi(\cdot;\bm r)$ admits a continuously differentiable extension to an open neighborhood $U\subseteq\mathbb R^{|\mathcal O|}$ of $P_{\theta_\star,\xi}$. Shrinking $\delta>0$ if necessary so that $P_{\theta,\xi}\in U$ for all $\theta\in B_\delta(\theta_\star)$, the chain rule implies that $f$ is continuously differentiable on $B_\delta(\theta_\star)$.

Set $\bm a := \nabla_\theta\ATER(\theta_\star;\bm r) \ne \bm 0$. Since $\ATER(\theta_\star;\bm r)=0$, validity gives $f(\theta_\star)=0$. Fix any $\bm u\in\mathbb R^M$. For all sufficiently small $t>0$, $\theta_\star + t\bm u\in B_\delta(\theta_\star)$, and differentiability yields
\[
  \ATER(\theta_\star + t\bm u;\bm r) = t\,\bm a^\top\bm u + o(t),
  \qquad
  f(\theta_\star + t\bm u) = t\,\nabla f(\theta_\star)^\top\bm u + o(t).
\]
If $\bm a^\top\bm u > 0$, then $\ATER(\theta_\star + t\bm u;\bm r) > 0$ for all sufficiently small $t>0$, so validity implies $f(\theta_\star + t\bm u) > 0$ and hence $\nabla f(\theta_\star)^\top\bm u \ge 0$. Symmetrically, $\bm a^\top\bm u < 0$ implies $\nabla f(\theta_\star)^\top\bm u \le 0$. For any $\bm u$ with $\bm a^\top\bm u = 0$, applying these inequalities to $\bm u \pm \varepsilon\bm a$ and letting $\varepsilon\downarrow 0$ yields $\nabla f(\theta_\star)^\top\bm u = 0$. Therefore $\ker(\bm a^\top)\subseteq\ker\bigl(\nabla f(\theta_\star)^\top\bigr)$, so $\nabla f(\theta_\star) = \lambda\bm a$ for a unique scalar $\lambda\in\mathbb R$. Choosing $\bm u = \bm a$ gives $\lambda\|\bm a\|^2 = \nabla f(\theta_\star)^\top\bm a \ge 0$, whence $\lambda \ge 0$. That is,
\begin{equation}
  \nabla_\theta\Psi(P_{\theta,\xi};\bm r)\Big|_{\theta=\theta_\star}
  = \nabla f(\theta_\star)
  = \lambda\,\nabla_\theta\ATER(\theta_\star;\bm r).
  \label{eq:app-gradient-collinearity}
\end{equation}

\emph{Step 2: Sequence-independent local sensitivity.}
By continuity of $\nabla_\theta\ATER(\cdot;\bm r)$ and $\nabla_\theta\ATER(\theta_\star;\bm r)^\top\bm a = \|\bm a\|^2 > 0$, we may shrink $\delta>0$ so that $\nabla_\theta\ATER(\theta;\bm r)^\top\bm a > 0$ on $B_\delta(\theta_\star)$. Define $H(t,\theta) := \ATER(\theta - t\bm a;\bm r)$ near $(0,\theta_\star)$. Since $H(0,\theta_\star)=0$ and $\partial_t H(0,\theta_\star)=-\|\bm a\|^2\ne 0$, the implicit function theorem yields $\delta'\in(0,\delta]$ and a continuous map $t: B_{\delta'}(\theta_\star)\to\mathbb R$ with $t(\theta_\star)=0$ such that every $\theta\in B_{\delta'}(\theta_\star)$ has $\tilde\theta := \theta - t(\theta)\bm a \in B_\delta(\theta_\star)$ satisfying $\ATER(\tilde\theta;\bm r)=0$, and hence $f(\tilde\theta)=0$ by validity.

Fix any $\theta\in B_{\delta'}(\theta_\star)$ with $\ATER(\theta;\bm r)\ne 0$, so that $t(\theta)\ne 0$. On $[0,1]$, the segment $\theta(s) := \tilde\theta + s\,t(\theta)\bm a$ lies in $B_\delta(\theta_\star)$ and satisfies $\frac{d}{ds}\ATER(\theta(s);\bm r) = t(\theta)\,\nabla_\theta\ATER(\theta(s);\bm r)^\top\bm a \ne 0$. Applying Cauchy's mean value theorem to $s\mapsto f(\theta(s))$ and $s\mapsto \ATER(\theta(s);\bm r)$ on $[0,1]$ yields a point $\bar\theta$ on this segment such that
\[
  \frac{\Psi(P_{\theta,\xi};\bm r)}{\ATER(\theta;\bm r)}
  = \frac{f(\theta) - f(\tilde\theta)}{\ATER(\theta;\bm r) - \ATER(\tilde\theta;\bm r)}
  = \frac{\nabla f(\bar\theta)^\top\bm a}{\nabla_\theta\ATER(\bar\theta;\bm r)^\top\bm a}.
\]
As $\theta\to\theta_\star$ with $\ATER(\theta;\bm r)\ne 0$, we have $t(\theta)\to 0$ and hence $\tilde\theta,\bar\theta\to\theta_\star$. By continuity of $\nabla f$ and $\nabla_\theta\ATER(\cdot;\bm r)$ together with~\eqref{eq:app-gradient-collinearity}, this ratio converges to $\lambda\|\bm a\|^2/\|\bm a\|^2 = \lambda$. Consequently, $\Psi(P_{\theta_N,\xi};\bm r)/\ATER(\theta_N;\bm r)\to\lambda$ along every sequence $\{\theta_N\}\subseteq\Theta_{\mathcal M}$ satisfying~\eqref{eq:positive-local-alternative} with limit $\theta_\star$. Setting $\lambda_{\xi,\Psi}(\theta_\star;\bm r):=\lambda\in[0,\infty)$, uniqueness follows because at least one such sequence exists: for any $h>0$, $\theta_N := \theta_\star + N^{-1/2}(h/\|\bm a\|^2)\bm a$ lies in $\Theta_{\mathcal M}$ for large $N$ and satisfies~\eqref{eq:positive-local-alternative}.
\end{proof}

\begin{lemma}[Information bound on efficacy]
\label{lem:homogeneous-information-bound}
Under $\mathcal M\in\{\mathrm{IDM},\mathrm{MNL}\}$, let $\theta_\star\in\mathcal Z_{\mathcal M}(\bm r)$, and suppose $\bigl(\xi,\Psi(\cdot;\bm r)\bigr)$ is valid over $\mathcal M$ and regular at $\theta_\star$. Define the observed-data score $\bm s_\xi(o;\theta_\star) := \nabla_\theta\log P_{\theta,\xi}(o)\big|_{\theta=\theta_\star}$ on $\{o\in\mathcal O : P_{\theta_\star,\xi}(o)>0\}$. Then, for every direction $\bm u\in\mathbb R^M$ with $\bm u^\top\nabla_\theta\ATER(\theta_\star;\bm r) \ne 0$,
\begin{equation}
  \kappa_{\xi,\Psi}^2(\theta_\star;\bm r)
  \le \frac{\E_{\theta_\star,\xi}\!\bigl[\{\bm u^\top\bm s_\xi(O;\theta_\star)\}^2\bigr]}
           {\{\bm u^\top\nabla_\theta\ATER(\theta_\star;\bm r)\}^2}.
  \label{eq:homogeneous-efficacy-information}
\end{equation}
\end{lemma}

\begin{proof}
Let $\phi_{\xi,\Psi}(\cdot;\theta_\star,\bm r)$ be the influence function in~\eqref{eq:influence-function} and $\lambda_{\xi,\Psi}(\theta_\star;\bm r)\in[0,\infty)$ be the local sensitivity from Lemma~\ref{lem:homogeneous-local-sensitivity}. Applying the chain rule to $\theta\mapsto\Psi(P_{\theta,\xi};\bm r)$ at $\theta_\star$ and using $\sum_{o\in\mathcal O}\nabla_\theta P_{\theta,\xi}(o)\big|_{\theta=\theta_\star} = \bm 0$ to subtract the constant $\E_{\theta_\star,\xi}[g_{\xi,\Psi}(O;P_{\theta_\star,\xi},\bm r)]$ gives
\[
  \nabla_\theta\Psi(P_{\theta,\xi};\bm r)\Big|_{\theta=\theta_\star}
  = \sum_{o\in\mathcal O} \phi_{\xi,\Psi}(o;\theta_\star,\bm r)\,\nabla_\theta P_{\theta,\xi}(o)\Big|_{\theta=\theta_\star}.
\]
Because $\theta_\star\in\operatorname{int}(\Theta_{\mathcal M})$, the support $\{o\in\mathcal O : P_{\theta,\xi}(o)>0\}$ is locally constant around $\theta_\star$; hence $\nabla_\theta P_{\theta,\xi}(o)\big|_{\theta=\theta_\star}$ vanishes when $P_{\theta_\star,\xi}(o)=0$ and equals $P_{\theta_\star,\xi}(o)\,\bm s_\xi(o;\theta_\star)$ otherwise. Combining this with~\eqref{eq:app-gradient-collinearity} (where $\lambda=\lambda_{\xi,\Psi}(\theta_\star;\bm r)$ by Step~2 of the proof of Lemma~\ref{lem:homogeneous-local-sensitivity}) yields the score representation
\begin{equation}
  \E_{\theta_\star,\xi}\!\bigl[\phi_{\xi,\Psi}(O;\theta_\star,\bm r)\,\bm s_\xi(O;\theta_\star)\bigr]
  = \lambda_{\xi,\Psi}(\theta_\star;\bm r)\,\nabla_\theta\ATER(\theta_\star;\bm r).
  \label{eq:homogeneous-score-representation}
\end{equation}
Taking the inner product of~\eqref{eq:homogeneous-score-representation} with any $\bm u\in\mathbb R^M$ satisfying $\bm u^\top\nabla_\theta\ATER(\theta_\star;\bm r)\ne 0$ and applying Cauchy--Schwarz gives
\begin{align*}
  \lambda_{\xi,\Psi}(\theta_\star;\bm r)^2\{\bm u^\top\nabla_\theta\ATER(\theta_\star;\bm r)\}^2
  &= \Bigl(\E_{\theta_\star,\xi}\!\bigl[\phi_{\xi,\Psi}(O;\theta_\star,\bm r)\,\bm u^\top\bm s_\xi(O;\theta_\star)\bigr]\Bigr)^2\\
  &\le \sigma_{\xi,\Psi}^2(\theta_\star;\bm r)\,\E_{\theta_\star,\xi}\!\bigl[\{\bm u^\top\bm s_\xi(O;\theta_\star)\}^2\bigr].
\end{align*}
Dividing both sides by $\sigma_{\xi,\Psi}^2(\theta_\star;\bm r)\{\bm u^\top\nabla_\theta\ATER(\theta_\star;\bm r)\}^2 > 0$ establishes~\eqref{eq:homogeneous-efficacy-information}.
\end{proof}

\medskip
\noindent\textbf{Demand Effects (Section~\ref{subsec:homogeneous-demand}).}\par\nobreak\smallskip

\phantomsection
\label{proof:maximin-demand}
\begin{proof}[Proof of Theorem~\ref{thm:maximin-demand}]
Throughout, Lemma~\ref{lem:homogeneous-local-sensitivity} and Proposition~\ref{prop:asymptotic-normality} ensure that for every $\theta_\star\in\mathcal Z_{\mathcal M}(\bm 1)$ and every pair $\bigl(\xi,\Psi(\cdot;\bm 1)\bigr)$ that is valid over $\mathcal M$ and regular at $\theta_\star$, the efficacy $\kappa_{\xi,\Psi}(\theta_\star;\bm 1)$ is well-defined and independent of the local alternative sequence converging to $\theta_\star$. We treat IDM and MNL separately.

\emph{Case 1: IDM.}
First suppose a design $\xi$ displays every exclusive item almost surely, i.e., $\Pp_\xi\{A^T\cup A^C \subseteq S_i\} = 1$ (in particular, $\xi=\xi_{\mathrm{SD}}$). Fix any $\theta_\star\in\mathcal Z_{\mathrm{IDM}}(\bm 1)\subseteq(0,1)^M$. Because shared-item terms cancel in $Q_i^D$ and item selections are independent,
\[
  \E_{\theta,\xi}[Q_i^D] = \ATED(\theta),
  \qquad
  \Var_{\theta_\star,\xi}(Q_i^D) = \sum_{j\in A^T\cup A^C} p_j(\theta_\star)\bigl\{1-p_j(\theta_\star)\bigr\} > 0,
\]
where strict positivity follows from $A^T,A^C\ne\varnothing$ and $0<p_j(\theta_\star)<1$ for all $j\in A^T\cup A^C$. Hence $\bigl(\xi,\Psi^{\mathrm{SM}}(\cdot;\bm 1)\bigr)$ is valid over IDM with $\lambda_{\xi,\mathrm{SM}}=1$, and by Example~\ref{example:local-interleaving} it is regular at every $\theta_\star\in\mathcal Z_{\mathrm{IDM}}(\bm 1)$ with
\begin{equation}
  \kappa_{\xi,\mathrm{SM}}^2(\theta_\star;\bm 1)
  = \kappa_{\xi_{\mathrm{SD}},\mathrm{SM}}^2(\theta_\star;\bm 1)
  = \left[\sum_{j\in A^T\cup A^C} p_j(\theta_\star)\bigl\{1-p_j(\theta_\star)\bigr\}\right]^{-1}.
  \label{eq:idm-sd-efficacy}
\end{equation}
Thus $(\xi,\Psi^{\mathrm{SM}})\in\mathcal A_{\mathrm{IDM}}(\{\bm 1\})$. Moreover, since
\[
  v_T(\theta_\star;\bm 1) + v_C(\theta_\star;\bm 1)
  = \sum_{j\in A^T\cup A^C} p_j(\theta_\star)\bigl\{1-p_j(\theta_\star)\bigr\}
  + 2\sum_{j\in A^S} p_j(\theta_\star)\bigl\{1-p_j(\theta_\star)\bigr\}
  \ge \Var_{\theta_\star,\xi}(Q_i^D)
\]
and $\sigma_{1/2,\mathrm{DiM}}^2(\theta_\star;\bm 1) = 2\{v_T(\theta_\star;\bm 1)+v_C(\theta_\star;\bm 1)\}$, we obtain $\kappa_{\xi,\mathrm{SM}}^2(\theta_\star;\bm 1) \ge 2\kappa_{1/2,\mathrm{DiM}}^2(\theta_\star;\bm 1)$ for every $\theta_\star\in\mathcal Z_{\mathrm{IDM}}(\bm 1)$, establishing the lower bound $2$.

For the matching upper bound and necessity, fix any pair $\bigl(\xi,\Psi(\cdot;\bm 1)\bigr)$ that is valid over IDM and regular at $\theta_\star\in\mathcal Z_{\mathrm{IDM}}(\bm 1)$. Every exclusive item $j\in A^T\cup A^C$ must satisfy $\Pp_\xi\{j\in S_i\} > 0$; otherwise, varying $p_j$ in a neighborhood of $p_j(\theta_\star)\in(0,1)$ leaves $P_{\theta,\xi}$ unchanged while changing the sign of $\ATED(\theta)$ across zero, contradicting validity. For each $j\in A^T\cup A^C$, the $j$th component of the observed-data score $\bm s_\xi(O_i;\theta_\star)$ (with respect to $p_j$ at $\theta_\star$) is
\[
  s_{\xi,j}(O_i;\theta_\star)
  = \frac{\ind\{j\in S_i\}\{Y_{ij}(S_i)-p_j(\theta_\star)\}}{p_j(\theta_\star)\{1-p_j(\theta_\star)\}},
  \qquad
  \E_{\theta_\star,\xi}\bigl[s_{\xi,j}(O_i;\theta_\star)^2\bigr]
  = \frac{\Pp_\xi\{j\in S_i\}}{p_j(\theta_\star)\{1-p_j(\theta_\star)\}} > 0.
\]
By conditional independence of item selections given $S_i$, $\E_{\theta_\star,\xi}[s_{\xi,j}(O_i;\theta_\star)\,s_{\xi,k}(O_i;\theta_\star)] = 0$ for all $j\ne k$, even if the display indicators are dependent. Define $\bm u\in\mathbb R^M$ by $u_j := p_j(\theta_\star)\{1-p_j(\theta_\star)\}/\Pp_\xi\{j\in S_i\}$ for $j\in A^T$, $u_j := -p_j(\theta_\star)\{1-p_j(\theta_\star)\}/\Pp_\xi\{j\in S_i\}$ for $j\in A^C$, and $u_j := 0$ otherwise. Since $\partial_{p_j}\ATED(\theta_\star) = 1$ on $A^T$ and $-1$ on $A^C$, orthogonality of $\{s_{\xi,j}(O_i;\theta_\star)\}$ gives
\[
  \bm u^\top\nabla_\theta\ATED(\theta_\star)
  = \E_{\theta_\star,\xi}\!\bigl[\{\bm u^\top\bm s_\xi(O_i;\theta_\star)\}^2\bigr]
  = \sum_{j\in A^T\cup A^C}\frac{p_j(\theta_\star)\{1-p_j(\theta_\star)\}}{\Pp_\xi\{j\in S_i\}} > 0.
\]
Applying Lemma~\ref{lem:homogeneous-information-bound} yields
\begin{equation}
  \begin{split}
    \kappa_{\xi,\Psi}^2(\theta_\star;\bm 1)
    &\le \left[\sum_{j\in A^T\cup A^C}\frac{p_j(\theta_\star)\{1-p_j(\theta_\star)\}}{\Pp_\xi\{j\in S_i\}}\right]^{-1}\\
    &\le \left[\sum_{j\in A^T\cup A^C} p_j(\theta_\star)\bigl\{1-p_j(\theta_\star)\bigr\}\right]^{-1}
    = \kappa_{\xi_{\mathrm{SD}},\mathrm{SM}}^2(\theta_\star;\bm 1).
  \end{split}
  \label{eq:idm-demand-information}
\end{equation}
Now take any $(\xi,\Psi)\in\mathcal A_{\mathrm{IDM}}(\{\bm 1\})$. For any $\varepsilon\in(0,1)$, define $\theta_\varepsilon\in(0,1)^M$ by setting $p_j(\theta_\varepsilon)=1/2$ for $j\notin A^S$ and $p_j(\theta_\varepsilon)=\varepsilon$ for $j\in A^S$. Because $|S^T|=|S^C|$ and $S^T\ne S^C$, we have $|A^T|=|A^C|\ge 1$, so $\ATED(\theta_\varepsilon) = (1/2)(|A^T|-|A^C|) = 0$ and thus $\theta_\varepsilon\in(0,1)^M\cap\Theta_0^R(\bm 1)=\mathcal Z_{\mathrm{IDM}}(\bm 1)$ by Lemma~\ref{lem:regular-null-domain}(i), with $v_T(\theta_\varepsilon;\bm 1)=v_C(\theta_\varepsilon;\bm 1)=(1/4)|A^T| + |A^S|\varepsilon(1-\varepsilon)$. Applying the first inequality in~\eqref{eq:idm-demand-information} at $\theta_\varepsilon$ and using $\sigma_{1/2,\mathrm{DiM}}^2(\theta_\varepsilon;\bm 1)=2\{v_T(\theta_\varepsilon;\bm 1)+v_C(\theta_\varepsilon;\bm 1)\}$ yields
\[
  \frac{\kappa_{\xi,\Psi}^2(\theta_\varepsilon;\bm 1)}{\kappa_{1/2,\mathrm{DiM}}^2(\theta_\varepsilon;\bm 1)}
  \le \frac{2\bigl\{\frac14|A^T\cup A^C| + 2|A^S|\varepsilon(1-\varepsilon)\bigr\}}
           {\frac14\sum_{j\in A^T\cup A^C} \Pp_\xi\{j\in S_i\}^{-1}}.
\]
Letting $\varepsilon\downarrow 0$ and using $\Pp_\xi\{j\in S_i\}\le 1$ gives
\[
  \inf_{\theta_\star\in\mathcal Z_{\mathrm{IDM}}(\bm 1)}
  \frac{\kappa_{\xi,\Psi}^2(\theta_\star;\bm 1)}{\kappa_{1/2,\mathrm{DiM}}^2(\theta_\star;\bm 1)}
  \le \frac{2|A^T\cup A^C|}{\sum_{j\in A^T\cup A^C}\Pp_\xi\{j\in S_i\}^{-1}}
  \le 2.
\]
Hence the maximin value is $2$, attained by $(\xi,\Psi^{\mathrm{SM}})$ whenever $\Pp_\xi\{A^T\cup A^C \subseteq S_i\}=1$, and equality in the final display forces $\Pp_\xi\{j\in S_i\} = 1$ for every $j\in A^T\cup A^C$, i.e., $\xi$ must display every exclusive item almost surely.

\emph{Case 2: MNL.}
First suppose a design $\xi$ satisfies $\Pp_\xi\{A^T\cup A^C \subseteq S_i\}=1$. For any $\theta\in\Theta_{\mathrm{MNL}}$, we have
\[
  \E_{\theta,\xi}[Q_i^D]
  = \{w_T(\theta)-w_C(\theta)\}\,\E_\xi\!\left[\frac{1}{1+w_T(\theta)+w_C(\theta)+\sum_{j\in S_i\cap A^S} w_j(\theta)}\right].
\]
Because the expectation on the right-hand side is strictly positive, $\E_{\theta,\xi}[Q_i^D]$ has the same sign as $w_T(\theta)-w_C(\theta)$ and hence as $\ATED(\theta)$, so $\bigl(\xi,\Psi^{\mathrm{SM}}(\cdot;\bm 1)\bigr)$ is valid over MNL. Fix any $\theta_\star\in\mathcal Z_{\mathrm{MNL}}(\bm 1)$, where $w_T(\theta_\star)=w_C(\theta_\star)>0$ and $w_S(\theta_\star)\ge 0$. At $\theta_\star$, $\E_{\theta_\star}[Q_i^D\mid S_i]=0$ almost surely and
\[
  \Var_{\theta_\star,\xi}(Q_i^D)
  = \E_{\theta_\star,\xi}\bigl[(Q_i^D)^2\bigr]
  = 2w_T(\theta_\star)\,\E_\xi\!\left[\frac{1}{1+2w_T(\theta_\star)+\sum_{j\in S_i\cap A^S} w_j(\theta_\star)}\right] > 0,
\]
so by Example~\ref{example:local-interleaving}, $\bigl(\xi,\Psi^{\mathrm{SM}}(\cdot;\bm 1)\bigr)$ is regular at every $\theta_\star\in\mathcal Z_{\mathrm{MNL}}(\bm 1)$ and thus $(\xi,\Psi^{\mathrm{SM}})\in\mathcal A_{\mathrm{MNL}}(\{\bm 1\})$. Along any sequence $\theta_N\to\theta_\star$ with $\ATED(\theta_N)\ne 0$,
\[
  \frac{\E_{\theta_N,\xi}[Q_i^D]}{\ATED(\theta_N)}
  \longrightarrow \{1+w_S(\theta_\star)+w_T(\theta_\star)\}^2\,\E_\xi\!\left[\frac{1}{1+2w_T(\theta_\star)+\sum_{j\in S_i\cap A^S} w_j(\theta_\star)}\right],
\]
which gives
\begin{equation}
  \begin{split}
    \kappa_{\xi,\mathrm{SM}}^2(\theta_\star;\bm 1)
    &= \frac{\{1+w_S(\theta_\star)+w_T(\theta_\star)\}^4}{2w_T(\theta_\star)}\,
       \E_\xi\!\left[\frac{1}{1+2w_T(\theta_\star)+\sum_{j\in S_i\cap A^S} w_j(\theta_\star)}\right]\\
    &\ge \frac{\{1+w_S(\theta_\star)+w_T(\theta_\star)\}^4}{2w_T(\theta_\star)\{1+2w_T(\theta_\star)+w_S(\theta_\star)\}},
  \end{split}
  \label{eq:mnl-exclusive-efficacy}
\end{equation}
where the inequality uses $\sum_{j\in S_i\cap A^S} w_j(\theta_\star)\le w_S(\theta_\star)$ almost surely (while for $\xi=\xi_{\mathrm{SD}}$, we have $S_i\cap A^S=\varnothing$ almost surely and the first equality gives $\kappa_{\xi_{\mathrm{SD}},\mathrm{SM}}^2(\theta_\star;\bm 1) = \{1+w_S(\theta_\star)+w_T(\theta_\star)\}^4 / \bigl[2w_T(\theta_\star)\{1+2w_T(\theta_\star)\}\bigr]$). Meanwhile, under MNL at $\theta_\star$, the user-side demand outcome under either $S^T$ or $S^C$ is Bernoulli with mean $\{w_T(\theta_\star)+w_S(\theta_\star)\}/\{1+w_T(\theta_\star)+w_S(\theta_\star)\}$, so $v_T(\theta_\star;\bm 1)=v_C(\theta_\star;\bm 1)=\{w_T(\theta_\star)+w_S(\theta_\star)\}/\{1+w_T(\theta_\star)+w_S(\theta_\star)\}^2$ and
\[
  \kappa_{1/2,\mathrm{DiM}}^2(\theta_\star;\bm 1)
  = \frac{\{1+w_S(\theta_\star)+w_T(\theta_\star)\}^2}{4\{w_S(\theta_\star)+w_T(\theta_\star)\}}.
\]
Because $w_S(\theta_\star)\ge 0$ and $w_T(\theta_\star)>0$, we have $w_S(\theta_\star)+w_T(\theta_\star)\ge w_T(\theta_\star)$ and $\{1+w_S(\theta_\star)+w_T(\theta_\star)\}^2 = 1+2w_T(\theta_\star)+2w_S(\theta_\star)+\{w_S(\theta_\star)+w_T(\theta_\star)\}^2 > 1+2w_T(\theta_\star)+w_S(\theta_\star)$. Combining this with~\eqref{eq:mnl-exclusive-efficacy} yields
\[
  \frac{\kappa_{\xi,\mathrm{SM}}^2(\theta_\star;\bm 1)}{\kappa_{1/2,\mathrm{DiM}}^2(\theta_\star;\bm 1)}
  \ge 2\,\frac{\{w_S(\theta_\star)+w_T(\theta_\star)\}\{1+w_S(\theta_\star)+w_T(\theta_\star)\}^2}
              {w_T(\theta_\star)\{1+2w_T(\theta_\star)+w_S(\theta_\star)\}}
  > 2
\]
for every $\theta_\star\in\mathcal Z_{\mathrm{MNL}}(\bm 1)$, establishing the lower bound $2$.

For the matching upper bound and necessity, fix any $\theta_\star\in\mathcal Z_{\mathrm{MNL}}(\bm 1)$ (where $w_T(\theta_\star)=w_C(\theta_\star)>0$ and $w_S(\theta_\star)\ge 0$) and any pair $\bigl(\xi,\Psi(\cdot;\bm 1)\bigr)$ valid over MNL and regular at $\theta_\star$. Define the direction $\bm u\in\mathbb R^M$ by $u_j := w_j(\theta_\star)$ for $j\in A^T$, $u_j := -w_j(\theta_\star)$ for $j\in A^C$, and $u_j := 0$ otherwise. Using the gradient formula in the proof of Lemma~\ref{lem:regular-null-domain}(ii) (where $\bm r=\bm 1$, $w_T(\theta_\star)=w_C(\theta_\star)$, and $1-R_\star = \{1+w_S(\theta_\star)+w_T(\theta_\star)\}^{-1}$),
\[
  G(\theta_\star)
  := \bm u^\top\nabla_\theta\ATED(\theta_\star)
   = \frac{2w_T(\theta_\star)}{\{1+w_S(\theta_\star)+w_T(\theta_\star)\}^2} > 0.
\]
Moreover, differentiating $\log P_{\theta,\xi}(o) = \log\xi(S) + \sum_{j\in S} y_j\log w_j(\theta) - \log\bigl(1+\sum_{k\in S} w_k(\theta)\bigr)$ with respect to $w_j$ at $\theta_\star$ gives $s_{\xi,j}(o;\theta_\star) = \ind\{j\in S\}\bigl[y_j/w_j(\theta_\star) - \{1+\sum_{k\in S} w_k(\theta_\star)\}^{-1}\bigr]$, and hence $\bm u^\top\bm s_\xi(O_i;\theta_\star) = Q_i^D - \E_{\theta_\star}[Q_i^D \mid S_i]$. For any display $S\subseteq S^T\cup S^C$, write $w_a(S;\theta_\star):=\sum_{j\in S\cap A^a} w_j(\theta_\star)$ for $a\in\{T,C,S\}$, so that $0\le w_T(S;\theta_\star),w_C(S;\theta_\star)\le w_T(\theta_\star)$, $w_S(S;\theta_\star)\ge 0$, and
\begin{equation}
  \begin{split}
    \E_{\theta_\star}\bigl[\{\bm u^\top\bm s_\xi(O_i;\theta_\star)\}^2 \mid S_i=S\bigr]
    &= \frac{w_T(S;\theta_\star)+w_C(S;\theta_\star)}{1+w_T(S;\theta_\star)+w_C(S;\theta_\star)+w_S(S;\theta_\star)}\\
    &\qquad - \frac{\{w_T(S;\theta_\star)-w_C(S;\theta_\star)\}^2}{\{1+w_T(S;\theta_\star)+w_C(S;\theta_\star)+w_S(S;\theta_\star)\}^2}\\
    &\le \frac{w_T(S;\theta_\star)+w_C(S;\theta_\star)}{1+w_T(S;\theta_\star)+w_C(S;\theta_\star)+w_S(S;\theta_\star)}\\
    &\le \frac{w_T(S;\theta_\star)+w_C(S;\theta_\star)}{1+w_T(S;\theta_\star)+w_C(S;\theta_\star)}
    \le \frac{2w_T(\theta_\star)}{1+2w_T(\theta_\star)}.
  \end{split}
  \label{eq:mnl-display-information}
\end{equation}
In particular, $\E_{\theta_\star}[\{\bm u^\top\bm s_\xi(O_i;\theta_\star)\}^2 \mid S_i=S]\le w_T(S;\theta_\star)+w_C(S;\theta_\star)$, so averaging over $S_i\sim\xi$ yields $I_\xi(\theta_\star):=\E_{\theta_\star,\xi}[\{\bm u^\top\bm s_\xi(O_i;\theta_\star)\}^2] \le \sum_{j\in A^T\cup A^C} w_j(\theta_\star)\,\Pp_\xi\{j\in S_i\}$, and Lemma~\ref{lem:homogeneous-information-bound} gives $\kappa_{\xi,\Psi}^2(\theta_\star;\bm 1) \le I_\xi(\theta_\star)/G(\theta_\star)^2$.

Now fix any $(\xi,\Psi)\in\mathcal A_{\mathrm{MNL}}(\{\bm 1\})$, pick $t\in A^T$ and $c\in A^C$, and for $0<\varepsilon < \max\{|A^T|,|A^C|\}^{-1}$ define $\theta_\varepsilon\in(0,\infty)^M$ by $w_t(\theta_\varepsilon)=\varepsilon-(|A^T|-1)\varepsilon^2$, $w_c(\theta_\varepsilon)=\varepsilon-(|A^C|-1)\varepsilon^2$, and $w_j(\theta_\varepsilon)=\varepsilon^2$ for $j\in[M]\setminus\{t,c\}$. Then $w_T(\theta_\varepsilon)=w_C(\theta_\varepsilon)=\varepsilon$ and $w_S(\theta_\varepsilon)=|A^S|\varepsilon^2$, so $\ATED(\theta_\varepsilon)=0$ and hence $\theta_\varepsilon\in\Theta_0^R(\bm 1)=\mathcal Z_{\mathrm{MNL}}(\bm 1)$ by Lemma~\ref{lem:regular-null-domain}(ii), with $\sigma_{1/2,\mathrm{DiM}}^2(\theta_\varepsilon;\bm 1)/G(\theta_\varepsilon)^2 = (\varepsilon+|A^S|\varepsilon^2)(1+\varepsilon+|A^S|\varepsilon^2)^2/\varepsilon^2$ and $I_\xi(\theta_\varepsilon) \le \varepsilon(\Pp_\xi\{t\in S_i\}+\Pp_\xi\{c\in S_i\}) + (|A^T|+|A^C|)\varepsilon^2$. Letting $\varepsilon\downarrow 0$ yields
\[
  \inf_{\theta_\star\in\mathcal Z_{\mathrm{MNL}}(\bm 1)}
  \frac{\kappa_{\xi,\Psi}^2(\theta_\star;\bm 1)}{\kappa_{1/2,\mathrm{DiM}}^2(\theta_\star;\bm 1)}
  \le \limsup_{\varepsilon\downarrow 0}
      \frac{I_\xi(\theta_\varepsilon)\,\sigma_{1/2,\mathrm{DiM}}^2(\theta_\varepsilon;\bm 1)}{G(\theta_\varepsilon)^2}
  \le \Pp_\xi\{t\in S_i\} + \Pp_\xi\{c\in S_i\}
  \le 2.
\]
Hence the maximin value is $2$, attained by $(\xi,\Psi^{\mathrm{SM}})$ whenever $\Pp_\xi\{A^T\cup A^C \subseteq S_i\}=1$. Because $t\in A^T$ and $c\in A^C$ are arbitrary, attaining $2$ requires $\Pp_\xi\{t\in S_i\}=\Pp_\xi\{c\in S_i\}=1$ for every $t\in A^T$ and $c\in A^C$, i.e., $\xi$ must display every exclusive item almost surely.
\end{proof}

\phantomsection
\label{proof:demand-uniform-optimality}
\begin{proof}[Proof of Proposition~\ref{prop:demand-uniform-optimality}]
Fix $\theta_\star\in\mathcal Z_{\mathcal M}(\bm 1)$ and any pair $\bigl(\xi,\Psi(\cdot;\bm 1)\bigr)$ that is valid over $\mathcal M$ and regular at $\theta_\star$.

\emph{Case 1: IDM.}
From~\eqref{eq:idm-demand-information} in the proof of Theorem~\ref{thm:maximin-demand}, we directly have $\kappa_{\xi,\Psi}^2(\theta_\star;\bm 1) \le \kappa_{\xi_{\mathrm{SD}},\mathrm{SM}}^2(\theta_\star;\bm 1)$. Because every summand in~\eqref{eq:idm-demand-information} is strictly positive, attaining the upper bound requires equality in the second inequality of~\eqref{eq:idm-demand-information}, which forces $\Pp_\xi\{j\in S_i\} = 1$ for every $j\in A^T\cup A^C$, i.e., $\Pp_\xi\{A^T\cup A^C \subseteq S_i\} = 1$; by~\eqref{eq:idm-sd-efficacy}, any such design paired with $\Psi^{\mathrm{SM}}(\cdot;\bm 1)$ achieves the bound.

\emph{Case 2: MNL.}
From Case~2 of the proof of Theorem~\ref{thm:maximin-demand} (where $w_T(\theta_\star)=w_C(\theta_\star)>0$), $\bigl(\xi_{\mathrm{SD}},\Psi^{\mathrm{SM}}(\cdot;\bm 1)\bigr)$ is valid over MNL and regular at $\theta_\star$ with $\kappa_{\xi_{\mathrm{SD}},\mathrm{SM}}^2(\theta_\star;\bm 1) = \{1+w_S(\theta_\star)+w_T(\theta_\star)\}^4 / \bigl[2w_T(\theta_\star)\{1+2w_T(\theta_\star)\}\bigr]$. Averaging~\eqref{eq:mnl-display-information} over $S_i\sim\xi$ gives $I_\xi(\theta_\star) \le 2w_T(\theta_\star)/\{1+2w_T(\theta_\star)\}$, so Lemma~\ref{lem:homogeneous-information-bound} with $G(\theta_\star) = 2w_T(\theta_\star)/\{1+w_S(\theta_\star)+w_T(\theta_\star)\}^2$ yields
\[
  \kappa_{\xi,\Psi}^2(\theta_\star;\bm 1)
  \le \frac{I_\xi(\theta_\star)}{G(\theta_\star)^2}
  \le \frac{\{1+w_S(\theta_\star)+w_T(\theta_\star)\}^4}{2w_T(\theta_\star)\{1+2w_T(\theta_\star)\}}
  = \kappa_{\xi_{\mathrm{SD}},\mathrm{SM}}^2(\theta_\star;\bm 1).
\]
Equality in~\eqref{eq:mnl-display-information} (with $w_a(S;\theta_\star) = \sum_{j\in S\cap A^a} w_j(\theta_\star)$ for $a\in\{T,C,S\}$) holds if and only if $w_T(S;\theta_\star)=w_C(S;\theta_\star)$, $w_S(S;\theta_\star)=0$, and $w_T(S;\theta_\star)+w_C(S;\theta_\star)=2w_T(\theta_\star)$, i.e., $w_T(S;\theta_\star)=w_C(S;\theta_\star)=w_T(\theta_\star)$ and $w_S(S;\theta_\star)=0$. Since $w_j(\theta_\star)>0$ for every $j\in S^T\cup S^C$, this forces $S = A^T\cup A^C$. Any design assigning positive probability to a display other than $A^T\cup A^C$ therefore has $I_\xi(\theta_\star) < 2w_T(\theta_\star)/\{1+2w_T(\theta_\star)\}$ and strictly smaller efficacy for every valid, regular functional, establishing that only $\xi_{\mathrm{SD}}$ can attain the upper bound under MNL.
\end{proof}

\medskip
\noindent\textbf{Reward Effects (Section~\ref{subsec:homogeneous-reward}).}\par\nobreak\smallskip

\phantomsection
\label{app:idm-rewards}
\begin{proposition}[Optimal efficiency for reward effects under IDM]
\label{prop:idm-rewards}
Under IDM, the pair $(\xi_{\mathrm{SD}},\Psi^{\mathrm{SM}})$ satisfies:
\begin{enumerate}[label=(\roman*)]
  \item \textbf{Uniform optimality in efficacy.} For every $\bm r\in\mathbb R^M$ and $\theta_\star\in\mathcal Z_{\mathrm{IDM}}(\bm r)$, any design $\xi$ displaying every exclusive item $j\in A^T\cup A^C$ with $r_j\ne 0$ almost surely (in particular, $\xi_{\mathrm{SD}}$) paired with $\Psi^{\mathrm{SM}}(\cdot;\bm r)$ is valid over IDM and regular at $\theta_\star$ with
  \[
    \kappa_{\xi,\mathrm{SM}}^2(\theta_\star;\bm r)
    = \kappa_{\xi_{\mathrm{SD}},\mathrm{SM}}^2(\theta_\star;\bm r)
    = \left[\sum_{j\in A^T\cup A^C} r_j^2\,p_j(\theta_\star)\bigl\{1-p_j(\theta_\star)\bigr\}\right]^{-1}
    \in (0,\infty).
  \]
  Every pair $\bigl(\xi,\Psi(\cdot;\bm r)\bigr)$ that is valid over IDM and regular at $\theta_\star$ obeys
  \begin{equation}
    \kappa_{\xi,\Psi}^2(\theta_\star;\bm r)
    \le \kappa_{\xi_{\mathrm{SD}},\mathrm{SM}}^2(\theta_\star;\bm r),
    \label{eq:idm-reward-efficacy}
  \end{equation}
  with equality possible only if $\xi$ displays every exclusive item $j\in A^T\cup A^C$ with $r_j\ne 0$ almost surely. Moreover, $\kappa_{\xi_{\mathrm{SD}},\mathrm{SM}}^2(\theta_\star;\bm r) \ge 2\kappa_{1/2,\mathrm{DiM}}^2(\theta_\star;\bm r)$ and $\kappa_{\xi_{\mathrm{SD}},\mathrm{SM}}(\theta_\star;\bm r) > \kappa_{\mathrm{opt},\mathrm{DiM}}(\theta_\star;\bm r)$.

  \item \textbf{Maximin asymptotic relative efficiency.} Over $\mathcal R=\mathbb R^M$, $(\xi_{\mathrm{SD}},\Psi^{\mathrm{SM}})\in\mathcal A_{\mathrm{IDM}}(\mathbb R^M)$ attains
  \[
    \sup_{(\xi,\Psi)\in\mathcal A_{\mathrm{IDM}}(\mathbb R^M)}
    \inf_{\substack{\bm r\in\mathbb R^M\\ \theta_\star\in\mathcal Z_{\mathrm{IDM}}(\bm r)}}
    \frac{\kappa_{\xi,\Psi}^2(\theta_\star;\bm r)}{\kappa_{1/2,\mathrm{DiM}}^2(\theta_\star;\bm r)}
    = 2.
  \]
\end{enumerate}
\end{proposition}

\begin{proof}
For part~(i), fix $\bm r\in\mathbb R^M$ and $\theta_\star\in\mathcal Z_{\mathrm{IDM}}(\bm r)$. Because $\theta_\star\in(0,1)^M$ and $\partial_{p_j}\ATER(\theta;\bm r)$ equals $r_j$ on $A^T$, $-r_j$ on $A^C$, and $0$ elsewhere, $\nabla_\theta\ATER(\theta_\star;\bm r)\ne\bm 0$ implies that $\{j\in A^T\cup A^C : r_j\ne 0\}$ is nonempty and hence $\sum_{j\in A^T\cup A^C} r_j^2\,p_j(\theta_\star)\{1-p_j(\theta_\star)\} > 0$. Whenever a design $\xi$ displays every $j\in A^T\cup A^C$ with $r_j\ne 0$ almost surely (in particular, $\xi=\xi_{\mathrm{SD}}$), independence across items gives $\E_{\theta,\xi}[Q_i^R]=\ATER(\theta;\bm r)$ and $\Var_{\theta_\star,\xi}(Q_i^R)=\Var_{\theta_\star,\xi_{\mathrm{SD}}}(Q_i^R)=\sum_{j\in A^T\cup A^C} r_j^2\,p_j(\theta_\star)\{1-p_j(\theta_\star)\}>0$, so $\bigl(\xi,\Psi^{\mathrm{SM}}(\cdot;\bm r)\bigr)$ is valid and regular at $\theta_\star$ (by Example~\ref{example:local-interleaving}) with $\kappa_{\xi,\mathrm{SM}}^2(\theta_\star;\bm r)=\kappa_{\xi_{\mathrm{SD}},\mathrm{SM}}^2(\theta_\star;\bm r)=\{\Var_{\theta_\star,\xi_{\mathrm{SD}}}(Q_i^R)\}^{-1}$.

For any valid, regular pair $\bigl(\xi,\Psi(\cdot;\bm r)\bigr)$ at $\theta_\star$, as in Case~1 of the proof of Theorem~\ref{thm:maximin-demand}, validity forces $\Pp_\xi\{j\in S_i\}>0$ for every $j\in A^T\cup A^C$ with $r_j\ne 0$. Define $\bm u\in\mathbb R^M$ by $u_j := r_j\,p_j(\theta_\star)\{1-p_j(\theta_\star)\}/\Pp_\xi\{j\in S_i\}$ for $j\in A^T$ with $r_j\ne 0$, $u_j := -r_j\,p_j(\theta_\star)\{1-p_j(\theta_\star)\}/\Pp_\xi\{j\in S_i\}$ for $j\in A^C$ with $r_j\ne 0$, and $u_j := 0$ otherwise. Using orthogonality of the score components $\{s_{\xi,j}(O_i;\theta_\star) : j\in A^T\cup A^C,\; r_j\ne 0\}$ from Case~1 of the proof of Theorem~\ref{thm:maximin-demand},
\[
  \bm u^\top\nabla_\theta\ATER(\theta_\star;\bm r)
  = \E_{\theta_\star,\xi}\!\bigl[\{\bm u^\top\bm s_\xi(O_i;\theta_\star)\}^2\bigr]
  = \sum_{\substack{j\in A^T\cup A^C \\ r_j\ne 0}}
    \frac{r_j^2\,p_j(\theta_\star)\{1-p_j(\theta_\star)\}}{\Pp_\xi\{j\in S_i\}} > 0.
\]
Applying Lemma~\ref{lem:homogeneous-information-bound} yields
\begin{equation}
  \kappa_{\xi,\Psi}^2(\theta_\star;\bm r)
  \le \left[\sum_{\substack{j\in A^T\cup A^C \\ r_j\ne 0}}
      \frac{r_j^2\,p_j(\theta_\star)\{1-p_j(\theta_\star)\}}{\Pp_\xi\{j\in S_i\}}\right]^{-1}
  \le \bigl\{\Var_{\theta_\star,\xi_{\mathrm{SD}}}(Q_i^R)\bigr\}^{-1}
  = \kappa_{\xi_{\mathrm{SD}},\mathrm{SM}}^2(\theta_\star;\bm r),
  \label{eq:idm-reward-information}
\end{equation}
which directly gives~\eqref{eq:idm-reward-efficacy}, with equality requiring $\Pp_\xi\{j\in S_i\}=1$ for every $j\in A^T\cup A^C$ with $r_j\ne 0$. Finally, since
\[
  v_T(\theta_\star;\bm r) + v_C(\theta_\star;\bm r)
  = \Var_{\theta_\star,\xi_{\mathrm{SD}}}(Q_i^R)
    + 2\sum_{j\in A^S} r_j^2\,p_j(\theta_\star)\bigl\{1-p_j(\theta_\star)\bigr\}
  \ge \Var_{\theta_\star,\xi_{\mathrm{SD}}}(Q_i^R)
\]
and $v_T(\theta_\star;\bm r), v_C(\theta_\star;\bm r) > 0$, we have $\sigma_{1/2,\mathrm{DiM}}^2(\theta_\star;\bm r) = 2\{v_T(\theta_\star;\bm r)+v_C(\theta_\star;\bm r)\} \ge 2\Var_{\theta_\star,\xi_{\mathrm{SD}}}(Q_i^R)$ and $\sigma_{\mathrm{opt},\mathrm{DiM}}^2(\theta_\star;\bm r) = \bigl(\sqrt{v_T(\theta_\star;\bm r)}+\sqrt{v_C(\theta_\star;\bm r)}\bigr)^2 > v_T(\theta_\star;\bm r)+v_C(\theta_\star;\bm r) \ge \Var_{\theta_\star,\xi_{\mathrm{SD}}}(Q_i^R)$, proving both comparisons.

For part~(ii), part~(i) implies $(\xi_{\mathrm{SD}},\Psi^{\mathrm{SM}})\in\mathcal A_{\mathrm{IDM}}(\mathbb R^M)$ and establishes the lower bound $2$; conversely, restricting $\mathcal R=\mathbb R^M$ to $\{\bm 1\}\subseteq\mathbb R^M$ gives the matching upper bound $2$ by Theorem~\ref{thm:maximin-demand}.
\end{proof}

\phantomsection
\label{proof:mnl-reward-identification}
\begin{proof}[Proof of Proposition~\ref{prop:mnl-reward-identification}]
\emph{Sufficiency.}
Suppose $\Pp_\xi\{j\in S_i\} > 0$ for every $j\in S^T\cup S^C$. Then for each $j\in S^T\cup S^C$, there exists an assortment $S_j\subseteq S^T\cup S^C$ with $j\in S_j$ and $\xi(S_j)>0$. For any distribution $P$ on $\mathcal O$ and each $j\in S^T\cup S^C$, define
\[
  \widehat w_j(P)
  := \frac{P\{S_i=S_j,\; Y_{ij}(S_i)=1\}}{P\{S_i=S_j,\; Y_{i0}(S_i)=1\}}
\]
whenever the denominator is positive (and $0$ otherwise). Under MNL with any $\theta\in\Theta_{\mathrm{MNL}}$, we have
\[
  \Pp_{\theta,\xi}\{S_i=S_j,\; Y_{i0}(S_i)=1\}
  = \frac{\xi(S_j)}{1+\sum_{k\in S_j} w_k(\theta)} > 0,
  \quad
  \Pp_{\theta,\xi}\{S_i=S_j,\; Y_{ij}(S_i)=1\}
  = \frac{\xi(S_j)\,w_j(\theta)}{1+\sum_{k\in S_j} w_k(\theta)},
\]
so $\widehat w_j(P_{\theta,\xi}) = w_j(\theta)$ for every $j\in S^T\cup S^C$. Consequently, for any fixed $\bm r\in\mathbb R^M$, the functional
\[
  \Psi(P;\bm r)
  := \frac{\sum_{j\in S^T} r_j\,\widehat w_j(P)}{1+\sum_{j\in S^T} \widehat w_j(P)}
   - \frac{\sum_{j\in S^C} r_j\,\widehat w_j(P)}{1+\sum_{j\in S^C} \widehat w_j(P)}
\]
satisfies $\Psi(P_{\theta,\xi};\bm r) = \ATER(\theta;\bm r)$ for every $\theta\in\Theta_{\mathrm{MNL}}$, so $\bigl(\xi,\Psi(\cdot;\bm r)\bigr)$ is valid over MNL for every $\bm r\in\mathbb R^M$.

\emph{Necessity.}
Suppose instead that $\Pp_\xi\{j\in S_i\} = 0$ for some $j\in S^T\cup S^C$. Because item $j$ is never displayed under $\xi$, the observed-data distribution $P_{\theta,\xi}$ does not depend on $w_j(\theta)$: any two parameters $\theta_1,\theta_2\in\Theta_{\mathrm{MNL}}$ that differ only in their $j$th coordinate satisfy $P_{\theta_1,\xi}=P_{\theta_2,\xi}$. We construct $\bm r\in\mathbb R^M$ and such $\theta_1,\theta_2\in\Theta_{\mathrm{MNL}}$ with $\ATER(\theta_1;\bm r)>0>\ATER(\theta_2;\bm r)$, which precludes any valid functional for $\xi$ at $\bm r$.

\begin{itemize}[leftmargin=*,itemsep=3pt]
  \item \emph{Case 1: $j\in A^T\cup A^C$.} Take $\bm r=\bm 1\in\mathbb R^M$ and set $w_k=1$ for all $k\in[M]\setminus\{j\}$. Because $|S^T|=|S^C|$ and $S^T\ne S^C$, we have $|A^T|=|A^C|\ge 1$, so $w_T(\theta)-w_C(\theta) = w_j(\theta)-1$ if $j\in A^T$ and $1-w_j(\theta)$ if $j\in A^C$. Since $\operatorname{sgn}\{\ATED(\theta)\} = \operatorname{sgn}\{w_T(\theta)-w_C(\theta)\}$ under MNL, choosing $w_j=2$ and $w_j=1/2$ yields opposite signs for $\ATER(\theta;\bm 1)$.

  \item \emph{Case 2: $j\in A^S$.} Pick $t\in A^T$ and $c\in A^C$ (both nonempty since $S^T\ne S^C$ and $|S^T|=|S^C|$). Then $t,c,j$ are pairwise distinct and $|S^T|=|S^C|\ge 2$, so $m := |S^T|-1 \ge 1$. Define $\bm r\in\mathbb R^M$ by $r_t=1$, $r_c=3/5$, and $r_k=0$ for all $k\in[M]\setminus\{t,c\}$. Consider parameters with $w_t=m$, $w_c=2m$, and $w_k=1$ for all $k\in[M]\setminus\{t,c,j\}$, leaving $w_j>0$ free. Then $1+\sum_{k\in S^T} w_k = 1+(|S^T|-2)+m+w_j = 2m+w_j$ and $1+\sum_{k\in S^C} w_k = 1+(|S^C|-2)+2m+w_j = 3m+w_j$, whence
  \[
    \ATER(\theta;\bm r)
    = \frac{m}{2m+w_j} - \frac{\frac65 m}{3m+w_j}
    = \frac{m(3m-w_j)}{5(2m+w_j)(3m+w_j)}.
  \]
  Setting $w_j=m$ gives $\ATER(\theta_1;\bm r)=1/30>0$, whereas setting $w_j=5m$ gives $\ATER(\theta_2;\bm r)=-1/140<0$.
\end{itemize}
This establishes necessity.

Finally, whenever $A^S\ne\varnothing$, any $j\in A^S$ satisfies $\Pp_{\xi_{\mathrm{SD}}}\{j\in S_i\}=0$, so no functional is valid for $\xi_{\mathrm{SD}}$ across $\mathcal R=\mathbb R^M$. Moreover, for a deterministic design $\xi=\delta_{S^I}$ with $S^I\subseteq S^T\cup S^C$, we have $\Pp_{\delta_{S^I}}\{j\in S_i\}=\ind\{j\in S^I\}>0$ for all $j\in S^T\cup S^C$ if and only if $S^I=S^T\cup S^C$, i.e., $\xi=\xi_{\mathrm{U}}$.
\end{proof}

\phantomsection
\label{proof:fdim-functional-optimality}
\begin{proof}[Proof of Proposition~\ref{prop:fdim-functional-optimality}]
Fix any $\bm r\in\mathbb R^M$. For any $\theta\in\Theta_{\mathrm{MNL}}=(0,\infty)^M$ and $a\in\{T,C\}$, write $f_a(\theta) := \E_{\theta,\xi_{\mathrm{U}}}[F_i^a]$.

\emph{Validity and filtering identities.}
Under the union design $\xi_{\mathrm{U}} = \delta_{S^T\cup S^C}$, direct summation of MNL choice probabilities gives
\[
  f_T(\theta) = \frac{1 + w_T(\theta) + w_S(\theta)}{1 + w_T(\theta) + w_C(\theta) + w_S(\theta)} > 0,
  \qquad
  f_C(\theta) = \frac{1 + w_C(\theta) + w_S(\theta)}{1 + w_T(\theta) + w_C(\theta) + w_S(\theta)} > 0.
\]
On the event $\{F_i^T = 1\}$, user $i$ selects an alternative in $S^T\cup\{0\}$; for every $j\in S^T\cup\{0\}$,
\[
  \Pp_{\theta,\xi_{\mathrm{U}}}\bigl\{Y_{ij}(S_i)=1 \mid F_i^T=1\bigr\}
  = \frac{P_\theta(j\mid S^T\cup S^C)}{f_T(\theta)}
  = \frac{w_j(\theta)}{1 + w_T(\theta) + w_S(\theta)}
  = P_\theta(j\mid S^T)
\]
(with $w_0(\theta):=1$), and symmetrically for $F_i^C=1$ and $S^C$. Thus the conditional distribution of $R_i^a$ given $F_i^a=1$ under $P_{\theta,\xi_{\mathrm{U}}}$ coincides with the distribution of $\sum_{j\in S^a} r_j Y_{ij}(S^a)$ under $\Pp_\theta$. Consequently, for $a\in\{T,C\}$,
\begin{equation}
  \E_{\theta,\xi_{\mathrm{U}}}\bigl[F_i^a R_i^a\bigr] = f_a(\theta)\,R_\theta(S^a;\bm r),
  \qquad
  \E_{\theta,\xi_{\mathrm{U}}}\!\bigl[F_i^a\{R_i^a - R_\theta(S^a;\bm r)\}^2\bigr] = f_a(\theta)\,v_a(\theta;\bm r).
  \label{eq:app-fdim-filtering-moments}
\end{equation}
Substituting the first identity into~\eqref{eq:fdim-functional} yields $\Psi^{\mathrm{FDiM}}(P_{\theta,\xi_{\mathrm{U}}};\bm r) = R_\theta(S^T;\bm r) - R_\theta(S^C;\bm r) = \ATER(\theta;\bm r)$ for all $\theta\in\Theta_{\mathrm{MNL}}$. Hence $\bigl(\xi_{\mathrm{U}},\Psi^{\mathrm{FDiM}}(\cdot;\bm r)\bigr)$ is valid over MNL with local sensitivity $\lambda_{\xi_{\mathrm{U}},\mathrm{FDiM}} = 1$.

\emph{Regularity and asymptotic variance of $\Psi^{\mathrm{FDiM}}$.}
Fix any $\theta_\star\in\Theta_{\mathrm{MNL}}$, and for $a\in\{T,C\}$ define the centered influence component
\[
  \psi_i^a := \frac{F_i^a}{f_a(\theta_\star)}\bigl\{R_i^a - R_{\theta_\star}(S^a;\bm r)\bigr\}.
\]
Condition~(i) of Definition~\ref{def:regularity} holds automatically. For Condition~(ii), for each $o=\bigl(S,(y_j)_{j\in[M]}\bigr)\in\mathcal O$ define $F^T(o):=\ind\{\sum_{j\in A^C} y_j=0\}$, $F^C(o):=\ind\{\sum_{j\in A^T} y_j=0\}$, and $R^a(o):=\sum_{j\in S\cap S^a} r_j y_j$ for $a\in\{T,C\}$ (so $F^a(O_i)=F_i^a$ and $R^a(O_i)=R_i^a$). Since $f_T(\theta_\star)>0$ and $f_C(\theta_\star)>0$, $\Psi^{\mathrm{FDiM}}(\cdot;\bm r)$ admits the continuously differentiable extension
\[
  \Psi^{\mathrm{FDiM}}(P;\bm r)
  = \frac{\sum_{o\in\mathcal O} F^T(o)R^T(o)P(o)}{\sum_{o\in\mathcal O} F^T(o)P(o)}
    - \frac{\sum_{o\in\mathcal O} F^C(o)R^C(o)P(o)}{\sum_{o\in\mathcal O} F^C(o)P(o)}
\]
on the open neighborhood $U := \{P\in\mathbb R^{|\mathcal O|} : \sum_{o\in\mathcal O} F^T(o)P(o)>0,\; \sum_{o\in\mathcal O} F^C(o)P(o)>0\}$ of $P_{\theta_\star,\xi_{\mathrm{U}}}$. Differentiating with respect to $P(o)$ at $P_{\theta_\star,\xi_{\mathrm{U}}}$ and using~\eqref{eq:app-fdim-filtering-moments} yields
\[
  g_{\xi_{\mathrm{U}},\mathrm{FDiM}}(o;P_{\theta_\star,\xi_{\mathrm{U}}},\bm r)
  = \frac{F^T(o)}{f_T(\theta_\star)}\bigl\{R^T(o) - R_{\theta_\star}(S^T;\bm r)\bigr\}
    - \frac{F^C(o)}{f_C(\theta_\star)}\bigl\{R^C(o) - R_{\theta_\star}(S^C;\bm r)\bigr\},
\]
so that $g_{\xi_{\mathrm{U}},\mathrm{FDiM}}(O_i;P_{\theta_\star,\xi_{\mathrm{U}}},\bm r) = \psi_i^T - \psi_i^C$. At $\theta_\star$,~\eqref{eq:app-fdim-filtering-moments} gives $\E_{\theta_\star,\xi_{\mathrm{U}}}[\psi_i^a] = 0$ and $\Var_{\theta_\star,\xi_{\mathrm{U}}}(\psi_i^a) = v_a(\theta_\star;\bm r)/f_a(\theta_\star)$ for $a\in\{T,C\}$. Hence~\eqref{eq:influence-function} yields $\phi_{\xi_{\mathrm{U}},\mathrm{FDiM}}(O_i;\theta_\star,\bm r) = \psi_i^T - \psi_i^C$ and
\begin{equation}
  \sigma_{\xi_{\mathrm{U}},\mathrm{FDiM}}^2(\theta_\star;\bm r)
  := \Var_{\theta_\star,\xi_{\mathrm{U}}}(\psi_i^T - \psi_i^C)
  = \frac{v_T(\theta_\star;\bm r)}{f_T(\theta_\star)}
  + \frac{v_C(\theta_\star;\bm r)}{f_C(\theta_\star)}
  - 2\Cov_{\theta_\star,\xi_{\mathrm{U}}}(\psi_i^T,\psi_i^C).
  \label{eq:fdim-asymptotic-variance}
\end{equation}
Whenever $\sigma_{\xi_{\mathrm{U}},\mathrm{FDiM}}^2(\theta_\star;\bm r) > 0$, finiteness of $\mathcal O$ ensures $\sigma_{\xi_{\mathrm{U}},\mathrm{FDiM}}^2(\theta_\star;\bm r)\in(0,\infty)$, so Condition~(ii) of Definition~\ref{def:regularity} holds with influence function $\psi_i^T - \psi_i^C$ and asymptotic variance~\eqref{eq:fdim-asymptotic-variance}. Note also that on $\{\widehat P_{N,\xi_{\mathrm{U}}}\in U\}$, writing $\widehat f_a := N^{-1}\sum_{i=1}^N F_{Ni}^a$, $\widehat R_{a,\mathrm{U}} := (\sum_{i=1}^N F_{Ni}^a R_{Ni}^a)/(\sum_{i=1}^N F_{Ni}^a)$, and $\widehat\psi_{Ni}^a := (F_{Ni}^a/\widehat f_a)\{R_{Ni}^a - \widehat R_{a,\mathrm{U}}\}$ for $a\in\{T,C\}$, the empirical gradient $g_{\xi_{\mathrm{U}},\mathrm{FDiM}}(O_{Ni};\widehat P_{N,\xi_{\mathrm{U}}},\bm r) = \widehat\psi_{Ni}^T - \widehat\psi_{Ni}^C$ has empirical mean zero, so the plug-in variance estimator~\eqref{eq:plugin-variance-estimator} simplifies to $N^{-1}\sum_{i=1}^N(\widehat\psi_{Ni}^T-\widehat\psi_{Ni}^C)^2$ and is consistent along any $\theta_N\to\theta_\star$ by Proposition~\ref{prop:asymptotic-normality}(ii).

We next show that $\sigma_{\xi_{\mathrm{U}},\mathrm{FDiM}}^2(\theta_\star;\bm r) > 0$ holds automatically at every $\theta_\star\in\mathcal Z_{\mathrm{MNL}}(\bm r)$. Because $\Psi^{\mathrm{FDiM}}(P_{\theta,\xi_{\mathrm{U}}};\bm r) = \ATER(\theta;\bm r)$ for all $\theta\in(0,\infty)^M$ and $P_{\theta,\xi_{\mathrm{U}}}$ is smooth on $(0,\infty)^M$ with support $\{o\in\mathcal O : P_{\theta,\xi_{\mathrm{U}}}(o)>0\}$ independent of $\theta$, the chain rule yields
\[
  \nabla_\theta\ATER(\theta_\star;\bm r)
  = \sum_{o\in\mathcal O}
    g_{\xi_{\mathrm{U}},\mathrm{FDiM}}(o;P_{\theta_\star,\xi_{\mathrm{U}}},\bm r)\,
    \nabla_\theta P_{\theta,\xi_{\mathrm{U}}}(o)\Big|_{\theta=\theta_\star},
\]
where $\nabla_\theta P_{\theta,\xi_{\mathrm{U}}}(o)\big|_{\theta=\theta_\star} = \bm 0$ whenever $P_{\theta_\star,\xi_{\mathrm{U}}}(o)=0$. If $\sigma_{\xi_{\mathrm{U}},\mathrm{FDiM}}^2(\theta_\star;\bm r) = 0$, then since $\E_{\theta_\star,\xi_{\mathrm{U}}}[\psi_i^T-\psi_i^C]=0$, we would have $g_{\xi_{\mathrm{U}},\mathrm{FDiM}}(o;P_{\theta_\star,\xi_{\mathrm{U}}},\bm r)=0$ for every $o\in\mathcal O$ with $P_{\theta_\star,\xi_{\mathrm{U}}}(o)>0$, forcing $\nabla_\theta\ATER(\theta_\star;\bm r)=\bm 0$ and contradicting $\theta_\star\in\mathcal Z_{\mathrm{MNL}}(\bm r)$. Thus $\bigl(\xi_{\mathrm{U}},\Psi^{\mathrm{FDiM}}(\cdot;\bm r)\bigr)$ is valid over MNL and regular at every $\theta_\star\in\mathcal Z_{\mathrm{MNL}}(\bm r)$.

\emph{Efficacy equivalence and positive multiplicative representation.}
Under $\xi_{\mathrm{U}} = \delta_{S^T\cup S^C}$ and MNL, for every $\theta\in\Theta_{\mathrm{MNL}}$ the support of $P_{\theta,\xi_{\mathrm{U}}}$ is the $(|S^T\cup S^C|+1)$-point set $\mathcal O_+ := \{o_0\}\cup\{o_j : j\in S^T\cup S^C\}$, where $o_0 := (S^T\cup S^C,\bm 0)$ has probability $P_{\theta,\xi_{\mathrm{U}}}(o_0) = \{1+\sum_{k\in S^T\cup S^C} w_k(\theta)\}^{-1} > 0$ and $o_j := (S^T\cup S^C,\bm e_j)$ ($j\in S^T\cup S^C$, with $\bm e_j\in\{0,1\}^M$ the $j$th standard basis vector) has probability $P_{\theta,\xi_{\mathrm{U}}}(o_j) = w_j(\theta)\,P_{\theta,\xi_{\mathrm{U}}}(o_0) > 0$. In particular, the item weights in $S^T\cup S^C$ are continuously recovered from $P_{\theta,\xi_{\mathrm{U}}}$ via $w_j(\theta) = P_{\theta,\xi_{\mathrm{U}}}(o_j)/P_{\theta,\xi_{\mathrm{U}}}(o_0)$ ($j\in S^T\cup S^C$).

Fix $\theta_\star\in\mathcal Z_{\mathrm{MNL}}(\bm r)$, and suppose $\bigl(\xi_{\mathrm{U}},\Psi(\cdot;\bm r)\bigr)$ is valid over MNL and regular at $\theta_\star$. Applying~\eqref{eq:homogeneous-score-representation} from the proof of Lemma~\ref{lem:homogeneous-information-bound} to both $\bigl(\xi_{\mathrm{U}},\Psi(\cdot;\bm r)\bigr)$ and $\bigl(\xi_{\mathrm{U}},\Psi^{\mathrm{FDiM}}(\cdot;\bm r)\bigr)$ (which has $\lambda_{\xi_{\mathrm{U}},\mathrm{FDiM}}(\theta_\star;\bm r)=1$) yields
\begin{align*}
  \E_{\theta_\star,\xi_{\mathrm{U}}}\!\bigl[\phi_{\xi_{\mathrm{U}},\Psi}(O;\theta_\star,\bm r)\,\bm s_{\xi_{\mathrm{U}}}(O;\theta_\star)\bigr]
  &= \lambda_{\xi_{\mathrm{U}},\Psi}(\theta_\star;\bm r)\,\nabla_\theta\ATER(\theta_\star;\bm r),\\
  \E_{\theta_\star,\xi_{\mathrm{U}}}\!\bigl[\phi_{\xi_{\mathrm{U}},\mathrm{FDiM}}(O;\theta_\star,\bm r)\,\bm s_{\xi_{\mathrm{U}}}(O;\theta_\star)\bigr]
  &= \nabla_\theta\ATER(\theta_\star;\bm r).
\end{align*}
Define $\Delta(o) := \phi_{\xi_{\mathrm{U}},\Psi}(o;\theta_\star,\bm r) - \lambda_{\xi_{\mathrm{U}},\Psi}(\theta_\star;\bm r)\,\phi_{\xi_{\mathrm{U}},\mathrm{FDiM}}(o;\theta_\star,\bm r)$ for $o\in\mathcal O_+$, so that $\E_{\theta_\star,\xi_{\mathrm{U}}}[\Delta(O)] = 0$ and $\E_{\theta_\star,\xi_{\mathrm{U}}}[\Delta(O)\,\bm s_{\xi_{\mathrm{U}}}(O;\theta_\star)] = \bm 0$. Differentiating $\log P_{\theta,\xi_{\mathrm{U}}}(o)$ with respect to $w_j$ at $\theta_\star$ gives, for each $j\in S^T\cup S^C$,
\[
  s_{\xi_{\mathrm{U}},j}(o;\theta_\star)
  = \frac{\ind\{o=o_j\}}{w_j(\theta_\star)} - P_{\theta_\star,\xi_{\mathrm{U}}}(o_0),
  \qquad o\in\mathcal O_+.
\]
Using $\E_{\theta_\star,\xi_{\mathrm{U}}}[\Delta(O)] = 0$ and $P_{\theta_\star,\xi_{\mathrm{U}}}(o_j) = w_j(\theta_\star)\,P_{\theta_\star,\xi_{\mathrm{U}}}(o_0)$, we obtain for every $j\in S^T\cup S^C$,
\[
  0
  = \E_{\theta_\star,\xi_{\mathrm{U}}}\bigl[\Delta(O)\,s_{\xi_{\mathrm{U}},j}(O;\theta_\star)\bigr]
  = \frac{P_{\theta_\star,\xi_{\mathrm{U}}}(o_j)\,\Delta(o_j)}{w_j(\theta_\star)}
  = P_{\theta_\star,\xi_{\mathrm{U}}}(o_0)\,\Delta(o_j),
\]
forcing $\Delta(o_j) = 0$ for all $j\in S^T\cup S^C$, and then $0 = \E_{\theta_\star,\xi_{\mathrm{U}}}[\Delta(O)] = P_{\theta_\star,\xi_{\mathrm{U}}}(o_0)\,\Delta(o_0)$ forces $\Delta(o_0) = 0$. Hence
\[
  \phi_{\xi_{\mathrm{U}},\Psi}(O;\theta_\star,\bm r)
  = \lambda_{\xi_{\mathrm{U}},\Psi}(\theta_\star;\bm r)\,\phi_{\xi_{\mathrm{U}},\mathrm{FDiM}}(O;\theta_\star,\bm r)
  \qquad P_{\theta_\star,\xi_{\mathrm{U}}}\text{-a.s.},
\]
and therefore $\sigma_{\xi_{\mathrm{U}},\Psi}^2(\theta_\star;\bm r) = \lambda_{\xi_{\mathrm{U}},\Psi}(\theta_\star;\bm r)^2\,\sigma_{\xi_{\mathrm{U}},\mathrm{FDiM}}^2(\theta_\star;\bm r)$. Regularity of $\bigl(\xi_{\mathrm{U}},\Psi(\cdot;\bm r)\bigr)$ at $\theta_\star$ requires $\sigma_{\xi_{\mathrm{U}},\Psi}^2(\theta_\star;\bm r) > 0$, which forces $\lambda_{\xi_{\mathrm{U}},\Psi}(\theta_\star;\bm r) > 0$. Dividing $\lambda_{\xi_{\mathrm{U}},\Psi}(\theta_\star;\bm r)^2$ by $\sigma_{\xi_{\mathrm{U}},\Psi}^2(\theta_\star;\bm r)$ and taking nonnegative square roots yields
\[
  \kappa_{\xi_{\mathrm{U}},\Psi}(\theta_\star;\bm r)
  = \frac{1}{\sigma_{\xi_{\mathrm{U}},\mathrm{FDiM}}(\theta_\star;\bm r)}
  = \kappa_{\xi_{\mathrm{U}},\mathrm{FDiM}}(\theta_\star;\bm r).
\]

Finally, to establish the positive multiplicative representation stated after Proposition~\ref{prop:fdim-functional-optimality} (with $c$ continuous at $P_{\theta_\star,\xi_{\mathrm{U}}}$), define $c(P):=\Psi(P;\bm r)/\Psi^{\mathrm{FDiM}}(P;\bm r)$ when $\Psi^{\mathrm{FDiM}}(P;\bm r)\ne 0$ and $c(P):=\lambda_{\xi_{\mathrm{U}},\Psi}(\theta_\star;\bm r)$ when $\Psi^{\mathrm{FDiM}}(P;\bm r)=0$, for every $P\in\{P_{\theta,\xi_{\mathrm{U}}}:\theta\in\Theta_{\mathrm{MNL}}\}$. Validity of $\bigl(\xi_{\mathrm{U}},\Psi(\cdot;\bm r)\bigr)$, $\Psi^{\mathrm{FDiM}}(P_{\theta,\xi_{\mathrm{U}}};\bm r)=\ATER(\theta;\bm r)$, and $\lambda_{\xi_{\mathrm{U}},\Psi}(\theta_\star;\bm r)>0$ ensure $c(P)>0$ and $\Psi(P;\bm r)=c(P)\,\Psi^{\mathrm{FDiM}}(P;\bm r)$ on $\{P_{\theta,\xi_{\mathrm{U}}}:\theta\in\Theta_{\mathrm{MNL}}\}$. Moreover, for any sequence $\{P_n\}\subseteq\{P_{\theta,\xi_{\mathrm{U}}}:\theta\in\Theta_{\mathrm{MNL}}\}$ with $P_n\to P_{\theta_\star,\xi_{\mathrm{U}}}$, defining $\theta_n\in\Theta_{\mathrm{MNL}}$ by $w_j(\theta_n):=P_n(o_j)/P_n(o_0)$ for $j\in S^T\cup S^C$ and $w_j(\theta_n):=w_j(\theta_\star)$ for $j\notin S^T\cup S^C$ yields $P_{\theta_n,\xi_{\mathrm{U}}}=P_n$ and $\theta_n\to\theta_\star$. Along indices where $\ATER(\theta_n;\bm r)=0$ we have $c(P_n)=\lambda_{\xi_{\mathrm{U}},\Psi}(\theta_\star;\bm r)=c(P_{\theta_\star,\xi_{\mathrm{U}}})$, whereas along indices with $\ATER(\theta_n;\bm r)\ne 0$, Step~2 of the proof of Lemma~\ref{lem:homogeneous-local-sensitivity} (which uses only $\theta_n\to\theta_\star$ and $\ATER(\theta_n;\bm r)\ne 0$) gives $c(P_n)=\Psi(P_{\theta_n,\xi_{\mathrm{U}}};\bm r)/\ATER(\theta_n;\bm r)\to\lambda_{\xi_{\mathrm{U}},\Psi}(\theta_\star;\bm r)=c(P_{\theta_\star,\xi_{\mathrm{U}}})$, proving continuity of $c$ at $P_{\theta_\star,\xi_{\mathrm{U}}}$.
\end{proof}

\begin{proposition}[Dominance of the union design in efficacy]
\label{prop:u-dominance}
Let $\mathcal M = \mathrm{MNL}$ and $\mathcal R = \mathbb R^M$, and let $f_a(\theta):=\E_{\theta,\xi_{\mathrm{U}}}[F_i^a]$ ($a\in\{T,C\}$) denote the effective sample fractions under $\xi_{\mathrm{U}}$. For every $\bm r\in\mathcal R$, every $\theta_\star\in\mathcal Z_{\mathcal M}(\bm r)$, and every $q\in(0,1)$ satisfying $f_T(\theta_\star)\ge q$ and $f_C(\theta_\star)\ge 1-q$,
\[
  \kappa_{q,\mathrm{DiM}}^2(\theta_\star;\bm r)
  < \kappa_{\xi_{\mathrm{U}},\mathrm{FDiM}}^2(\theta_\star;\bm r).
\]
\end{proposition}

\phantomsection
\label{proof:u-dominance}
\begin{proof}
Fix any $\bm r\in\mathbb R^M$ and $\theta_\star\in\mathcal Z_{\mathrm{MNL}}(\bm r)$, and recall the centered influence components $\psi_i^a := (F_i^a/f_a(\theta_\star))\{R_i^a - R_{\theta_\star}(S^a;\bm r)\}$ ($a\in\{T,C\}$) from the proof of Proposition~\ref{prop:fdim-functional-optimality}.

\emph{Paired covariance and efficacy comparison.}
Because $\E_{\theta_\star,\xi_{\mathrm{U}}}[\psi_i^a] = 0$, we have $\Cov_{\theta_\star,\xi_{\mathrm{U}}}(\psi_i^T,\psi_i^C) = \E_{\theta_\star,\xi_{\mathrm{U}}}[\psi_i^T\psi_i^C]$. The product $F_i^T F_i^C$ is nonzero if and only if user $i$ selects either a shared item $j\in A^S$ (giving $R_i^T = R_i^C = r_j$) or the outside option $0$ (giving $R_i^T = R_i^C = 0$). Summing over these outcomes gives
\[
  \Cov_{\theta_\star,\xi_{\mathrm{U}}}(\psi_i^T,\psi_i^C)
  = \frac{R_{\theta_\star}(S^T;\bm r)\,R_{\theta_\star}(S^C;\bm r)
    + \sum_{j\in A^S} w_j(\theta_\star)\{r_j - R_{\theta_\star}(S^T;\bm r)\}\{r_j - R_{\theta_\star}(S^C;\bm r)\}}
    {f_T(\theta_\star)\,f_C(\theta_\star)\{1 + w_T(\theta_\star) + w_C(\theta_\star) + w_S(\theta_\star)\}}.
\]
At any reward null $\theta_\star\in\Theta_0^R(\bm r)$ (in particular, any $\theta_\star\in\mathcal Z_{\mathrm{MNL}}(\bm r)$), $R_{\theta_\star}(S^T;\bm r)=R_{\theta_\star}(S^C;\bm r)$, so the numerator is a sum of nonnegative squares and hence $\Cov_{\theta_\star,\xi_{\mathrm{U}}}(\psi_i^T,\psi_i^C)\ge 0$.

Now fix any $q\in(0,1)$ satisfying $f_T(\theta_\star)\ge q$ and $f_C(\theta_\star)\ge 1-q$. Under MNL,
\[
  f_T(\theta_\star) + f_C(\theta_\star)
  = 1 + \frac{1 + w_S(\theta_\star)}{1 + w_T(\theta_\star) + w_C(\theta_\star) + w_S(\theta_\star)} > 1,
\]
so at least one of $f_T(\theta_\star) \ge q$ and $f_C(\theta_\star) \ge 1 - q$ must be strict. Because $v_T(\theta_\star;\bm r), v_C(\theta_\star;\bm r) > 0$ (by~\eqref{eq:maximin-domain}) and $\Cov_{\theta_\star,\xi_{\mathrm{U}}}(\psi_i^T,\psi_i^C)\ge 0$, it follows from~\eqref{eq:fdim-asymptotic-variance} that
\[
  \sigma_{\xi_{\mathrm{U}},\mathrm{FDiM}}^2(\theta_\star;\bm r)
  \le \frac{v_T(\theta_\star;\bm r)}{f_T(\theta_\star)} + \frac{v_C(\theta_\star;\bm r)}{f_C(\theta_\star)}
  < \frac{v_T(\theta_\star;\bm r)}{q}
    + \frac{v_C(\theta_\star;\bm r)}{1 - q}
  = \sigma_{q,\mathrm{DiM}}^2(\theta_\star;\bm r).
\]
Since both pairs have unit local sensitivity, taking reciprocals proves $\kappa_{q,\mathrm{DiM}}^2(\theta_\star;\bm r) < \kappa_{\xi_{\mathrm{U}},\mathrm{FDiM}}^2(\theta_\star;\bm r)$. In particular, whenever $f_T(\theta_\star), f_C(\theta_\star)\ge 1/2$ (respectively, $f_T(\theta_\star)\ge q_{\mathrm{DiM}}^{\mathrm{opt}}$ and $f_C(\theta_\star)\ge 1 - q_{\mathrm{DiM}}^{\mathrm{opt}}$), $\xi_{\mathrm{U}}$ paired with $\Psi^{\mathrm{FDiM}}$ strictly dominates the balanced (respectively, optimally allocated) user-side A/B test.
\end{proof}

\subsection{Extension to the Heterogeneous User Setting}
\label{app:heterogeneous-proofs}

This subsection provides the proofs for Section~\ref{sec:heterogeneous} together with several supplementary results deferred from the main text: the asymptotic derivation and optimal allocation of covariate-adjusted user-side A/B tests, quantitative efficiency guarantees for contextual symmetric-difference designs over covariate-adjusted user-side A/B tests (Corollary~\ref{cor:context-sd-bounds}), strict efficacy dominance of optimal union context weighting under contextual MNL (Corollary~\ref{cor:context-u-efficiency}), and a remark verifying within-context variance consistency for the feasible tests $T_{N,\mathrm{SD}}$ and $T_{N,\mathrm{U}}$. Under contextual MNL, we write $w_a(\theta|x) := \sum_{j\in A^a(x)} w_j(\theta|x)$ for $a\in\{T,C,S\}$ and $x\in\mathcal X$.

\medskip
\noindent\textbf{Setup (Section~\ref{subsec:context-designs-functionals}).}\par\nobreak\smallskip

\phantomsection
\label{proof:adjusted-ab}
\begin{proof}[Derivation of covariate-adjusted user-side A/B tests]
Condition~(i) of Definition~\ref{def:regularity} holds automatically on $\mathcal O\times\mathcal X$. For Condition~(ii), recall $R(o) := \sum_{j\in S} r_j y_j$ for $o=\bigl(S,(y_j)_{j\in[M]}\bigr)\in\mathcal O$ (so $R(O_i)=R_i$). Because $P_X(x)>0$ for all $x\in\mathcal X$ and $q\in(0,1)$, on the open neighborhood
\[
  U := \Bigl\{P^X\in\mathbb R^{|\mathcal O\times\mathcal X|} :
  \sum_{o\in\mathcal O} \ind\{S=S^a(x)\} P^X(o,x) > 0
  \text{ for all } a\in\{T,C\} \text{ and } x\in\mathcal X\Bigr\}
\]
of $P_{\theta_\star,\xi_q^{\mathrm{AB}}}^X$, the functional
\begin{align*}
  \widetilde\Psi^{\mathrm{DiM}}(P^X;\bm r)
  &= \sum_{x\in\mathcal X} \left\{\sum_{o'\in\mathcal O} P^X(o',x)\right\}
     \frac{\sum_{o\in\mathcal O} \ind\{S=S^T(x)\} R(o) P^X(o,x)}{\sum_{o\in\mathcal O} \ind\{S=S^T(x)\} P^X(o,x)}\\
  &\qquad - \sum_{x\in\mathcal X} \left\{\sum_{o'\in\mathcal O} P^X(o',x)\right\}
     \frac{\sum_{o\in\mathcal O} \ind\{S=S^C(x)\} R(o) P^X(o,x)}{\sum_{o\in\mathcal O} \ind\{S=S^C(x)\} P^X(o,x)}
\end{align*}
is continuously differentiable. Differentiating with respect to $P^X(o,x)$ at $P^X = P_{\theta_\star,\xi_q^{\mathrm{AB}}}^X$---where $\sum_{o'\in\mathcal O} P^X(o',x)=P_X(x)$, the two denominators equal $P_X(x)q$ and $P_X(x)(1-q)$, and the two ratios equal $R_{\theta_\star}(S^T(x);\bm r, x)$ and $R_{\theta_\star}(S^C(x);\bm r, x)$---yields
\begin{align*}
  \frac{\partial \widetilde\Psi^{\mathrm{DiM}}(P^X;\bm r)}{\partial P^X(o,x)}\Bigg|_{P^X=P_{\theta_\star,\xi_q^{\mathrm{AB}}}^X}
  &= \tau_{\theta_\star}^R(x;\bm r)
     + \frac{\ind\{S=S^T(x)\}}{q}\bigl\{R(o) - R_{\theta_\star}(S^T(x);\bm r, x)\bigr\}\\
  &\qquad - \frac{\ind\{S=S^C(x)\}}{1-q}\bigl\{R(o) - R_{\theta_\star}(S^C(x);\bm r, x)\bigr\}.
\end{align*}
Since the last two terms have zero mean at $(O_i,X_i)$ and $\E_X[\tau_{\theta_\star}^R(X;\bm r)] = \ATER(\theta_\star;\bm r)$, centering via~\eqref{eq:influence-function} gives the influence function
\begin{align*}
  \widetilde\phi_{q,\mathrm{DiM}}(O_i, X_i; \theta_\star, \bm r)
  &= \bigl\{\tau_{\theta_\star}^R(X_i;\bm r) - \ATER(\theta_\star;\bm r)\bigr\}\\
  &\qquad + \frac{Z_i}{q}\bigl\{R_i - R_{\theta_\star}(S^T(X_i);\bm r, X_i)\bigr\}
    - \frac{1-Z_i}{1-q}\bigl\{R_i - R_{\theta_\star}(S^C(X_i);\bm r, X_i)\bigr\}.
\end{align*}
Conditional on $X_i = x$, independence of $Z_i$ from $(X_i,\text{potential outcomes})$ and $Z_i(1-Z_i)=0$ yield
\begin{align*}
  \E_{\theta_\star,\xi_q^{\mathrm{AB}}}\!\bigl[\widetilde\phi_{q,\mathrm{DiM}}(O_i, X_i; \theta_\star, \bm r) \mid X_i = x\bigr]
  &= \tau_{\theta_\star}^R(x;\bm r) - \ATER(\theta_\star;\bm r),\\
  \Var_{\theta_\star,\xi_q^{\mathrm{AB}}}\!\bigl(\widetilde\phi_{q,\mathrm{DiM}}(O_i, X_i; \theta_\star, \bm r) \mid X_i = x\bigr)
  &= \frac{v_T(\theta_\star;\bm r, x)}{q} + \frac{v_C(\theta_\star;\bm r, x)}{1-q}.
\end{align*}
By the law of total variance,
\begin{equation}
  \begin{split}
    \widetilde\sigma_{q,\mathrm{DiM}}^2(\theta_\star;\bm r)
    &:= \Var_{\theta_\star,\xi_q^{\mathrm{AB}}}\!\bigl(\widetilde\phi_{q,\mathrm{DiM}}(O_i,X_i;\theta_\star,\bm r)\bigr)\\
    &= \Var_X\!\bigl(\tau_{\theta_\star}^R(X;\bm r)\bigr)
       + \frac{\E_X[v_T(\theta_\star;\bm r, X)]}{q}
       + \frac{\E_X[v_C(\theta_\star;\bm r, X)]}{1-q}
     < \infty.
  \end{split}
  \label{eq:adjusted-ab-variance}
\end{equation}
Whenever $\widetilde\sigma_{q,\mathrm{DiM}}^2(\theta_\star;\bm r)>0$, the pair $\bigl(\xi_q^{\mathrm{AB}},\widetilde\Psi^{\mathrm{DiM}}(\cdot;\bm r)\bigr)$ is regular at $\theta_\star$ with $\widetilde\Psi^{\mathrm{DiM}}(P_{\theta,\xi_q^{\mathrm{AB}}}^X;\bm r)=\ATER(\theta;\bm r)$ (so $\lambda_{q,\mathrm{DiM}}=1$ and $\widetilde\kappa_{q,\mathrm{DiM}} := \widetilde\sigma_{q,\mathrm{DiM}}^{-1}(\theta_\star;\bm r)$). Propositions~\ref{prop:asymptotic-normality} and~\ref{prop:local-level-power} then yield consistent plug-in variance estimation and the studentized limit $\mathcal N(h\widetilde\kappa_{q,\mathrm{DiM}}, 1)$ along any local alternative~\eqref{eq:positive-local-alternative} converging to $\theta_\star$. Finally, when $\E_X[v_T(\theta_\star;\bm r,X)]$ and $\E_X[v_C(\theta_\star;\bm r,X)]$ are positive, applying the Cauchy--Schwarz step from the proof of Example~\ref{example:local-user-side} with $\E_X[v_a(\theta_\star;\bm r,X)]$ in place of $v_a(\theta_\star;\bm r)$ minimizes~\eqref{eq:adjusted-ab-variance} uniquely at $q=\widetilde q_{\mathrm{DiM}}^{\mathrm{opt}}$ in~\eqref{eq:adjusted-ab-oracle}, yielding $\widetilde\sigma_{\mathrm{opt},\mathrm{DiM}}^2(\theta_\star;\bm r)$ and $\widetilde\kappa_{\mathrm{opt},\mathrm{DiM}}$.
\end{proof}

\medskip
\noindent\textbf{Optimal Context Weighting (Section~\ref{subsec:optimal-context-weighting}).}\par\nobreak\smallskip

\phantomsection
\label{proof:context-weight}
\begin{proof}[Proof of Theorem~\ref{thm:context-weight}]
For part~(i), fix a nonnegative, nonzero weight function $\gamma:\mathcal X\to[0,\infty)$. By Assumption~\ref{assumption:context-score-local}(ii), $\Psi(P_{\theta_\star,\xi_x};\bm r)=0$ for every $x\in\mathcal X$, so $\widetilde\Psi^\gamma(P_{\theta_\star,\xi}^X;\bm r) = \sum_{x\in\mathcal X} P_X(x)\gamma(x)\Psi(P_{\theta_\star,\xi_x};\bm r) = 0$. Along the local alternative sequence $\{\theta_N\}$,~\eqref{eq:conditional-score-local} and finiteness of $\mathcal X$ give
\[
  \frac{\widetilde\Psi^\gamma(P_{\theta_N,\xi}^X;\bm r)}{\ATER(\theta_N;\bm r)}
  = \sum_{x\in\mathcal X} P_X(x)\gamma(x)\frac{\Psi(P_{\theta_N,\xi_x};\bm r)}{\ATER(\theta_N;\bm r)}
  \longrightarrow \E_X\bigl[\gamma(X)\lambda_{\xi,\Psi}(X)\bigr] > 0,
\]
where strict positivity follows from $P_X(x)>0$ and $\lambda_{\xi,\Psi}(x)>0$ for all $x\in\mathcal X$ together with $\gamma\ge 0$, $\gamma\not\equiv 0$.

We next verify regularity of $\bigl(\xi,\widetilde\Psi^\gamma(\cdot;\bm r)\bigr)$ at $\theta_\star$ on $\mathcal O\times\mathcal X$. Condition~(i) of Definition~\ref{def:regularity} follows immediately from Assumption~\ref{assumption:context-score-local}(i) since $P_X$ is fixed. For Condition~(ii), by Assumption~\ref{assumption:context-score-local}(i), for each $x\in\mathcal X$ there exists an open neighborhood $U_x\subseteq\mathbb R^{|\mathcal O|}$ of $P_{\theta_\star,\xi_x}$ on which $\Psi(\cdot;\bm r)$ admits a continuously differentiable extension with partial derivatives $g_{\xi_x,\Psi}(o;P,\bm r)$. For $P^X\in\mathbb R^{|\mathcal O\times\mathcal X|}$, define $p_x(P^X):=\sum_{o'\in\mathcal O} P^X(o',x)$ and let $P_{\cdot\mid x}\in\mathbb R^{|\mathcal O|}$ have entries $P_{\cdot\mid x}(o):=P^X(o,x)/p_x(P^X)$ whenever $p_x(P^X)>0$. Since $P_X(x)>0$ for every $x\in\mathcal X$, the set $U := \{P^X\in\mathbb R^{|\mathcal O\times\mathcal X|} : p_x(P^X)>0 \text{ and } P_{\cdot\mid x}\in U_x\;\forall x\in\mathcal X\}$ is an open neighborhood of $P_{\theta_\star,\xi}^X$ on which
\[
  \widetilde\Psi^\gamma(P^X;\bm r)
  = \sum_{x\in\mathcal X} p_x(P^X)\,\gamma(x)\,\Psi(P_{\cdot\mid x};\bm r)
\]
is continuously differentiable. Differentiating with respect to $P^X(o,x)$ at $P^X = P_{\theta_\star,\xi}^X$ via the product and chain rules yields
\begin{align*}
  \frac{\partial \widetilde\Psi^\gamma(P^X;\bm r)}{\partial P^X(o,x)}\Bigg|_{P^X=P_{\theta_\star,\xi}^X}
  &= \gamma(x)\,\Psi(P_{\theta_\star,\xi_x};\bm r)
     + \gamma(x)\Bigl\{g_{\xi_x,\Psi}(o;P_{\theta_\star,\xi_x},\bm r) - \E_{\theta_\star,\xi_x}\bigl[g_{\xi_x,\Psi}(O;P_{\theta_\star,\xi_x},\bm r)\bigr]\Bigr\}\\
  &= \gamma(x)\,\phi_{\xi_x,\Psi}(o;\theta_\star,\bm r),
\end{align*}
where the first term vanishes by $\Psi(P_{\theta_\star,\xi_x};\bm r)=0$ in Assumption~\ref{assumption:context-score-local}(ii). Since $\E_{\theta_\star,\xi_x}[\phi_{\xi_x,\Psi}(O;\theta_\star,\bm r)] = 0$ for every $x\in\mathcal X$,~\eqref{eq:influence-function} gives $\widetilde\phi_{\xi,\Psi}^{\gamma}(O_i,X_i;\theta_\star,\bm r) = \gamma(X_i)\,\phi_{\xi_{X_i},\Psi}(O_i;\theta_\star,\bm r)$, and the law of total variance yields
\begin{align*}
  \Var_{\theta_\star,\xi}\!\bigl(\gamma(X_i)\,\phi_{\xi_{X_i},\Psi}(O_i;\theta_\star,\bm r)\bigr)
  &= \E_X\!\bigl[\gamma(X)^2 \Var_{\theta_\star,\xi_X}\!\bigl(\phi_{\xi_X,\Psi}(O;\theta_\star,\bm r)\bigr)\bigr]\\
  &= \E_X\!\bigl[\gamma(X)^2 v_{\xi,\Psi}(X)\bigr]
  = \bigl(\widetilde\sigma_{\xi,\Psi}^{\gamma}(\theta_\star;\bm r)\bigr)^2 \in (0,\infty),
\end{align*}
verifying Condition~(ii) of Definition~\ref{def:regularity} and the asymptotic variance formula. Applying Proposition~\ref{prop:asymptotic-normality}(i) directly gives
\[
  \sqrt{N}\bigl\{\widetilde\Psi^\gamma(\widehat P_{N,\xi}^X;\bm r) - \widetilde\Psi^\gamma(P_{\theta_N,\xi}^X;\bm r)\bigr\}
  \xrightarrow{d} \mathcal N\!\left(0, \bigl(\widetilde\sigma_{\xi,\Psi}^{\gamma}(\theta_\star;\bm r)\bigr)^2\right).
\]
Combining this with $\sqrt{N}\,\widetilde\Psi^\gamma(P_{\theta_N,\xi}^X;\bm r)\to h\E_X[\gamma(X)\lambda_{\xi,\Psi}(X)]$ (from the sensitivity limit above and $\sqrt{N}\,\ATER(\theta_N;\bm r)\to h$), $\bigl(\widehat{\widetilde\sigma}_{\xi,\Psi}^{\gamma}\bigr)^2 \xrightarrow{p} \bigl(\widetilde\sigma_{\xi,\Psi}^{\gamma}(\theta_\star;\bm r)\bigr)^2 > 0$, and Slutsky's theorem establishes~\eqref{eq:context-weight-limit}.

For part~(ii), by Cauchy--Schwarz,
\begin{align*}
  \bigl(\E_X[\gamma(X)\lambda_{\xi,\Psi}(X)]\bigr)^2
  &= \left(\E_X\!\left[\bigl\{\gamma(X)\sqrt{v_{\xi,\Psi}(X)}\bigr\}\,\frac{\lambda_{\xi,\Psi}(X)}{\sqrt{v_{\xi,\Psi}(X)}}\right]\right)^2\\
  &\le \E_X\!\bigl[\gamma(X)^2 v_{\xi,\Psi}(X)\bigr]\,
       \E_X\!\left[\frac{\lambda_{\xi,\Psi}(X)^2}{v_{\xi,\Psi}(X)}\right].
\end{align*}
Dividing by $\E_X[\gamma(X)^2 v_{\xi,\Psi}(X)] > 0$ gives $\bigl(\widetilde\kappa_{\xi,\Psi}^{\gamma}\bigr)^2 \le \E_X[\lambda_{\xi,\Psi}(X)^2/v_{\xi,\Psi}(X)]$. Because $P_X(x) > 0$, $v_{\xi,\Psi}(x) > 0$, and $\lambda_{\xi,\Psi}(x) > 0$ for every $x\in\mathcal X$, equality holds if and only if $\gamma(x)\sqrt{v_{\xi,\Psi}(x)}$ is a positive constant multiple of $\lambda_{\xi,\Psi}(x)/\sqrt{v_{\xi,\Psi}(x)}$ across all $x\in\mathcal X$, proving~\eqref{eq:optimal-context-weight}. In particular, $\gamma\equiv 1$ achieves the supremum if and only if $\lambda_{\xi,\Psi}(x)/v_{\xi,\Psi}(x)$ is constant across $x\in\mathcal X$.
\end{proof}

\phantomsection
\label{proof:feasible-context-test}
\begin{proof}[Proof of Theorem~\ref{thm:feasible-context-test}]
Work under the contextwise sharp null $P_{\theta_\star,\xi}^X$ and assume $\widehat v_{\xi,\Psi}(x) \xrightarrow{p} v_{\xi,\Psi}(x)$ for every $x\in\mathcal X$. For each $x\in\mathcal X$, set $\gamma_x(x') := \ind\{x'=x\}$. By the proof of Theorem~\ref{thm:context-weight}(i), $\bigl(\xi,\widetilde\Psi^{\gamma_x}(\cdot;\bm r)\bigr)$ is regular at $\theta_\star$ on $\mathcal O\times\mathcal X$ with $\widetilde\Psi^{\gamma_x}(P_{\theta_\star,\xi}^X;\bm r)=0$ and influence function $\ind\{X_i=x\}\,\phi_{\xi_x,\Psi}(O_i;\theta_\star,\bm r)$. Applying the asymptotic linear expansion~\eqref{eq:asymptotic-linearity} from the proof of Proposition~\ref{prop:asymptotic-normality} at $\theta_N\equiv\theta_\star$ therefore gives
\begin{equation}
  \widetilde\Psi^{\gamma_x}(\widehat P_{N,\xi}^X;\bm r)
  = \frac{1}{N}\sum_{i=1}^N \ind\{X_i=x\}\,\phi_{\xi_x,\Psi}(O_i;\theta_\star,\bm r) + o_p(N^{-1/2})
  \qquad \forall x\in\mathcal X.
  \label{eq:app-within-context-lal}
\end{equation}

Under $P_{\theta_\star,\xi}^X$, the random vectors
$\Bigl(\ind\{X_i=x\}\,\phi_{\xi_x,\Psi}(O_i;\theta_\star,\bm r)/\sqrt{P_X(x)\,v_{\xi,\Psi}(x)}\Bigr)_{x\in\mathcal X} \in \mathbb R^{|\mathcal X|}$
($i\in[N]$) are i.i.d.\ with mean $\bm 0$ and covariance $I_{|\mathcal X|}$ (as $\ind\{X_i=x\}\ind\{X_i=x'\}=0$ for $x\ne x'$), so the multivariate central limit theorem gives
\[
  \left(
    \frac{1}{\sqrt{N\,P_X(x)\,v_{\xi,\Psi}(x)}}
    \sum_{i=1}^N \ind\{X_i=x\}\,\phi_{\xi_x,\Psi}(O_i;\theta_\star,\bm r)
  \right)_{x\in\mathcal X}
  \xrightarrow{d} (Z_x)_{x\in\mathcal X},
\]
where $Z_x \overset{\mathrm{i.i.d.}}{\sim} \mathcal N(0,1)$.

Let $U\subseteq\mathbb R^{|\mathcal O\times\mathcal X|}$ be the open neighborhood of $P_{\theta_\star,\xi}^X$ from the proof of Theorem~\ref{thm:context-weight} (on which $p_x(P^X)>0$ and $P_{\cdot\mid x}\in U_x$ for all $x\in\mathcal X$), and set $E_N := \{\widehat P_{N,\xi}^X\in U,\; \widehat v_{\xi,\Psi}(x)>0\;\forall x\in\mathcal X\}$. Since $\widehat P_{N,\xi}^X\xrightarrow{p} P_{\theta_\star,\xi}^X\in U$ (whence $\widehat p_x \xrightarrow{p} P_X(x)>0$) and $\widehat v_{\xi,\Psi}(x)\xrightarrow{p} v_{\xi,\Psi}(x)>0$ for all finitely many $x\in\mathcal X$, we have $\Pp_{\theta_\star,\xi}(E_N)\to 1$. Define $Z_{N,x} := \sqrt{n_x}\,\Psi(\widehat P_{N,\xi_x};\bm r)/\sqrt{\widehat v_{\xi,\Psi}(x)}$ on $E_N$ (and $0$ otherwise). On $E_N$, we have $\widetilde\Psi^{\gamma_x}(\widehat P_{N,\xi}^X;\bm r) = \widehat p_x\,\Psi(\widehat P_{N,\xi_x};\bm r)$ and hence $Z_{N,x} = \sqrt{N}\,\widetilde\Psi^{\gamma_x}(\widehat P_{N,\xi}^X;\bm r)/\sqrt{\widehat p_x\,\widehat v_{\xi,\Psi}(x)}$; substituting~\eqref{eq:app-within-context-lal} yields
\[
  Z_{N,x}
  = \sqrt{\frac{P_X(x)\,v_{\xi,\Psi}(x)}{\widehat p_x\,\widehat v_{\xi,\Psi}(x)}}
    \cdot \frac{1}{\sqrt{N\,P_X(x)\,v_{\xi,\Psi}(x)}}
      \sum_{i=1}^N \ind\{X_i=x\}\,\phi_{\xi_x,\Psi}(O_i;\theta_\star,\bm r)
    + o_p(1),
\]
so Slutsky's theorem gives $(Z_{N,x})_{x\in\mathcal X} \xrightarrow{d} (Z_x)_{x\in\mathcal X}$.

Let $\zeta(z) := \operatorname{sgn}(z)z^2 = |z|z$. On $E_N$,~\eqref{eq:feasible-context-statistic} simplifies to $T_N = \sum_{x\in\mathcal X} \zeta(Z_{N,x})$. Because $\Pp_{\theta_\star,\xi}(E_N)\to 1$ and $\zeta$ is continuous, the continuous mapping theorem yields $T_N \xrightarrow{d} \sum_{x\in\mathcal X} \zeta(Z_x) \overset{d}{=} W_{|\mathcal X|}$. Since $\zeta:\mathbb R\to\mathbb R$ is strictly increasing, surjective, and continuously differentiable on $\mathbb R\setminus\{0\}$ with $\zeta'(z) = 2|z| > 0$, each $\zeta(Z_x)$ has a strictly positive Lebesgue density on $\mathbb R\setminus\{0\}$; hence $W_{|\mathcal X|}$ is absolutely continuous with a continuous distribution function on $\mathbb R$. Continuity at $c_{|\mathcal X|,1-\alpha}$ therefore implies $\Pp_{\theta_\star,\xi}\{T_N > c_{|\mathcal X|,1-\alpha}\} \to \Pp\{W_{|\mathcal X|} > c_{|\mathcal X|,1-\alpha}\} = \alpha$.
\end{proof}

\medskip
\noindent\textbf{Context-Weighted Tests for Demand and Reward Effects (Section~\ref{subsec:heterogeneous-applications}).}\par\nobreak\smallskip

\phantomsection
\label{proof:context-sd-efficiency}
\begin{proof}[Proof of Corollary~\ref{cor:context-sd-efficiency}]
Let $\mathcal M \in \{\mathrm{IDM}, \mathrm{MNL}\}$, and suppose Assumption~\ref{assumption:context-local-direction} holds with $\bm r = \bm 1$ and $\theta_\star \in \operatorname{int}(\Theta_{\mathcal M})$, together with Assumption~\ref{assumption:context-score-local} for $\bigl(\xi_{\mathrm{SD}}, \Psi^{\mathrm{SM}}(\cdot;\bm 1)\bigr)$ (where $\xi_{\mathrm{SD},x} = \delta_{A^T(x)\cup A^C(x)}$). Viewing each context $x\in\mathcal X$ as a homogeneous problem with assortments $\bigl(S^T(x), S^C(x)\bigr)$, let $\theta_{\star,x}$ denote the context-$x$ parameter slice of $\theta_\star$ and $\mathcal Z_{\mathcal M, x}(\bm 1)$ the corresponding homogeneous regular interior null set in~\eqref{eq:maximin-domain}.

Because $S^T(x) \ne S^C(x)$, $|S^T(x)| = |S^C(x)|$, and $\theta_{\star,x}$ lies in $(0,1)^M$ (under IDM) or $(0,\infty)^M$ (under MNL) with $\tau_{\theta_\star}^R(x;\bm 1) = 0$, Lemma~\ref{lem:regular-null-domain} immediately implies $\theta_{\star, x} \in \mathcal Z_{\mathcal M, x}(\bm 1)$ for every $x\in\mathcal X$. We next verify that the relative conditional demand effect limit $\eta(x) := \lim_{N\to\infty} \tau_{\theta_N}^R(x;\bm 1)/\ATED(\theta_N) \in (0,\infty)$ exists for every $x\in\mathcal X$ with $\E_X[\eta(X)] = 1$:
\begin{itemize}
  \item Under contextual IDM, $\Psi^{\mathrm{SM}}(P_{\theta_N,\xi_{\mathrm{SD},x}};\bm 1) = \tau_{\theta_N}^R(x;\bm 1)$, so Assumption~\ref{assumption:context-score-local}(ii) directly gives $\eta(x) = \lambda_{\xi_{\mathrm{SD}},\mathrm{SM}}(x) \in (0,\infty)$.
  \item Under contextual MNL, $\tau_{\theta_\star}^R(x;\bm 1) = 0$ implies $w_T(\theta_\star|x) = w_C(\theta_\star|x) > 0$. As in Example~\ref{example:mnl-sd-validity},
  \begin{align*}
    \frac{\Psi^{\mathrm{SM}}(P_{\theta_N,\xi_{\mathrm{SD},x}};\bm 1)}{\tau_{\theta_N}^R(x;\bm 1)}
    &= \frac{\{1+w_S(\theta_N|x)+w_T(\theta_N|x)\}\{1+w_S(\theta_N|x)+w_C(\theta_N|x)\}}
            {1+w_T(\theta_N|x)+w_C(\theta_N|x)}\\
    &\longrightarrow \frac{\{1+w_S(\theta_\star|x)+w_T(\theta_\star|x)\}^2}{1+2w_T(\theta_\star|x)} > 0.
  \end{align*}
  Dividing Assumption~\ref{assumption:context-score-local}(ii) by this positive limit shows that $\eta(x) \in (0,\infty)$ exists.
\end{itemize}
In both cases, taking limits in $\sum_{x\in\mathcal X} P_X(x)\,\tau_{\theta_N}^R(x;\bm 1)/\ATED(\theta_N) = 1$ gives $\E_X[\eta(X)] = 1$.

Now let $\xi$ be any design and $\Psi(\cdot;\bm 1)$ be any within-context functional such that $\bigl(\xi_x, \Psi(\cdot;\bm 1)\bigr)$ is valid over $\mathcal M$ and regular at $\theta_\star$ for every $x \in \mathcal X$ (with within-context asymptotic variance $v_{\xi,\Psi}(x) \in (0,\infty)$), and let $\gamma : \mathcal X \to [0,\infty)$ be any fixed nonnegative, nonzero weight function. For each $x \in \mathcal X$, since $\theta_{\star, x} \in \mathcal Z_{\mathcal M, x}(\bm 1)$, validity gives $\Psi(P_{\theta_\star,\xi_x};\bm 1) = 0$, and Lemma~\ref{lem:homogeneous-local-sensitivity} applied to the context-$x$ homogeneous problem yields a unique local sensitivity $\lambda_{\xi_x,\Psi}(\theta_{\star,x};\bm 1) \in [0,\infty)$ such that $\Psi(P_{\theta_N,\xi_x};\bm 1)/\tau_{\theta_N}^R(x;\bm 1) \to \lambda_{\xi_x,\Psi}(\theta_{\star,x};\bm 1)$, with corresponding homogeneous efficacy $\kappa_{\xi_x,\Psi}(\theta_{\star,x};\bm 1) = \lambda_{\xi_x,\Psi}(\theta_{\star,x};\bm 1)/\sqrt{v_{\xi,\Psi}(x)}$. Multiplying by $\tau_{\theta_N}^R(x;\bm 1)/\ATED(\theta_N) \to \eta(x)$ gives
\[
  \frac{\Psi(P_{\theta_N,\xi_x};\bm 1)}{\ATED(\theta_N)}
  \longrightarrow \lambda_{\xi_x,\Psi}(\theta_{\star,x};\bm 1)\,\eta(x),
  \qquad
  \frac{\widetilde\Psi^\gamma(P_{\theta_N,\xi}^X;\bm 1)}{\ATED(\theta_N)}
  \longrightarrow \E_X\!\bigl[\gamma(X)\,\lambda_{\xi_X,\Psi}(\theta_{\star,X};\bm 1)\,\eta(X)\bigr].
\]
By the regularity derivation in the proof of Theorem~\ref{thm:context-weight} (which uses only $\Psi(P_{\theta_\star,\xi_x};\bm 1) = 0$, within-context regularity with $v_{\xi,\Psi}(x) > 0$, and $\gamma \ge 0$, $\gamma \not\equiv 0$), $\bigl(\xi, \widetilde\Psi^\gamma(\cdot;\bm 1)\bigr)$ is regular at $\theta_\star$ with asymptotic variance $\E_X[\gamma(X)^2 v_{\xi,\Psi}(X)] > 0$. Applying Cauchy--Schwarz and Proposition~\ref{prop:demand-uniform-optimality} within each context $x \in \mathcal X$ gives
\begin{align*}
  \bigl(\widetilde\kappa_{\xi,\Psi}^{\gamma}\bigr)^2
  &= \frac{\bigl\{\E_X[\gamma(X)\,\lambda_{\xi_X,\Psi}(\theta_{\star,X};\bm 1)\,\eta(X)]\bigr\}^2}
          {\E_X[\gamma(X)^2 v_{\xi,\Psi}(X)]}\\
  &\le \E_X\!\left[\eta(X)^2\,\frac{\lambda_{\xi_X,\Psi}(\theta_{\star,X};\bm 1)^2}{v_{\xi,\Psi}(X)}\right]
   = \E_X\!\bigl[\eta(X)^2\,\kappa_{\xi_X,\Psi}^2(\theta_{\star,X};\bm 1)\bigr]\\
  &\le \E_X\!\bigl[\eta(X)^2\,\kappa_{\xi_{\mathrm{SD},X},\mathrm{SM}}^2(\theta_{\star,X};\bm 1)\bigr]
   = \E_X\!\left[\frac{\lambda_{\xi_{\mathrm{SD}},\mathrm{SM}}(X)^2}{v_{\xi_{\mathrm{SD}},\mathrm{SM}}(X)}\right]
   = \bigl(\widetilde\kappa_{\xi_{\mathrm{SD}},\mathrm{SM}}^{\gamma^*}\bigr)^2.
\end{align*}
Since $\widetilde\kappa_{\xi,\Psi}^{\gamma} \ge 0$ and $\widetilde\kappa_{\xi_{\mathrm{SD}},\mathrm{SM}}^{\gamma^*} > 0$, taking square roots gives $\widetilde\kappa_{\xi,\Psi}^{\gamma} \le \widetilde\kappa_{\xi_{\mathrm{SD}},\mathrm{SM}}^{\gamma^*}$, establishing uniform optimality. In particular, specializing to $\xi = \xi_{\widetilde q_{\mathrm{DiM}}^{\mathrm{opt}}}^{\mathrm{AB}}$ (noting $\widetilde q_{\mathrm{DiM}}^{\mathrm{opt}}\in(0,1)$ since $\theta_{\star,x}\in\mathcal Z_{\mathcal M,x}(\bm 1)$ ensures $v_T(\theta_\star;\bm 1,x),v_C(\theta_\star;\bm 1,x)>0$ for all $x$), $\Psi = \Psi^{\mathrm{DiM}}(\cdot;\bm 1)$, and $\gamma \equiv 1$ yields $\widetilde\kappa_{\mathrm{opt},\mathrm{DiM}} \le \widetilde\kappa_{\xi_{\mathrm{SD}},\mathrm{SM}}^{\gamma^*}$.
\end{proof}

Complementing Corollary~\ref{cor:context-sd-efficiency}, the next corollary records explicit quantitative efficiency gains of contextual symmetric-difference designs over balanced and optimally allocated covariate-adjusted user-side A/B tests for demand effects, as well as for general reward effects under contextual IDM.

\begin{corollary}[Efficiency gains of contextual symmetric-difference designs]
\label{cor:context-sd-bounds}
\begin{enumerate}[label=(\roman*)]
  \item \textbf{Demand effects.} Under the assumptions of Corollary~\ref{cor:context-sd-efficiency},
  \[
    \bigl(\widetilde\kappa_{\xi_{\mathrm{SD}},\mathrm{SM}}^{\gamma^*}\bigr)^2
    \ge 2\,\widetilde\kappa_{1/2,\mathrm{DiM}}^2
  \]
  under both contextual IDM and contextual MNL, and under contextual MNL we further have
  \[
    \bigl(\widetilde\kappa_{\xi_{\mathrm{SD}},\mathrm{SM}}^{\gamma^*}\bigr)^2
    > 2\,\widetilde\kappa_{\mathrm{opt},\mathrm{DiM}}^2.
  \]
  \item \textbf{Reward effects under contextual IDM.} Under contextual IDM, for every $\bm r\in\mathbb R^M$ and every $\theta\in\Theta_{\mathrm{IDM}}$, unweighted symmetric-difference interleaving satisfies $\E_{\theta,\xi_{\mathrm{SD}}}[Q_i^R] = \ATER(\theta;\bm r)$ and $\Var_{\theta,\xi_{\mathrm{SD}}}(Q_i^R) \le \widetilde\sigma_{\mathrm{opt},\mathrm{DiM}}^2(\theta;\bm r)$, with strict inequality whenever $\E_X[v_T(\theta;\bm r,X)] > 0$ and $\E_X[v_C(\theta;\bm r,X)] > 0$.
\end{enumerate}
\end{corollary}

\begin{proof}
For part~(i), retain $\theta_{\star,x}$ and $\eta(x) = \lim_{N\to\infty}\tau_{\theta_N}^R(x;\bm 1)/\ATED(\theta_N) > 0$ from the proof of Corollary~\ref{cor:context-sd-efficiency}, where $\E_X[\eta(X)] = 1$ and $\bigl(\widetilde\kappa_{\xi_{\mathrm{SD}},\mathrm{SM}}^{\gamma^*}\bigr)^2 = \E_X[\eta(X)^2\,\kappa_{\xi_{\mathrm{SD},X},\mathrm{SM}}^2(\theta_{\star,X};\bm 1)]$. Because $\Var_X(\tau_{\theta_\star}^R(X;\bm 1)) = 0$ at the contextwise sharp null,~\eqref{eq:adjusted-ab-variance} at $q=1/2$ gives $2\widetilde\kappa_{1/2,\mathrm{DiM}}^2 = \{\E_X[v_T(\theta_\star;\bm 1,X)] + \E_X[v_C(\theta_\star;\bm 1,X)]\}^{-1}$. By Theorem~\ref{thm:maximin-demand} applied within each context $x\in\mathcal X$, $\kappa_{\xi_{\mathrm{SD},x},\mathrm{SM}}^2(\theta_{\star,x};\bm 1) \ge 2\kappa_{1/2,\mathrm{DiM}}^2(\theta_{\star,x};\bm 1) = \{v_T(\theta_\star;\bm 1,x) + v_C(\theta_\star;\bm 1,x)\}^{-1}$, so Cauchy--Schwarz yields
\[
  \bigl(\widetilde\kappa_{\xi_{\mathrm{SD}},\mathrm{SM}}^{\gamma^*}\bigr)^2
  \ge \E_X\!\left[\frac{\eta(X)^2}{v_T(\theta_\star;\bm 1, X) + v_C(\theta_\star;\bm 1, X)}\right]
  \ge \frac{\{\E_X[\eta(X)]\}^2}{\E_X[v_T(\theta_\star;\bm 1, X)] + \E_X[v_C(\theta_\star;\bm 1, X)]}
  = 2\,\widetilde\kappa_{1/2,\mathrm{DiM}}^2
\]
under both contextual IDM and contextual MNL. Under contextual MNL, Case~2 of the proof of Theorem~\ref{thm:maximin-demand} shows that the within-context inequality $\kappa_{\xi_{\mathrm{SD},x},\mathrm{SM}}^2(\theta_{\star,x};\bm 1) > \{v_T(\theta_\star;\bm 1,x) + v_C(\theta_\star;\bm 1,x)\}^{-1}$ is strict for every $x\in\mathcal X$; since $P_X(x)>0$ and $\eta(x)>0$ for all $x\in\mathcal X$, the first inequality in the display above is strict. Moreover, at the contextwise sharp demand null under MNL, $w_T(\theta_\star|x) = w_C(\theta_\star|x)$ implies $v_T(\theta_\star;\bm 1,x) = v_C(\theta_\star;\bm 1,x)$ for every $x\in\mathcal X$, whence $\widetilde q_{\mathrm{DiM}}^{\mathrm{opt}} = 1/2$ in~\eqref{eq:adjusted-ab-oracle} and $\widetilde\kappa_{\mathrm{opt},\mathrm{DiM}} = \widetilde\kappa_{1/2,\mathrm{DiM}}$. Thus $\bigl(\widetilde\kappa_{\xi_{\mathrm{SD}},\mathrm{SM}}^{\gamma^*}\bigr)^2 > 2\,\widetilde\kappa_{\mathrm{opt},\mathrm{DiM}}^2$.

For part~(ii), under contextual IDM, conditional independence given $X_i = x$ gives $\E_{\theta,\xi_{\mathrm{SD}}}[Q_i^R \mid X_i=x] = \tau_\theta^R(x;\bm r)$ (hence $\E_{\theta,\xi_{\mathrm{SD}}}[Q_i^R] = \ATER(\theta;\bm r)$) and $v_T(\theta;\bm r, x) + v_C(\theta;\bm r, x) = \Var_{\theta,\xi_{\mathrm{SD}}}(Q_i^R \mid X_i=x) + 2\sum_{j\in A^S(x)} r_j^2 p_j(\theta|x)\{1-p_j(\theta|x)\} \ge \Var_{\theta,\xi_{\mathrm{SD}}}(Q_i^R \mid X_i=x)$. Taking expectations over $X$ and adding $\Var_X(\tau_\theta^R(X;\bm r))$ via the law of total variance yields $\Var_{\theta,\xi_{\mathrm{SD}}}(Q_i^R) \le \Var_X(\tau_\theta^R(X;\bm r)) + \E_X[v_T(\theta;\bm r, X)] + \E_X[v_C(\theta;\bm r, X)] \le \widetilde\sigma_{\mathrm{opt},\mathrm{DiM}}^2(\theta;\bm r)$, with strict inequality whenever $\E_X[v_T(\theta;\bm r, X)], \E_X[v_C(\theta;\bm r, X)] > 0$.
\end{proof}

Analogously to Proposition~\ref{prop:u-dominance}, the next corollary establishes strict efficacy dominance of optimally context-weighted union designs over covariate-adjusted user-side A/B tests under contextual MNL.

\begin{corollary}[Dominance of optimal union context weighting in efficacy]
\label{cor:context-u-efficiency}
Under contextual MNL, suppose Assumptions~\ref{assumption:context-local-direction} and~\ref{assumption:context-score-local} hold for $\bigl(\xi_{\mathrm{U}}, \Psi^{\mathrm{FDiM}}(\cdot;\bm r)\bigr)$ with $v_T(\theta_\star;\bm r, x) > 0$ and $v_C(\theta_\star;\bm r, x) > 0$ for every $x \in \mathcal X$, let $f_a(\theta, x) := \E_{\theta,\xi_{\mathrm{U}}}[F_i^a \mid X_i = x]$ ($a\in\{T,C\}$) denote the conditional effective sample fractions under $\xi_{\mathrm{U}}$, and let $\gamma^*$ be the optimal weight function in~\eqref{eq:optimal-context-weight} for $\bigl(\xi_{\mathrm{U}}, \Psi^{\mathrm{FDiM}}(\cdot;\bm r)\bigr)$ with optimal efficacy $\widetilde\kappa_{\xi_{\mathrm{U}},\mathrm{FDiM}}^{\gamma^*}$ from Theorem~\ref{thm:context-weight}. Then for every $q \in (0,1)$ satisfying $f_T(\theta_\star, x) \ge q$ and $f_C(\theta_\star, x) \ge 1 - q$ for all $x \in \mathcal X$, with $\widetilde\kappa_{q,\mathrm{DiM}}$ denoting the efficacy of the covariate-adjusted user-side A/B test with treatment probability $q$ from~\eqref{eq:adjusted-ab-variance},
\[
  \widetilde\kappa_{q,\mathrm{DiM}} < \widetilde\kappa_{\xi_{\mathrm{U}},\mathrm{FDiM}}^{\gamma^*}.
\]
\end{corollary}

\phantomsection
\label{proof:context-u-efficiency}
\begin{proof}
Fix $x\in\mathcal X$ and write $\xi_{\mathrm{U},x} := \delta_{S^T(x)\cup S^C(x)}$. Under contextual MNL, the IIA property within context $x$ yields $\E_{\theta,\xi_{\mathrm{U}}}[F_i^a R_i^a \mid X_i=x] = f_a(\theta,x)R_\theta(S^a(x);\bm r, x)$ with $f_a(\theta, x) > 0$ for $a\in\{T,C\}$. Applying the filtering and regularity derivation in the proof of Proposition~\ref{prop:fdim-functional-optimality} conditionally on $X_i=x$ shows that $\bigl(\xi_{\mathrm{U},x}, \Psi^{\mathrm{FDiM}}(\cdot;\bm r)\bigr)$ satisfies $\Psi^{\mathrm{FDiM}}(P_{\theta,\xi_{\mathrm{U},x}};\bm r) = \tau_\theta^R(x;\bm r)$ for all $\theta\in\Theta_{\mathrm{MNL}}$ and has influence function $\psi_i^T - \psi_i^C$ in~\eqref{eq:context-fdim-if} with conditional asymptotic variance $v_{\xi_{\mathrm{U}},\mathrm{FDiM}}(x) = v_{\mathrm{U}}(\theta_\star;\bm r, x) \in (0,\infty)$. Under Assumptions~\ref{assumption:context-local-direction} and~\ref{assumption:context-score-local}, since $\Psi^{\mathrm{FDiM}}(P_{\theta_N,\xi_{\mathrm{U},x}};\bm r) = \tau_{\theta_N}^R(x;\bm r)$, we have $\lambda_{\xi_{\mathrm{U}},\mathrm{FDiM}}(x) = \lim_{N\to\infty}\tau_{\theta_N}^R(x;\bm r)/\ATER(\theta_N;\bm r) \in (0,\infty)$ for every $x\in\mathcal X$, and taking limits in $\sum_{x\in\mathcal X} P_X(x)\,\tau_{\theta_N}^R(x;\bm r)/\ATER(\theta_N;\bm r) = 1$ gives $\E_X[\lambda_{\xi_{\mathrm{U}},\mathrm{FDiM}}(X)] = 1$. Theorem~\ref{thm:context-weight} therefore yields $\bigl(\widetilde\kappa_{\xi_{\mathrm{U}},\mathrm{FDiM}}^{\gamma^*}\bigr)^2 = \E_X[\lambda_{\xi_{\mathrm{U}},\mathrm{FDiM}}(X)^2/v_{\mathrm{U}}(\theta_\star;\bm r, X)]$.

Fix any $q \in (0,1)$ satisfying $f_T(\theta_\star, x) \ge q$ and $f_C(\theta_\star, x) \ge 1 - q$ for all $x \in \mathcal X$. By the proof of Proposition~\ref{prop:u-dominance} applied within each context $x \in \mathcal X$, under MNL we have $f_T(\theta_\star, x) + f_C(\theta_\star, x) > 1$ (so at least one of $f_T(\theta_\star, x) \ge q$ and $f_C(\theta_\star, x) \ge 1 - q$ is strict) and $\Cov_{\theta_\star,\xi_{\mathrm{U}}}(\psi_i^T, \psi_i^C \mid X_i=x) \ge 0$ at the contextwise sharp reward null $\theta_\star$. Since $v_T(\theta_\star;\bm r, x) > 0$ and $v_C(\theta_\star;\bm r, x) > 0$, it follows that
\[
  v_{\mathrm{U}}(\theta_\star;\bm r, x)
  \le \frac{v_T(\theta_\star;\bm r, x)}{f_T(\theta_\star, x)} + \frac{v_C(\theta_\star;\bm r, x)}{f_C(\theta_\star, x)}
  < \frac{v_T(\theta_\star;\bm r, x)}{q} + \frac{v_C(\theta_\star;\bm r, x)}{1 - q}
  \qquad \forall x \in \mathcal X.
\]
Because $P_X(x) > 0$ and $\lambda_{\xi_{\mathrm{U}},\mathrm{FDiM}}(x) > 0$ for all $x \in \mathcal X$ with $\E_X[\lambda_{\xi_{\mathrm{U}},\mathrm{FDiM}}(X)] = 1$, applying this strict inequality and Cauchy--Schwarz gives
\begin{align*}
  \bigl(\widetilde\kappa_{\xi_{\mathrm{U}},\mathrm{FDiM}}^{\gamma^*}\bigr)^2
  = \E_X\!\left[\frac{\lambda_{\xi_{\mathrm{U}},\mathrm{FDiM}}(X)^2}{v_{\mathrm{U}}(\theta_\star;\bm r, X)}\right]
  &> \E_X\!\left[\frac{\lambda_{\xi_{\mathrm{U}},\mathrm{FDiM}}(X)^2}{\frac{v_T(\theta_\star;\bm r, X)}{q} + \frac{v_C(\theta_\star;\bm r, X)}{1 - q}}\right]\\
  &\ge \frac{\bigl\{\E_X[\lambda_{\xi_{\mathrm{U}},\mathrm{FDiM}}(X)]\bigr\}^2}{\frac{\E_X[v_T(\theta_\star;\bm r, X)]}{q} + \frac{\E_X[v_C(\theta_\star;\bm r, X)]}{1 - q}}
   = \frac{1}{\widetilde\sigma_{q,\mathrm{DiM}}^2(\theta_\star;\bm r)}
   = \widetilde\kappa_{q,\mathrm{DiM}}^2,
\end{align*}
where the second-to-last equality uses~\eqref{eq:adjusted-ab-variance} and $\Var_X(\tau_{\theta_\star}^R(X;\bm r)) = 0$ at the contextwise sharp null. Taking square roots yields $\widetilde\kappa_{q,\mathrm{DiM}} < \widetilde\kappa_{\xi_{\mathrm{U}},\mathrm{FDiM}}^{\gamma^*}$.
\end{proof}

\begin{remark}[Variance consistency for the feasible tests $T_{N,\mathrm{SD}}$ and $T_{N,\mathrm{U}}$]
Under the contextwise sharp null $P_{\theta_\star,\xi}^X$, finiteness of $\mathcal O\times\mathcal X$ and $P_X(x)>0$ imply $\widehat p_x \xrightarrow{p} P_X(x)>0$ and $\widehat P_{N,\xi_x}(o) = \widehat P_{N,\xi}^X(o,x)/\widehat p_x \xrightarrow{p} P_{\theta_\star,\xi_x}(o)$ for every $o\in\mathcal O$ and $x\in\mathcal X$. As shown in the proofs of Example~\ref{example:local-interleaving} and Proposition~\ref{prop:fdim-functional-optimality}, the within-context variance estimators $\widehat v_Q^D(x)$ in Section~\ref{subsec:heterogeneous-applications} and $\widehat v_{\mathrm{U}}(x)$ in~\eqref{eq:context-u-feasible-weight} coincide (on events of probability tending to $1$) with the empirical plug-in variance estimator~\eqref{eq:plugin-variance-estimator} evaluated at $\widehat P_{N,\xi_x}$ (written $V(\widehat P_{N,\xi_x})$ in the proof of Proposition~\ref{prop:asymptotic-normality}(ii)) for $\Psi^{\mathrm{SM}}(\cdot;\bm 1)$ and $\Psi^{\mathrm{FDiM}}(\cdot;\bm r)$, respectively. By continuity of $V$ near $P_{\theta_\star,\xi_x}$ and the continuous mapping theorem, $\widehat v_Q^D(x) \xrightarrow{p} \Var_{\theta_\star,\xi_{\mathrm{SD}}}(Q_i^D \mid X_i=x)$ (and identically for $Q_i^R$ under contextual IDM) and $\widehat v_{\mathrm{U}}(x) \xrightarrow{p} v_{\mathrm{U}}(\theta_\star;\bm r, x)$ under contextual MNL for every $x\in\mathcal X$, verifying the variance-consistency condition of Theorem~\ref{thm:feasible-context-test} for both tests.
\end{remark}

\section{Semi-Synthetic Experiment Details}
\label{app:expedia-design-details}
\paragraph{Data splitting and preprocessing.}
To decouple display position from hotel attributes and avoid ranking-induced confounding, we restrict attention to complete searches served under Expedia's randomized ranking, corresponding to \texttt{random\_bool} $= 1$. This subset contains $121{,}546$ searches in the training set and $80{,}715$ searches in the test set. Each search displays between $5$ and $38$ candidate hotels, with an average of $24.2$ hotels. After removing searches that contain missing or nonpositive hotel prices, we randomly split the searches in the training set into a $70\%$ training split and a $30\%$ held-out validation split, while retaining the test set as the test split. To exclude extreme price outliers, we compute the $99$th percentile of the maximum hotel price per search on the training split, which equals $\$2{,}239.00$, and retain only searches whose hotel prices all lie at or below this threshold across all three splits. After filtering, the training, validation, and test splits contain $83{,}978$, $36{,}374$, and $79{,}959$ searches, respectively.

The dataset provides search-level covariates describing query timing, market and destination identifiers, trip composition, and user booking history, together with hotel-level attributes describing nightly price, star rating, review score, location score, promotion and brand status, and origin--destination distance. We apply log transformations to hotel price and origin--destination distance via $\log(\text{price})$ and $\log(1+\text{distance})$, map search timestamps to cyclical sine and cosine encodings of month, weekday, and hour, and encode high-cardinality identifiers for site, visitor country, and destination using their empirical search frequencies on the training split, setting unseen categories to zero. Missing numerical values occur only in historical star rating, historical average daily rate (ADR), origin--destination distance, and review score. In particular, user booking history is missing in roughly $97\%$ of training searches. We impute these four fields with their medians and add binary missingness indicators. All search-level and hotel-level main-effect features are standardized to zero mean and unit variance, with all imputation medians, empirical search frequencies, and standardization parameters estimated solely on the training split and applied to the validation and test splits. Display position, clicks, bookings, gross bookings, hotel IDs, and competitor fields are excluded from all model features.

\paragraph{Choice-model specification and fitting.}
We fit two $L_{2}$-regularized MNL choice models---a \emph{baseline} model and a \emph{personalized} model---on the training split. For each search $i$ with candidate hotel set $\mathcal J_i$, hotel $j \in \mathcal J_i$ has utility
\[
  u_{ij}(\theta) = \beta_0 + \bm\beta_s^\top \bm x_i + \bm\beta_h^\top \bm z_{ij},
\]
while the outside option has utility normalized to $u_{i0} = 0$. Here $\bm x_i$ collects search-level features, $\bm z_{ij}$ collects hotel-level features (and search--hotel interaction features in the personalized model), and $\theta = (\beta_0, \bm\beta_{-0})$ with $\bm\beta_{-0} = (\bm\beta_s, \bm\beta_h)$. The resulting choice probabilities are
\[
  p_{ij}(\theta) = \frac{\exp(u_{ij}(\theta))}{1 + \sum_{\ell \in \mathcal J_i} \exp(u_{i\ell}(\theta))}
  \quad (j \in \mathcal J_i),
  \qquad
  p_{i0}(\theta) = \frac{1}{1 + \sum_{\ell \in \mathcal J_i} \exp(u_{i\ell}(\theta))}.
\]
Each search contains at most one booking, and we estimate $\theta$ via L-BFGS-B by minimizing the mean negative log-likelihood per training search plus the ridge penalty $\frac{\lambda}{2}\|\bm\beta_{-0}\|_2^2$ applied to all non-intercept coefficients. The ridge penalty $\lambda = 10^{-4}$ is chosen via five-fold search-level cross-validation for the baseline model over $\{0, 10^{-4}, 10^{-3}, 10^{-2}, 10^{-1}\}$ and kept identical for the personalized model so that both specifications share the same regularization strength.

Table~\ref{tab:expedia-model-features} summarizes the feature sets of both models. The \emph{baseline} model ($31$ parameters) includes only the intercept, search-level and hotel-level main effects, and the four missing-value indicators. The \emph{personalized} model ($91$ parameters) augments the baseline model with $60$ search--hotel interaction terms capturing (i) how closely a hotel's star rating and log price match the user's booking history, (ii) how users with booking history weigh hotel attributes, and (iii) how hotel-attribute preferences vary across trip contexts.

\begin{table}[htbp]
\TABLE
{Feature specifications of the baseline and personalized MNL models.\label{tab:expedia-model-features}}
{\begin{minipage}{\textwidth}
\centering
\scriptsize
\setlength{\tabcolsep}{4pt}
\begin{tabular}{lp{7.3cm}rcc}
\hline
\up\down Feature block & Included features & Dim. & Baseline & Personalized \\
\hline
\up Intercept & -- & $1$ & $\checkmark$ & $\checkmark$ \\
Search main effects &
  Booking window, stay length, adults, children, rooms; family, urgent, and Saturday-night indicators; historical star rating and ADR; six time $\sin/\cos$ terms; site, visitor country, and destination frequencies & $19$ & $\checkmark$ & $\checkmark$ \\
Hotel main effects &
  $\log(\text{price})$, star rating, review score, location score, promotion, major-chain brand, and $\log(1+\text{distance})$ & $7$ & $\checkmark$ & $\checkmark$ \\
\down Missingness indicators &
  Binary indicators for historical star rating, historical ADR, review score, and origin--destination distance & $4$ & $\checkmark$ & $\checkmark$ \\
\hline
\up History--hotel differences &
  Signed and absolute differences in star rating and $\log(\text{price})$ relative to user history (zero when unavailable) & $4$ & -- & $\checkmark$ \\
History $\times$ hotel &
  Booking-history indicator interacted with the $7$ hotel main effects & $7$ & -- & $\checkmark$ \\
\down Trip $\times$ hotel &
  Seven trip variables (family, urgent, solo, Saturday night, multi-room, $\log(1+\text{booking window})$, $\log(1+\text{stay length})$) interacted with the $7$ hotel main effects & $49$ & -- & $\checkmark$ \\
\hline
\up\down Total parameters & & & $31$ & $91$ \\
\hline
\end{tabular}
\end{minipage}}
{Binary trip indicators denote family ($\text{children}>0$), urgent ($\text{booking window}\le 2$), solo ($1$ adult, $0$ children), Saturday night, and multi-room ($\text{rooms}>1$). In the interaction blocks, the two log-transformed trip variables and the observed history--hotel differences are standardized on the training split, while all binary indicators remain $\{0,1\}$.}
\end{table}

\paragraph{Held-out validation and calibration.}
On the held-out validation split, both models closely match the observed search-level booking rate of $0.1294$, predicting $0.1317$ for the baseline model and $0.1315$ for the personalized model, while the personalized model slightly reduces mean negative log-likelihood per search from $0.7576$ to $0.7558$. At the hotel level, Figure~\ref{fig:expedia-calibration} compares the personalized model's mean predicted booking probabilities with observed booking proportions across deciles, confirming close calibration throughout the distribution.

\begin{figure}[htbp]
\FIGURE
{\begin{tikzpicture}
\begin{axis}[
  width=0.62\textwidth,
  height=0.43\textwidth,
  xmin=0,
  xmax=0.0175,
  ymin=0,
  ymax=0.0175,
  xtick={0,0.005,0.010,0.015},
  xticklabels={0,0.005,0.010,0.015},
  ytick={0,0.005,0.010,0.015},
  yticklabels={0,0.005,0.010,0.015},
  scaled ticks=false,
  xlabel={Mean predicted hotel probability},
  ylabel={Observed booking proportion},
  tick label style={font=\footnotesize},
  label style={font=\small},
  grid=major,
  major grid style={draw=black!12},
  axis line style={draw=black!65},
  tick align=outside,
]
\addplot[nominal line,domain=0:0.0175,samples=2] {x};
\addplot[calibration plot]
  table[col sep=comma,x=mean_predicted_probability,y=observed_booking_rate]
  {results/expedia_calibration.csv};
\end{axis}
\end{tikzpicture}}
{Calibration of hotel booking probabilities for the personalized MNL model on the validation split.\label{fig:expedia-calibration}}
{}
\end{figure}

\paragraph{Construction of assortment policies.}
For each search with $J$ candidate hotels, the control assortment $S^C$ and treatment assortment $S^T$ each select $m=\min\{10,\max\{5,\lfloor J/3\rfloor\}\}$ hotels using the fitted baseline and personalized MNL weights, respectively. Each policy picks the top-$m$ hotels for booking demand and solves cardinality-constrained MNL revenue maximization via Dinkelbach's algorithm for price reward, breaking any score ties by hotel ID. We use the fitted personalized MNL weights directly as the true choice weights.  Because $S^T$ is optimal under these weights on every search, it outperforms $S^C$ and defines a natural alternative $H_1$. Retaining only searches with $S^T \neq S^C$ leaves $51{,}178$ eligible test searches for demand and $44{,}555$ for price reward.

\paragraph{User-history contexts.}
We partition eligible searches by the binary booking-history indicator $X_i \in \{0,1\}$, where $X_i=1$ indicates that either historical star rating or historical ADR is observed. Table~\ref{tab:expedia-policy-contexts} reports each stratum's frequency, conditional ATE, normalized oracle weight, and median normalized estimated weight at $N=40{,}000$. Although searches with booking history account for only $4\%$ of eligible searches, they exhibit a much larger conditional treatment effect, and the feasible estimators closely recover the resulting oracle weights.

\begin{table}[htbp]
\TABLE
{Context frequencies, conditional ATEs, and normalized weights by booking history $X_i\in\{0,1\}$.\label{tab:expedia-policy-contexts}}
{\begin{minipage}{\textwidth}
\centering
\small
\setlength{\tabcolsep}{8pt}
\begin{tabular}{lcrrrr}
\hline
\up\down Task & Context $x$ & Frequency & Cond.\ ATE & Oracle wt. & Est.\ wt. \\
\hline
\up Demand & $0$ & 0.96 & 0.0008 & 0.86 & 0.85 \\
Demand     & $1$ & 0.04 & 0.0233 & 4.36 & 4.59 \\
Reward     & $0$ & 0.96 & 0.1218 & 0.90 & 0.90 \\
\down Reward & $1$ & 0.04 & 2.9816 & 3.32 & 3.39 \\
\hline
\end{tabular}
\end{minipage}}
{Oracle wt.\ reports the normalized oracle weight $\gamma^*(x)/\E_X[\gamma^*(X)]$. Est.\ wt.\ reports the median normalized weight estimated by IE-SD-Est (demand) or IE-U-Est (reward) across $500$ replications at $N=40{,}000$.}
\end{table}

\paragraph{Construction of the null $H_{0}$.}
Under $H_0$, we calibrate the perturbation scale $\sigma$ on the training split via bisection so that $\E[|S^{C_1}\setminus S^{C_2}|]$ matches the training-split $H_1$ mean of $1.003$ changed slots for demand and $0.784$ for reward, yielding $\sigma=0.05352$ and $\sigma=0.06207$, respectively. In each replication, perturbations are drawn freshly and eligible searches with $S^{C_1}\neq S^{C_2}$ are retained until $40{,}000$ searches are collected.

\paragraph{Monte Carlo implementation.}
Within each replication, we sample searches with replacement from the test split, and simulate user choices from the personalized MNL model. The signed-quadratic tests IE-SD-Est and IE-U-Est use the critical value $c_{2,0.95}=3.9703$, estimated from $2{,}000{,}000$ Monte Carlo draws. Whenever a context is empty or has zero sample variance, the statistic is set to $0$ as in~\eqref{eq:feasible-context-statistic}. This never occurs under $H_1$ and arises under $H_0$ only in a small fraction of replications at $N\le 5{,}000$. Table~\ref{tab:expedia-mc} reports empirical power at selected sample sizes $N\in\{2{,}500,20{,}000,40{,}000\}$. In both experiments, the feasible context-weighted interleaving procedures already match or exceed the $N=40{,}000$ power of AB-DiM-Ora at $N=2{,}500$, while substantially outperforming unweighted interleaving and closely tracking the oracle-weighted tests.

\begin{table}[htbp]
\TABLE
{Empirical power in the Expedia experiments.\label{tab:expedia-mc}}
{\begin{minipage}{\textwidth}
\centering
\begin{subtable}[t]{0.48\textwidth}
  \centering
  \caption{Demand experiment.\label{tab:expedia-mc-demand}}
  \small
  \setlength{\tabcolsep}{4pt}
  \begin{tabular}{lccc}
  \hline
  \up\down Method & $N=2{,}500$ & $N=20{,}000$ & $N=40{,}000$ \\
  \hline
  \up AB-DiM-Ora & 0.064 & 0.132 & 0.198 \\
  IE-SD          & 0.150 & 0.640 & 0.936 \\
  IE-SD-Ora      & 0.230 & 0.864 & 0.996 \\
  \down IE-SD-Est & 0.200 & 0.822 & 0.992 \\
  \hline
  \end{tabular}
\end{subtable}\hfill
\begin{subtable}[t]{0.48\textwidth}
  \centering
  \caption{Reward experiment.\label{tab:expedia-mc-reward}}
  \small
  \setlength{\tabcolsep}{4pt}
  \begin{tabular}{lccc}
  \hline
  \up\down Method & $N=2{,}500$ & $N=20{,}000$ & $N=40{,}000$ \\
  \hline
  \up AB-DiM-Ora & 0.068 & 0.086 & 0.124 \\
  IE-U           & 0.134 & 0.482 & 0.712 \\
  IE-U-Ora       & 0.228 & 0.614 & 0.838 \\
  \down IE-U-Est & 0.214 & 0.594 & 0.832 \\
  \hline
  \end{tabular}
\end{subtable}
\end{minipage}}
{}
\end{table}
 
\end{document}